\documentclass[journal=jcisd8,manuscript=article]{achemso}
\usepackage[T1]{fontenc}
\usepackage[utf8]{inputenc}
\usepackage{mathptmx}
\usepackage[scaled=0.92]{helvet}
\usepackage{amsmath,amssymb,bm}
\usepackage{booktabs,array,multirow,makecell}
\usepackage[version=4]{mhchem}
\usepackage{xcolor}
\setkeys{acs}{articletitle=true,doi=true}
\SectionNumbersOn
\usepackage{hyperref}
\hypersetup{colorlinks=true,linkcolor=blue,filecolor=blue,urlcolor=blue,citecolor=black}
\newcommand{\sil}[3]{#3}

\newcommand{\KH}{K_\mathrm{H}}
\newcommand{\vect}[1]{\mathbf{#1}}

\newcommand{\figfile}[2][\linewidth]{%
  \IfFileExists{#2}{\includegraphics[width=#1]{#2}}%
  {\fbox{\parbox[c][0.25\textheight][c]{0.9\linewidth}{\centering\ttfamily #2}}}}

\title{Framework Charges Inform Deep Learning of Metal--Organic Framework
Hydrophobicity through the Pore Electrostatic Potential}
\author{Sunghyun Yoon}
\affiliation{School of Chemical Engineering, Pusan National University, Busan 46241, Republic of Korea}
\author{Juhwan Noh}
\affiliation{Department of AI Convergence Computational Science, Pusan National University, Busan 46241, Republic of Korea}
\author{Yongchul G. Chung}
\email{drygchung@gmail.com}
\affiliation{School of Chemical Engineering, Pusan National University, Busan 46241, Republic of Korea}
\alsoaffiliation{Graduate School of Data Science, Pusan National University, Busan 46241, Republic of Korea}

\begin{document}

\begin{abstract}
Hydrophobicity determines whether metal--organic frameworks (MOFs) suit gas
separation under humid conditions or water harvesting. It is
commonly characterized by the Henry's constant of water ($\KH$), simulated
for each structure. Machine learning is
faster, but most models omit the framework--water electrostatics.
We report the Charge-aware Multi-modal neural Network (CMoNet), which
receives the partial atomic charges as atom features of a crystal graph
and as the electrostatic potential and field on a grid in the pores, and
classifies a MOF from its predicted $\log_{10}\KH$. On 2,674 experimental
MOFs without open metal sites, in five-fold cross-validation with duplicate
structures grouped, CMoNet reached an
area under the receiver operating characteristic curve (ROC-AUC) of 0.88,
compared with 0.84 for PMTransformer and CGCNN, 0.75 for MOFormer, and 0.79
for a descriptor-based random forest. The charges helped through the grid:
adding the electrostatic grid to the crystal graph raised the ROC-AUC by 0.02
to 0.03, a grid marking only the accessible points lowered it, and the
charges in the graph added 0.01 without the grid and nothing with it. As a
prescreening filter taking approximately 1~s per structure, CMoNet discarded a fifth of the
candidates while keeping 94\% of the hydrophobic MOFs, and approximately half while
keeping 90\% of the hydrophilic MOFs. On MOFs first deposited after 2018,
every model was 0.08 to 0.15 lower in ROC-AUC than on held-out older MOFs.
Without grouping, test MOFs with duplicates in training reached the ROC-AUC
obtained from the duplicate labels alone, so duplicates need to be grouped
before splitting.
\end{abstract}

\section{Introduction}

Metal--organic frameworks (MOFs) are a class of porous crystalline materials
constructed from inorganic metal nodes coordinated with organic linkers,
forming periodic networks.\cite{Yaghi2019Introduction,Wright2025Transitioning} Their tunable pore geometry and
chemistry make them promising candidates for gas separation,\cite{Gopalsamy2024Engineering,Zhang2025Discovering,Kwon2025Identification,Luo2026High}
storage,\cite{Kim2022Discovery,Lin2024Metal,Yoon2025Modeling,Kim2025Machine,Harriman2025Optimizing} catalysis,\cite{Gu2022Defect,Adamji2023Computational,Gu2024Linker,Xie2025Introducing} and
water harvesting.\cite{Kim2017Water,Hanikel2021Evolution} Tens of thousands of unique MOFs have
been reported experimentally,\cite{Zhao2025Core} and millions of hypothetical MOF
structures have been constructed computationally.\cite{Nandy2023Database,Kang2023Multi} High-throughput
computational screening is widely used to search these structures for MOFs
suited to adsorption-based applications,\cite{Luo2026High,Kancharlapalli2023High,Sajid2026High,Bonakala2026Towards}
and recent studies have added other material properties to the screening
workflow.\cite{Zhao2025Core,Mohamed2023Integrating} One such property is hydrophobicity, the water
affinity of a MOF, which determines the applications for which a MOF is suitable. Hydrophilic MOFs are well-suited for atmospheric water
harvesting,\cite{Kim2017Water,Hanikel2021Evolution,Zhang2023Metal,Zheng2024Regulating} whereas hydrophobic MOFs are essential for gas
separation under humid conditions, where competitive adsorption of water can
significantly diminish material performance.\cite{Li2016High,Boyd2019Data,Lin2021Scalable,Gopalsamy2024Engineering,Palakkal2024Hydrostable,Grigoletto2025High}
A screening for either application can therefore start by removing the MOFs of the
other class: the hydrophobic ones when water is to be adsorbed, and the
hydrophilic ones when water would compete with the target gas.

Hydrophobicity, however, has no single definition. Experimental studies
assess it from the water contact angle or from features of the water
adsorption isotherm, such as the Henry's constant, the relative pressure at
which half of the saturation uptake is reached, and the uptake
capacity.\cite{Canivet2014Water,Xie2020Hydrophobic} Computational screening
studies have also used different criteria. One criterion is a threshold on
the Henry's constant of water ($\KH$), with $\KH < 5 \times 10^{-6}$~mmol~g$^{-1}$~Pa$^{-1}$
for hydrophobic MOFs in one study\cite{Moghadam2016Efficient} and
$10^{-3}$~mmol~g$^{-1}$~Pa$^{-1}$ between the weak and strong classes in
another.\cite{Zhao2025Core} A second criterion compares the uptake at a given
humidity with half of the saturation loading. Wang et al.\ applied it at 20\%
relative humidity and 298~K and at 15\% relative humidity and 338~K to
classify MOFs for water harvesting as hydrophobic, ideal, or
hydrophilic.\cite{Wang2024InSilico} Jamdade et al.\ applied it at 50\% or 70\%
relative humidity in a study of water stability.\cite{Jamdade2024Probing} A
third criterion is the shape of the simulated water
isotherm.\cite{Shih2025Water} These criteria probe different parts of the
isotherm, so the same MOF can fall into different classes under different
criteria.

Machine learning (ML) offers a faster alternative to the molecular
simulations that these criteria require for each MOF, which become costly for
large sets of structures. A Widom insertion\cite{Widom1963Some}
calculation of $\KH$ to a relative error of 10\% takes approximately 2~min per
structure on one CPU core for a typical MOF (median of 30 structures), but
more than an hour for some MOFs with high $\KH$, for which the calculation
converges slowly. ML predicts properties directly from
structure-derived descriptors and has proven effective for a wide range of MOF
properties, including gas uptakes,\cite{Hu2022Machine,Deng2024Engineering,Sung2025Machine}
bandgaps,\cite{Kang2023Multi,Rosen2022High,Zhang2023Predicting} partial atomic charges,\cite{Zhao2024Pacman} and
stability.\cite{Nandy2022Mofsimplify,Terrones2024Metal,Zhang2025Multitask} ML has also recently been applied to
hydrophobicity. Wu and Jiang fine-tuned a large language model on text-based
representations of MOFs and reached an accuracy of 0.78, compared with 0.76
for a support vector machine trained on geometric pore
descriptors.\cite{Wu2025Large} The text strings encode the metal nodes and
organic linkers but not the three-dimensional pore they form.
Water affinity depends on both the local chemistry
around adsorption sites, such as functional groups, and the global geometry
of the pore, which influences the water hydrogen bonding network that is
responsible for water cluster formation.\cite{Logan2020Reversible,Shih2025Water,Chu2026Effects,Eddaoudi2026Investigating} A representation
of the framework for ML therefore needs to describe both scales.

Multi-modal models, which combine a local and a global representation, have
performed well across many MOF properties.\cite{Kang2023Multi,Zou2026Data} These models
are typically transformer-based and pretrained on large-scale databases of
hypothetical MOFs. However, labeled datasets for a specific target property
are far smaller, as obtaining each label requires simulation or
experiment.\cite{GomezGualdron2026Machine} Moreover, the global representations used in these
models are energy grids based on van der Waals interactions with a probe
molecule. The adsorption of water, by contrast, is dominated by electrostatic
interactions,\cite{Li2016High,Xu2020Screening} which such grids do not encode. These interactions are commonly
described by the partial atomic charges of the framework atoms. Partial charges have
already been used as ML inputs for adsorption: histograms of the framework
charges sampled on a grid predict the Henry's constants of water and other
adsorbates by regression.\cite{deVilas2026Two} Charge-based descriptors
have also been used to predict the uptake of CO$_2$ at low pressure.\cite{Orhan2023Accelerating}
In a model of water uptake for water harvesting, the most negative oxygen
charge was among the most important features,\cite{Alkhatib2025Machine} and for
polar adsorbates, electrostatic interactions were identified as the part that
voxelized Lennard-Jones energy grids miss.\cite{Sarikas2024Gas}
In these studies, the charges enter a model in a single form, as descriptors
or on a grid. To our knowledge, no model has yet used the framework charges at both
scales, locally at each atom and globally across the pore, and whether the
two scales carry the same charge information has not been tested.

In this work, we report CMoNet, a Charge-aware Multi-modal neural Network for
MOF hydrophobicity classification. CMoNet uses the framework charges
in two forms: locally as atom features of the crystal graph, and globally as
the electrostatic potential they generate on a grid in the pores. It is trained
from scratch on experimental MOFs without open metal sites (OMS) from the CoRE
MOF 2024 database, with the $\KH$-based classes of the database as labels;
these classes describe the water affinity at low pressure. CMoNet is trained
by regression on $\log_{10}\KH$ and classifies a MOF by comparing the
prediction with the class threshold. Duplicate structures of the same
MOF are grouped before splitting, so that no MOF appears in more than one
subset. We benchmark CMoNet by five-fold cross-validation with paired
statistical tests against three published models trained on the same splits
and target: a crystal graph convolutional neural network
(CGCNN)\cite{Xie2018Crystal} trained from scratch, and the pretrained
transformers MOFormer\cite{Cao2023Moformer} and
PMTransformer.\cite{Park2023Enhancing} Ablation studies test whether the
charges, the crystal graph, and the electrostatic grid each contribute, and a
grid that keeps only the accessible pore space tests whether the gain from the
grid is electrostatic or geometric. We also compare the grouped split with an
ungrouped split, in which duplicate structures are not grouped, to quantify
the effect of data leakage.

CMoNet ranks MOFs better than MOFormer and PMTransformer and, on average,
better than CGCNN. Adding the electrostatic grid to the crystal graph improves
the ranking more than adding the charges to the graph, and once the grid is
present, the charges in the graph add nothing. The gain from the grid comes
from its potential and field values: a grid that keeps only the accessible
pore space ranks MOFs worse than the graph alone. Regression gives
a higher average area under the receiver operating characteristic curve
(ROC-AUC) than classification for every model except MOFormer. Used as a
prescreening filter, CMoNet removes more candidates than the benchmark models
from a screening for water harvesting and as many or more from a screening for
gas separation under humid conditions. Splitting without grouping inflates the
performance of every model, and the inflation is confined to test MOFs whose
duplicates were seen during training. Every model is also less accurate on
MOFs first deposited after the training data.

\section{Methods}

\subsection{Dataset Preparation}

The crystallographic information files (CIFs) used in this study were
obtained from the CoRE MOF 2024 database.\cite{Zhao2025Core} We used the all solvent
removed (ASR) subset, which contains 8,856 curated experimental MOF
structures. This subset includes physically or chemically invalid structures, for
example with overlapping, overcoordinated, or undercoordinated atoms, or
without a metal. Because such structures can degrade the ML models trained on
them, we kept only computation-ready (CR) structures, identified with four
methods:
(1) Chen--Manz,\cite{Chen2020Identifying} (2) MOFChecker,\cite{Jin2025Mofchecker} (3) MOSAEC,\cite{White2025High}
and (4) MOFClassifier.\cite{Zhao2025Mofclassifier} The first three are rule-based, and the last
is data-driven. Only structures classified as CR by all four methods were
kept, leaving 6,594 MOFs. The MOFClassifier scores were computed directly for all
structures; where the database provides a score, the two agree (largest
difference $4\times10^{-7}$).
The detailed criteria applied by each method, and
the number of structures each removed, are listed
in \sil{table}{1}{Table~S1}.

\begin{figure}[!htbp]
\centering
\figfile{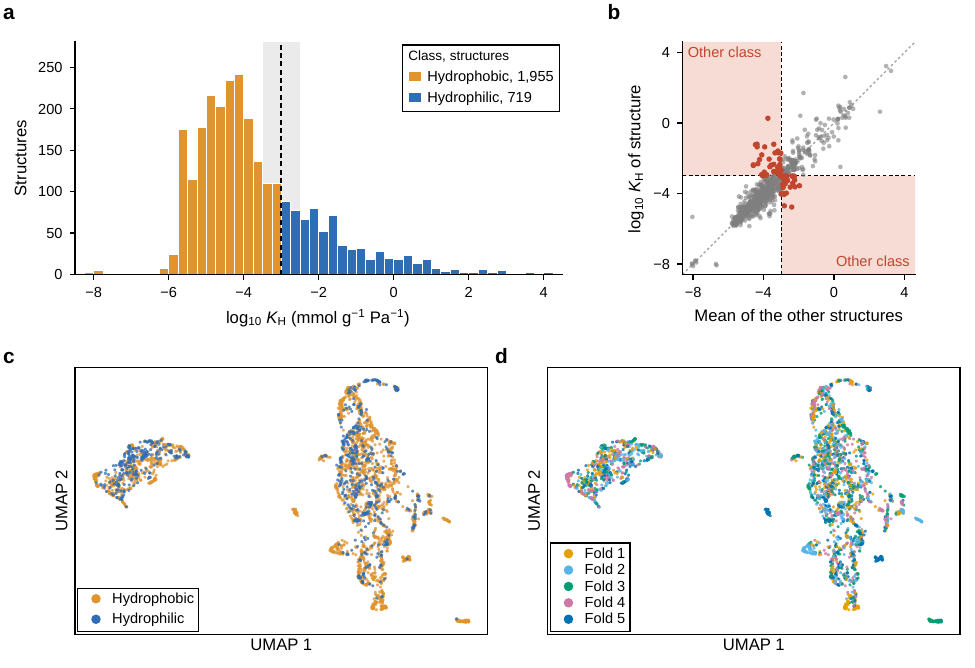}
\caption{The dataset. (a) Distribution of $\log_{10}\KH$ over the 2,674 structures,
colored by class; the dashed line marks the class threshold and the gray band
0.5 log units on either side. (b) $\log_{10}\KH$ of each of the 1,336 structures in
duplicate groups with more than one structure against the mean of the other
structures of its group. Dashed lines mark the threshold; red points in the
shaded quadrants fall in the other class than this mean. (c, d) UMAP of six
geometric descriptors (largest cavity diameter, pore limiting diameter, density,
accessible surface area, pore volume, and void fraction), colored by (c) class
and (d) test fold. Skewed descriptors were log-transformed and all were
standardized before projection; the separate cluster on the left holds the 667
structures with zero accessible surface area.}
\label{fig:1}
\end{figure}

Each MOF was labeled as hydrophobic or hydrophilic based on its
Henry's constant of water reported in the database. The Henry's constants were computed in
the database with NpT Gibbs ensemble Monte Carlo simulations\cite{Panagiotopoulos1988Phase} at 298~K, with
the TIP4P model for water,\cite{Jorgensen1983Comparison} UFF4MOF Lennard-Jones parameters\cite{Addicoat2014Extension,Coupry2016Extension} with
Lorentz--Berthelot mixing for the rigid frameworks, and
PACMAN-assigned partial atomic charges.\cite{Zhao2024Pacman,Zhao2025Core} The simulations were run at pressures between 0.1 and
1,000~Pa, and $\KH$ was obtained at a pressure at which the loading was 0.1 to
1 water molecule per simulation cell. MOFs with a lower loading at 1,000~Pa
were simulated at 0.95 of the saturation pressure, and MOFs with a higher
loading at 0.1~Pa at lower pressures. The database reports $\KH$ as the ratio of the
simulated water loading to the pressure at this reference pressure, which ranges
from $10^{-4}$ to 4,315~Pa across the dataset. MOFs with
$\KH \geq 10^{-3}$~mmol~g$^{-1}$~Pa$^{-1}$ were labeled hydrophilic and
those with a lower $\KH$ hydrophobic, following the classes of the database
(\hyperref[fig:1]{Figure~\ref*{fig:1}a}). The database classes superweak and weak
were labeled hydrophobic, and strong, strong\_high\_loading, superstrong, and
superstrong\_high\_loading were labeled hydrophilic. The reference pressure is at most
100~Pa for the hydrophilic MOFs and 1,000~Pa or higher for 1,199 of the
hydrophobic MOFs. This label therefore describes the water affinity in the
low-pressure (Henry) regime. It does not describe the relative pressure of
pore filling or the uptake capacity, which other criteria
use.\cite{Canivet2014Water,Xie2020Hydrophobic} The label depends little on
the reference pressure: classifying the MOFs by the ratio of loading to
pressure at a fixed 1, 10, or 100~Pa reproduced 98.7\%, 99.8\%, and 98.6\% of
the labels of the structures simulated at that pressure. Within 0.5 log units
of the threshold, however, 9\% of the MOFs change class between 10 and
100~Pa.

The 1,462 unlabeled MOFs were removed, leaving 5,132 labeled CR MOFs.
Finally, we excluded 2,458 MOFs with OMS, because
classical force fields cannot reliably describe water--OMS
interactions.\cite{Leem2023Simulating} This exclusion removed 59\% of the hydrophilic
and 42\% of the hydrophobic labeled CR MOFs, so the fraction of hydrophilic
MOFs decreased from 34\% to 27\%. The final dataset contains 2,674 non-OMS
MOFs (1,955 hydrophobic and 719 hydrophilic). The effect of this
exclusion is examined in Section~3.5.

The same MOF can be reported in several publications, and each deposited structure
enters the CoRE MOF database under its own CoRE ID. A random split can place the
same MOF in both the training and the test set, causing data leakage that
overstates model performance.\cite{Jablonka2023Ecosystem,Kapoor2023Leakage} We therefore grouped duplicate
structures of the same MOF before dataset splitting. Because a MOF is defined
by its metal node, organic linkers, and net topology, we built the grouping
key from these three components. Structures with the same metal and
linkers but different nets, such as polymorphs, are treated as
different MOFs. The metal was taken from the database, the organic linkers
from the MOFid string,\cite{Bucior2019Identification} and the net topology from
CrystalNets\cite{Zoubritzky2022Crystalnets} under the single-node representation used by MOFid.
The topology in the MOFid string was not used because it is unknown for
1,225 structures (45.8\%). When the net is listed in the Reticular Chemistry
Structure Resource (RCSR),\cite{OKeeffe2008Reticular} CrystalNets returns its RCSR name. Otherwise, it
returns the topological genome, a canonical code that uniquely identifies the
net. As a result, a topology was assigned to all 2,674 structures, 1,931 by
RCSR name and 743 by topological genome. Linker keys were generated from both
MOFid-v1 and MOFid-v2, and two structures were placed in the same group when
their keys agreed under either version. For the 139 structures without a
MOFid, a second key was built from the metal, the reduced chemical formula
obtained with pymatgen,\cite{Ong2013Python} and the topology, and these structures were
grouped with any structure sharing this key. The 2,674 structures fall into
1,626 groups. Most groups
contain a single structure (82.3\%), whereas the two largest groups,
corresponding to IRMOF-1\cite{Eddaoudi2002Systematic} and ZIF-8,\cite{Park2006Exceptional} each contain 50 structures.

\subsection{Feature Extraction}

\hyperref[sch:1]{Scheme~\ref*{sch:1}} shows the architecture of CMoNet. Each MOF
is represented by three features extracted directly from its CIF: a crystal graph
with partial atomic charges as the local feature, and an electrostatic grid and the unit cell
volume as global features (\hyperref[sch:1]{Scheme~\ref*{sch:1}a}). Multi-modal models for
porous materials integrate a crystal graph for local chemistry with an energy
grid for the global pore environment. This combination has proved effective
for predicting a wide range of adsorption and transport
properties.\cite{Kang2023Multi,Zou2026Data} Because electrostatic interactions account for most
of the water adsorption energy in MOFs,\cite{Li2016High,Xu2020Screening} we follow the same
design principle but introduce two modifications: partial charges are added
to the crystal graph, and the energy grid is replaced by the electrostatic
potential and field. The ablation study in Section~3.3 tests whether the grid
adds information to the graph with charges.

\begin{scheme}[!htbp]
\centering
\figfile{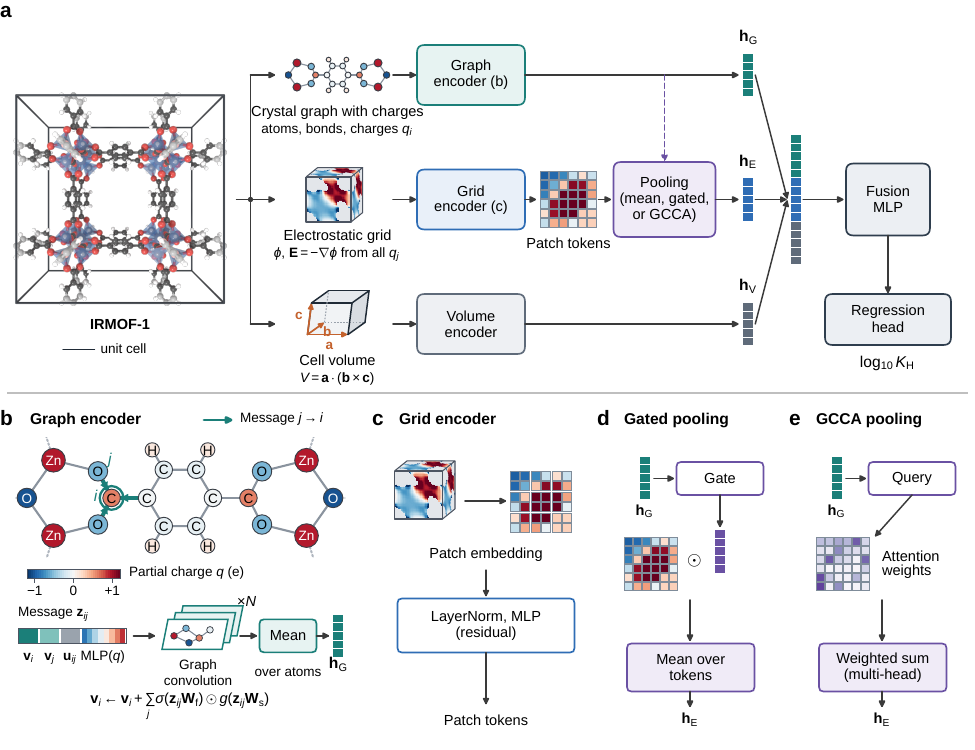}
\caption{Architecture of CMoNet, shown for IRMOF-1. (a) Overall architecture. The dark
outline marks the conventional cubic cell of IRMOF-1 ($a = 25.9$~\AA), and atoms
beyond its faces are drawn lighter; the CIF holds the primitive cell, a quarter
of this volume, on which the inputs are computed. From the structure and its
partial charges, CMoNet builds the crystal graph with charges, the electrostatic grid
(standardized potential on the faces of the grid; inaccessible points in gray),
and the cell volume, encodes them into $\vect{h}_\mathrm{G}$,
$\vect{h}_\mathrm{E}$, and $\vect{h}_V$, and maps them to $\log_{10}\KH$. In the gated and graph-conditioned cross-attention
(GCCA) variants, $\vect{h}_\mathrm{G}$ conditions the pooling of the patch tokens
(dashed arrow). (b) Graph encoder, shown on one BDC linker of IRMOF-1 with the atoms
colored by their PACMAN charges ($q$). The message $\vect{z}_{ij}$ from atom $j$
to atom $i$ joins the features of the two atoms ($\vect{v}_i$, $\vect{v}_j$), the
feature of the edge between them ($\vect{u}_{ij}$), and an embedding of the
charges (MLP($q$)). Each of the $N$ graph convolutions updates $\vect{v}_i$ by
the gated sum shown, where $\vect{W}_f$ and $\vect{W}_s$ are learned weights,
$\sigma$ is the sigmoid function, and $g$ is the softplus function; the mean
over the atoms gives $\vect{h}_\mathrm{G}$. (c) Grid encoder. Each
$5\times5\times5$ patch of the grid that contains an accessible point is
embedded by a three-dimensional convolution and refined by layer normalization
and a residual feed-forward block (MLP) into a patch token. (d) Gated pooling.
A sigmoid gate computed from $\vect{h}_\mathrm{G}$ scales every token
element-wise ($\odot$), and the mean over the tokens gives
$\vect{h}_\mathrm{E}$ (eqs~\ref{eq:gate} and \ref{eq:gatepool}). (e) GCCA
pooling. $\vect{h}_\mathrm{G}$ is projected to a query, and the attention
weights of the query over the tokens combine the tokens into
$\vect{h}_\mathrm{E}$ (eqs~\ref{eq:attn} and \ref{eq:attnpool}).}
\label{sch:1}
\end{scheme}

We adopt the crystal graph representation of CGCNN.\cite{Xie2018Crystal} In this graph, nodes represent atoms and
edges represent the bonds between neighboring atoms, with node and edge
features encoding the elemental properties and interatomic distances,
respectively. For each atom, we additionally take its partial atomic charge
($q_i$). The CoRE MOF database provides MOFs with PACMAN-assigned partial
atomic charges.\cite{Zhao2025Core,Zhao2024Pacman} Together with the graph, these charges form
the local feature.

The electrostatic grid is the potential and field generated by the framework
charges. Whereas an energy grid describes the interaction between the
framework and a particular adsorbate molecule, the electrostatic grid is a
property of the framework alone, so it does not depend on the adsorbate
model and the same grid can serve any adsorbate. Because the Coulomb sum
converges only conditionally in a periodic system, the potential was obtained
by Ewald summation,\cite{Ewald1921Die} which splits it into an exponentially convergent real
space term and a reciprocal space term:
\begin{equation}
\phi(\vect{r}) = k_\mathrm{e}\left[\sum_{\vect{n}}\sum_{j}
q_j\,\frac{\operatorname{erfc}\left(\alpha\,|\vect{r}-\vect{r}_j-\vect{n}|\right)}
{|\vect{r}-\vect{r}_j-\vect{n}|}
+\frac{4\pi}{V}\sum_{\vect{k}\neq 0}
\frac{e^{-k^2/4\alpha^2}}{k^2}
\sum_{j} q_j\cos\!\left[\vect{k}\cdot(\vect{r}-\vect{r}_j)\right]\right]
\label{eq:ewald}
\end{equation}
where $\phi(\vect{r})$ is the electrostatic potential at position $\vect{r}$,
$q_j$ is the partial charge of atom $j$, $\alpha$ is the Ewald splitting
parameter, $V$ is the unit cell volume, $\vect{n}$ runs over real space
lattice translations and $\vect{k}$ over reciprocal lattice vectors, and
$k_\mathrm{e}$ is the Coulomb constant. The splitting parameter was fixed at
0.25~\AA$^{-1}$, and the real space sum included the periodic images up to $\pm1$ lattice translation along each
axis. The reciprocal space cutoff was derived per axis from the cell
dimensions at a precision of $10^{-6}$ with a 12~\AA{} real space cutoff,
following the RASPA2 software.\cite{Dubbeldam2016Raspa} This choice ensures that the
reciprocal space sum converges regardless of cell size. The periodic images in real space
were summed explicitly rather than under the minimum image convention.
In 72\% of the cells (1,913 of 2,674) at least one of the perpendicular widths of the cell is smaller than 12~\AA. For these cells, the $\pm1$ images cover only part of the real space cutoff sphere. We therefore compared grids computed with $\pm1$ and $\pm3$ images ($\pm3$ and $\pm5$ differ by less than $10^{-5}$~V). For a cell at the 2nd percentile of the minimum width (5.9~\AA), the potential at the accessible grid points (defined below) changes by at most 0.05 training standard deviations and the field by at most 0.16. Only for the narrowest cell (4.0~\AA) is the change larger (0.24 and 0.59 standard deviations), and for cells of median width (10~\AA) it is negligible (\sil{table}{2}{Table~S2}).
The partial charges in the CIF files were matched to the atoms of the parsed structure by their fractional coordinates (tolerance 0.01~\AA, one-to-one, with a check of the element), because the parser can reorder the sites.
We also computed the electrostatic field as the negative gradient of the
potential, which carries directional information:
\begin{equation}
\vect{E}(\vect{r}) = -\nabla\phi(\vect{r})
\label{eq:field}
\end{equation}
The potential and the three components of the field form the four channels of
the electrostatic grid ($[\phi, E_x, E_y, E_z]$). The grid was sampled with a fixed spacing of at most 0.5~\AA: along each lattice vector $\vect{a}_i$ we used $\lceil|\vect{a}_i|/0.5~\text{\AA}\rceil$ points. One voxel therefore has the same physical size in every structure. Only points accessible to a water-sized probe were kept. A point was taken as inaccessible if it lies within $r_j + 1.4$~\AA{} of any atom $j$, where $r_j$ is the atomic radius used by Zeo++ (CCDC radii),\cite{Willems2012Algorithms} and the potential and field were computed only at accessible points. Inaccessible points were set to zero after standardization. Each channel was standardized with the mean and standard deviation of the accessible points of the training structures of each split. The grid therefore retains differences in magnitude between structures. The number of grid points, and hence of $5\times5\times5$ patches, varies with the cell volume; the handling of this variable length in the grid encoder is described in Section~2.3.

\subsection{Model Architecture}

CMoNet encodes the three features in parallel branches and fuses their
outputs into a single latent vector $\vect{z}$, which the regression head
maps to a predicted $\log_{10}\KH$ (\hyperref[sch:1]{Scheme~\ref*{sch:1}a}). The graph
encoder returns a graph embedding ($\vect{h}_\mathrm{G}$), the grid encoder a
set of patch tokens ($\{\vect{t}_p\}$) that are pooled into a grid embedding
($\vect{h}_\mathrm{E}$), and a projection maps the unit cell volume to
$\vect{h}_V$.

For the graph encoder, we follow CGCNN (\hyperref[sch:1]{Scheme~\ref*{sch:1}b}).\cite{Xie2018Crystal} The
only change is that the partial charge of each atom is embedded through a
small multilayer perceptron and concatenated into the message of every graph
convolution layer, alongside the node and edge features. Mean pooling over
the atoms of a unit cell gives the graph embedding ($\vect{h}_\mathrm{G}$).

For the grid encoder, the grid is divided into patches of
$5\times5\times5$ points (2.5~\AA{} on a side), and each patch that contains
at least one accessible point is projected to a token by a three-dimensional
convolution (\hyperref[sch:1]{Scheme~\ref*{sch:1}c}). The number of tokens
($P$) therefore varies between structures, up to approximately 8,000 for the largest
cells; 13 structures have no accessible point and no
token. Within a batch, the token sets are padded to the longest one, and a
mask excludes the padding from all pooling operations below; a structure
without tokens receives a grid embedding of zero. The tokens are usually passed to a transformer, whose
tens of millions of parameters require a large training set; those models are
pretrained on one to two million structures.\cite{Kang2023Multi,Zou2026Data} Our dataset
contains 2,674 structures, so we keep the branch small. The tokens are
refined by layer normalization, a position-wise feed-forward block with a
residual connection, and a second layer normalization. No information is
exchanged between tokens at this stage. This gives the token set
($\{\vect{t}_p\}_{p=1}^{P}$), in which each token ($\vect{t}_p$)
corresponds to one region of the unit cell.

These tokens are then pooled into a single vector ($\vect{h}_\mathrm{E}$).
We implement three strategies: two in which the graph conditions the pooling,
and one in which the tokens are simply averaged. In gated pooling
(\hyperref[sch:1]{Scheme~\ref*{sch:1}d}), the graph embedding is projected through a sigmoid to a
gate ($\vect{g}$), which is applied element-wise to every token before mean
pooling:
\begin{gather}
\vect{g} = \sigma\!\left(\vect{W}_g\vect{h}_\mathrm{G}+\vect{b}_g\right)
\label{eq:gate}\\
\vect{h}_\mathrm{E} = \frac{1}{P}\sum_{p=1}^{P}\vect{g}\odot\vect{t}_p
\label{eq:gatepool}
\end{gather}
The graph thereby selects which channels pass through. In the
graph-conditioned cross-attention pooling (GCCA, \hyperref[sch:1]{Scheme~\ref*{sch:1}e}), the
graph embedding is projected to a single query ($\vect{q}$) that attends over
keys ($\vect{k}_p$); the resulting weights ($a_p$) combine the values
($\vect{v}_p$). Keys and values are linear projections of the tokens, and
multi-head attention is used; for each head with key dimension $d$,
\begin{gather}
a_p = \frac{\exp\left(\vect{q}^{\top}\vect{k}_p/\sqrt{d}\right)}
{\sum_{p'=1}^{P}\exp\left(\vect{q}^{\top}\vect{k}_{p'}/\sqrt{d}\right)}
\label{eq:attn}\\
\vect{h}_\mathrm{E} = \sum_{p=1}^{P} a_p\,\vect{v}_p
\label{eq:attnpool}
\end{gather}
The graph instead selects which regions contribute. The gate is the same for
every patch and therefore acts on channels, whereas $a_p$ differs between
patches and therefore acts on positions. In the third strategy, the tokens
are mean-pooled without reference to the graph. The three variants were tuned
and trained in the same way. The main model was chosen among them by the
criterion used for all other selections, the validation ROC-AUC
(\sil{table}{3}{Table~S3}), and the other two are reported as variants.

The unit cell volume ranges from $3.6\times10^{2}$ to
$8.4\times10^{4}$~\AA$^3$ across the dataset. To bring it to a scale
comparable to the graph and grid embeddings, it is
log-transformed, projected by a linear layer, and normalized to give
$\vect{h}_V$. Finally, the three embeddings ($\vect{h}_\mathrm{G}$,
$\vect{h}_\mathrm{E}$ and $\vect{h}_V$) are concatenated and passed through a
fusion multilayer perceptron and layer normalization to give $\vect{z}$, which a
two-layer regression head maps to a single output, the predicted
$\log_{10}\KH$. The MOF is classified by comparing this output with the
class threshold (Section~2.4).

\subsection{Training Strategy}

Model performance was evaluated by grouped five-fold cross-validation.
With a single split, the reported performance depends on the particular MOFs
that fall into the test set. In five-fold cross-validation, by contrast, each
MOF is used for testing exactly once, and the variation across folds
provides an estimate of the uncertainty. The groups were assigned to
five folds using stratified group $k$-fold splitting. All structures of a
group therefore fall into the same fold, and the class ratio is preserved in
every fold. Each fold served once as the test set, and the remaining
structures were split into training and validation sets at a 7:1 ratio by
the same procedure, resulting in a 70:10:20 split overall. Each split thus
contains approximately 1,872 training, 267 validation, and 535 test
structures.

Without weights, each group would contribute to the loss in proportion to the
number of structures it contains, which would bias the model toward MOFs that
have been deposited multiple times. We therefore weight each structure by the inverse size of its
group, such that each group contributes equally to the loss. When the
structures of a group have different labels, the group is split by label,
and each part is weighted separately. The model is trained by regression on $\log_{10}\KH$ rather than on the binary
labels. It therefore learns from the magnitude of $\KH$ and not only from its
side of the threshold; no class weights are used.
Finally, an auxiliary loss is added to keep each grid token informative about
its own patch. Each token is trained to reconstruct the mean of each of the
four channels within its corresponding patch, before the graph conditions it.
The total loss is
\begin{equation}
\mathcal{L} = \frac{\sum_i w_i\,\ell_i}{\sum_i w_i}
+ \lambda\,\mathcal{L}_\mathrm{aux}
\label{eq:loss}
\end{equation}
where $\mathcal{L}$ is the total loss, $\ell_i$ is the smooth $L_1$ loss
($\beta = 1$) between the predicted and the reference $\log_{10}\KH$ of
structure $i$, which is used without normalization, $w_i$ its group weight,
$\mathcal{L}_\mathrm{aux}$ the smooth $L_1$ loss of the patch
reconstruction, averaged over the tokens of each structure and then over
the structures, which prevents large cells from dominating it, and $\lambda = 0.2$.

For performance evaluation, the predicted $\log_{10}\KH$ was averaged over the
structures that share the same group and label before the metrics were
computed, such that each MOF contributes equally to the evaluation. A MOF was
classified as hydrophilic when its predicted $\log_{10}\KH$ was $-3$ or higher,
the class threshold. The predicted $\log_{10}\KH$ served as the score
for ROC-AUC. Classification performance was measured by ROC-AUC, accuracy, weighted
F1-score, Matthews correlation coefficient (MCC), and recall of the
hydrophilic class, and the regression by the mean absolute error (MAE), the
root-mean-square error (RMSE), $R^2$, and the Spearman rank correlation. Because hydrophilic MOFs
form the minority class, MCC and hydrophilic recall are reported alongside
accuracy and weighted F1-score, which are dominated by the majority class.
In all training runs, the model at the
epoch with the highest validation ROC-AUC per MOF was retained. The
models are thus selected for the classification they are used for and are compared
with the classification models below on the same criterion. Because 33
groups contain both labels, 66 of the 1,659 evaluated MOFs are parts of a
group; evaluating CMoNet (GCCA) per structure or per group with the majority
label gives ROC-AUC of 0.90 and 0.89, compared with 0.88 per MOF
(\sil{table}{4}{Table~S4}).

Hyperparameters were optimized separately for each of the five splits with
Optuna\cite{Akiba2019Optuna} in 100 trials, with the validation ROC-AUC as the objective. When the optimum of a continuous hyperparameter lay within 5\% of
the end of its range on the logarithmic scale, the range was extended by a
factor of ten in that direction and 50 further trials were run; the extended
value was kept only if it gave a higher validation ROC-AUC. Trials that ran
out of GPU memory were repeated with gradient accumulation over two or
four smaller batches at the same effective batch size. Only the training and validation sets of each split were used,
ensuring that the test set was not used for model selection. The search space
is listed in \sil{table}{5}{Table~S5}, and the charge embedding dimension was fixed at 16.
All models were trained with the AdamW optimizer\cite{Loshchilov2019Decoupled} and a cosine-annealed
learning rate\cite{Loshchilov2016Sgdr}, with gradients clipped at a norm of one. Because of the
computational cost, each trial was limited to 100 epochs with a patience of
10, and the random seed was fixed at 42 during tuning. For each split, the
model with the best hyperparameters was then trained for up to 300 epochs
with a patience of 30 using three random seeds (22, 32, and 42) and
evaluated on its test set. The period of the cosine schedule equals the
maximum number of epochs, so the final runs, which mostly stopped early,
ended at a higher learning rate than the tuning trials at the same epoch.
GPU operations were not made deterministic; retraining the same configuration
changed the test ROC-AUC of a run by 0.010 on average (at most 0.036).

Metrics were averaged over the three seeds within each split and are reported
as the mean and standard deviation over the five splits. Models were compared
on the same test MOFs in each split. Because a separate model is trained for
each split, ROC-AUC was compared split by split. The training sets of the five
splits overlap, so the differences between splits are not independent, and a
standard paired $t$-test underestimates their variance. We therefore used the
corrected resampled $t$-test of Nadeau and Bengio,\cite{Nadeau2003Inference}
which inflates the variance of the mean difference by the factor
$1/k + n_\mathrm{test}/n_\mathrm{train}$ ($k = 5$), and report the corrected
$p$-value and the 95\% confidence interval of the mean difference. Because the
splits share most of their training data, the number of splits in which one
model is higher is given only as a description and not as a test. Accuracy,
MCC, and hydrophilic recall were compared with the same test on the split
averages and, in addition, with a hierarchical bootstrap that first resamples
the splits and then the MOFs within the selected splits (2,000 resamples, the
same MOFs for both models and all seeds). This interval includes both the
variation of the training set and that of the test MOFs.

For comparison, every model was also trained as a binary
classifier, on the same splits and test structures as the regression models
(\sil{table}{6}{Table~S6}). The classifiers had the same architecture with a
binary classification head and were trained with the cross-entropy loss weighted by
the product of the group weights above and class weights computed from the
training set of each split. They assigned a MOF to the hydrophilic class at a
predicted probability of 0.5 or higher and were tuned and selected in the same
way, by the validation ROC-AUC in 100 trials.

\subsection{Benchmark Models}

To benchmark the performance of CMoNet, we selected three state-of-the-art
models: CGCNN,\cite{Xie2018Crystal} MOFormer,\cite{Cao2023Moformer} and PMTransformer.\cite{Park2023Enhancing}
These models employ distinct input representations: a crystal graph for
CGCNN, a MOFid string for MOFormer, and an atom-based graph combined with an
energy grid for PMTransformer. All models were trained and evaluated on the
same five splits as CMoNet, except for the structures that MOFormer and
PMTransformer could not process. All were trained by regression on
$\log_{10}\KH$ with the group weights described above, and evaluated with the
same threshold, performance metrics, and checkpoint selection by the validation
ROC-AUC.

CGCNN was trained from scratch with the Adam optimizer\cite{Kingma2015Adam} and a cosine-annealed
learning rate, without the partial atomic charges used by CMoNet. It used the
regression output of the original model and the same smooth $L_1$ loss as
CMoNet.
Hyperparameters were optimized in the same way, in 100 trials. Each trial
was limited to 150 epochs with an early stopping patience of 20 epochs. The
search space is listed in \sil{table}{7}{Table~S7}. The final models were trained for up to
300 epochs with a patience of 30.

MOFormer is a transformer model pretrained on more than 400,000
MOFs.\cite{Cao2023Moformer} We fine-tuned the pretrained model with the optimizer,
batch size, weight decay, and learning rates of the original
work:\cite{Cao2023Moformer} the Adam optimizer, a batch size of 64, a weight decay of
$10^{-6}$, and a learning rate of 0.01 for the regression head and
$5\times10^{-5}$ for the pretrained encoder. We used the regression head and the mean squared
error loss of the original work, with the target standardized by the mean and
standard deviation of the training set. Unlike the original work, we
used the group weights described above, a cosine-annealed learning rate,
gradient clipping, and early stopping on the
validation ROC-AUC with a patience of 10 epochs within at most 200 epochs.
Structures whose MOFid could not be converted into the string format expected
by MOFormer were excluded, leaving 2,270 of the 2,674 structures (84.9\%), or
approximately 1,590 training, 226 validation, and 454 test structures per
split.
The settings of both pretrained models are compared with those of the original implementations in \sil{table}{8}{Table~S8}.

PMTransformer is the multi-modal model described above, pretrained on 1.9
million porous materials.\cite{Park2023Enhancing} We fine-tuned it with the AdamW optimizer
for 20 epochs, using a batch size of 32, a weight decay of 0.01, and a
learning rate of $10^{-4}$ warmed up over the first 5\% of training and then
decayed linearly to zero. These settings, the regression head, and the mean
squared error loss on the target standardized by the training set are the
same as in the original work;\cite{Park2023Enhancing} the group weights
described above were added. The original implementation selects the checkpoint by its own validation
metric; to treat all models alike, we selected it by the validation ROC-AUC
per MOF, as for the other models. Two structures that could not be processed by
PMTransformer were excluded.

\section{Results and Discussion}

\subsection{Dataset Characteristics}

The Henry's constants of the 2,674 MOFs are distributed continuously,
with no clear gap around the threshold adopted from the CoRE MOF
database\cite{Zhao2025Core} (\hyperref[fig:1]{Figure~\ref*{fig:1}a}), so the two
classes do not correspond to distinct populations in water affinity.
Of the 2,674 structures, 386 (14\%) lie within 0.5 log units of the
threshold and 32\% within one log unit. With this threshold, the dataset
contains 1,955 hydrophobic and 719 hydrophilic MOFs, corresponding to a
roughly three-to-one imbalance. A majority-class classifier would therefore
correctly classify 73\% of the 2,674 structures without learning any
structure--property relationship. Because accuracy alone does not fully
capture performance across imbalanced classes, we report the weighted
F1-score, MCC, and hydrophilic recall alongside accuracy (Section~2.4). We
also preserved the class distribution in all folds through stratified
splitting (\sil{figure}{1}{Figure~S1}) and accounted for the imbalance during model training.

MOFs near the threshold are hard to classify because the classes are defined
by a threshold on a continuous quantity. For all models, approximately half of
the test MOFs within 0.25 log units of the threshold were misclassified
(46\% to 53\%), compared with 8\% to 21\% of those more than two log units away
(\sil{figure}{2}{Figure~S2b}). The models were therefore trained by regression
on $\log_{10} \KH$ (Section~2.4). On 2,609 structures evaluated with both training
approaches, regression gave a higher ROC-AUC than classification for CMoNet
(GCCA) (0.88 versus 0.84; higher in all five splits; $p = 0.02$) and for all
other models except MOFormer, for which the two were equal (0.76;
\sil{table}{6}{Table~S6}). The few MOFs with extreme $\KH$ do not drive the
regression: training Graph only on $\log_{10}\KH$ clipped to the range $-6$
to 0 (21 structures below and 119 above) gave a ROC-AUC of 0.865, compared
with 0.859 without clipping (higher in two of the five splits; $p = 0.55$).

Class labels are not always consistent within a group (\hyperref[fig:1]{Figure~\ref*{fig:1}b}): of the 1,626 groups,
33 (228 structures) contain MOFs of both classes. In 15 of these groups,
the labels differ only near the threshold. In 10 of the 25 groups that have a
majority label, all structures with the minority label lie within 0.5 log
units of the threshold. In 5 of the 8 groups with equal numbers of each label,
all structures lie within this range. Because the Henry's constant varies
continuously across the threshold (\hyperref[fig:1]{Figure~\ref*{fig:1}a}), small differences
between depositions of the same MOF are sufficient to place them on opposite
sides of the threshold. In the remaining 18 groups, the Henry's constant
varies by up to five orders of magnitude. These groups are of three kinds.
In three groups, the structures are different phases of the same framework,
the narrow- and large-pore forms of MIL-53(Ga),\cite{Volkringer2009Xrd} MIL-53(Al),\cite{Loiseau2004Rationale} and MIL-53(Cr).\cite{Serre2002Very}
These forms share metal, linker, and net but differ in largest cavity
diameter by more than a factor of two. The narrow-pore forms have the higher
Henry's constants. In eight groups, including several MFM-300 analogues\cite{Yang2012Selectivity} and
MIL-47(V),\cite{Barthelet2002Breathing} two structures with different labels agree in largest cavity
diameter and density within 2\%. Their $\KH$ values still differ by up to
five orders of magnitude. In the remaining seven groups, the closest pair of
structures with different labels differs in largest cavity diameter or
density by 5--20\%. This spread indicates that the simulated $\KH$ is sensitive to
atomic-level details of the deposited structures, such as hydrogen positions
and the resulting charges, and sets a lower bound on the label noise. This
bound is low. Within the 288 groups with several structures, two structures
of the same MOF have the same label in 96\% of the pairs. Predicting each
of these 1,336 structures from the mean $\log_{10}\KH$ of the other structures in
its group gives a ROC-AUC of 0.97, and 95\% of them fall in the same class as
this mean (\hyperref[fig:1]{Figure~\ref*{fig:1}b}). Label differences between depositions
therefore do not limit the performance of the models reported below. These groups
were kept intact, so no MOF appears in more than one subset.
Excluding the 228 structures of the 33 groups with both labels from the
test sets raised the ROC-AUC of all models by 0.006 to 0.011, changed their
ranking only among models within 0.001 of each other, and did not change the
conclusions of the ablations
(\sil{table}{9}{Table~S9}).

The two classes show substantial overlap in geometric and compositional
descriptors. Although hydrophilic MOFs are somewhat more concentrated toward
smaller pore sizes and lower pore volumes, the two classes overlap across most
of the ranges of the six geometric descriptors (\sil{figure}{3}{Figure~S3}). Similar trends are
observed for metal composition and topology (\sil{figure}{4}{Figure~S4}). When each
MOF is counted once, the three most common metals, Zn, Co, and Cd, occur at
similar fractions in both classes. Cu, Mn, and Fe and the rtl net are more
common among hydrophobic MOFs, whereas Al, La, and the lanthanides Eu, Tb, and
Gd are more common among hydrophilic MOFs. These differences involve small
fractions of the dataset, and most metals and topologies occur in both
classes.
The overlap persists when the six geometric descriptors are considered
together. In a uniform manifold approximation and projection (UMAP)\cite{McInnes2018Umap} of these
descriptors, the two classes are interspersed throughout the projected space
(\hyperref[fig:1]{Figure~\ref*{fig:1}c}). The five folds are spread over the same region of the
projection (\hyperref[fig:1]{Figure~\ref*{fig:1}d}), and in every split a random forest (RF)\cite{Breiman2001Random,Pedregosa2011Scikit} could
not distinguish the test structures from the training structures (ROC-AUC of
0.51~$\pm$~0.02). These observations indicate that hydrophobicity is not
readily separable using individual geometric or compositional descriptors.
Used together in an RF, however, these descriptors reach a ROC-AUC of
0.79 (Section~3.2).

\subsection{CMoNet Performance Evaluation}

The three pooling strategies of CMoNet reach ROC-AUC values of 0.87 to
0.88 and accuracies of 0.79 to 0.81 (\hyperref[tab:1]{Table~\ref*{tab:1}}, with the three
benchmark models of Section~2.5). The optimized hyperparameters of CMoNet and CGCNN for each
split are listed in \sil{table}{10}{Tables~S10} and \sil{table}{11}{S11}, and the statistical comparisons between
models in \sil{table}{12}{Table~S12}.
CMoNet (GCCA) had the highest validation ROC-AUC in all five splits
(\sil{table}{3}{Table~S3}) and was selected as the main model
(Section~2.3). It also has the highest test ROC-AUC, but its differences from
CMoNet (Mean) (0.014; $p = 0.36$) and CMoNet (Gate) (0.013; $p = 0.22$) are
not significant. In the following, CMoNet refers to CMoNet (GCCA). Because each MOF
appears in the test set of exactly one split, the five splits show how
strongly the performance depends on the choice of test set. For CMoNet,
the split averages ranged from 0.87 to 0.90 in ROC-AUC and from 0.80
to 0.83 in accuracy. Within each split, the three runs with different random seeds
had standard deviations of 0.00 to 0.02 in
ROC-AUC and 0.01 to 0.02 in accuracy (\sil{table}{13}{Table~S13}). Many differences between the
models in \hyperref[tab:1]{Table~\ref*{tab:1}} are a few hundredths, similar in size to these
variations. Each difference was therefore assessed with the paired tests
described in Section~2.4, which compare two models on the same test MOFs in
each split, so the choice of test set affects both models equally.

\begin{table}[!htbp]
\caption{Classification performance on the test sets. Mean (standard
deviation) over the five split averages, each the mean of three runs with
different random seeds. The F1-score is weighted, and recall refers to the
hydrophilic class. MOFormer was evaluated on the 1,437 MOFs that it can
process.}
\label{tab:1}
\centering
\small
\setlength{\tabcolsep}{5pt}
\begin{tabular}{lccccc}
\toprule
Model & ROC-AUC & Accuracy & F1-score & MCC & Recall \\
\midrule
CMoNet (GCCA) & 0.88 (0.01) & 0.81 (0.01) & 0.80 (0.01) & 0.57 (0.03) & 0.64 (0.05) \\
CMoNet (Mean) & 0.87 (0.01) & 0.80 (0.02) & 0.79 (0.03) & 0.55 (0.05) & 0.69 (0.12) \\
CMoNet (Gate) & 0.87 (0.01) & 0.79 (0.01) & 0.79 (0.01) & 0.53 (0.03) & 0.60 (0.06) \\
PMTransformer & 0.84 (0.01) & 0.78 (0.01) & 0.78 (0.01) & 0.51 (0.02) & 0.60 (0.02) \\
CGCNN & 0.84 (0.02) & 0.74 (0.04) & 0.70 (0.07) & 0.39 (0.11) & 0.38 (0.18) \\
MOFormer & 0.75 (0.03) & 0.71 (0.02) & 0.71 (0.02) & 0.35 (0.03) & 0.56 (0.04) \\
\midrule
Descriptor RF\textsuperscript{\emph{a}} & 0.79 (0.03) & 0.73 (0.01) & 0.73 (0.01) & 0.39 (0.04) & 0.51 (0.04) \\
\makecell[l]{Descriptor RF +\\PACMAN statistics\textsuperscript{\emph{b}}} & 0.81 (0.03) & 0.75 (0.02) & 0.74 (0.02) & 0.43 (0.06) & 0.55 (0.07) \\
\makecell[l]{Descriptor RF +\\EQeq statistics\textsuperscript{\emph{c}}} & 0.80 (0.02) & 0.75 (0.02) & 0.74 (0.02) & 0.42 (0.04) & 0.54 (0.04) \\
\bottomrule
\end{tabular}
\par\smallskip
{\footnotesize\raggedright \textsuperscript{\emph{a}}RF regression (500 trees) on six
geometric descriptors, one-hot encodings of the metals and net topology, and
element counts of the linkers in the MOFid (zero for the 404 structures without
a MOFid), with the same splits, weights, and per-MOF evaluation as the other
models. \textsuperscript{\emph{b}}With five statistics of the PACMAN charges of
all atoms in the cell: mean (zero for every charge-neutral cell), variance,
maximum, minimum, and fraction of atoms with $|q| > 0.5$~e.
\textsuperscript{\emph{c}}With the same statistics, except the mean, of the
charges from the extended charge equilibration (EQeq) method.\par}
\end{table}

As a baseline without deep learning, an RF on compositional and
geometric descriptors reached a ROC-AUC of 0.79 and an accuracy of 0.73
(\hyperref[tab:1]{Table~\ref*{tab:1}}). CMoNet was 0.10 higher in ROC-AUC (higher in
all five splits; corrected $t$-test, $p = 0.002$), and CGCNN,
PMTransformer, and Graph only w/o charge (Section~3.3) were 0.05 to 0.06 higher.
With statistics of the PACMAN charges added, the RF reached 0.81
(0.026 higher; all five splits; $p = 0.009$), and CMoNet was 0.07 higher
(all five splits; $p = 0.005$). Composition, pore geometry, and charge
statistics therefore carry much of the information on water affinity, and
the deep learning models add 0.03 to 0.07 in ROC-AUC to it.

\begin{figure}[!htbp]
\centering
\figfile{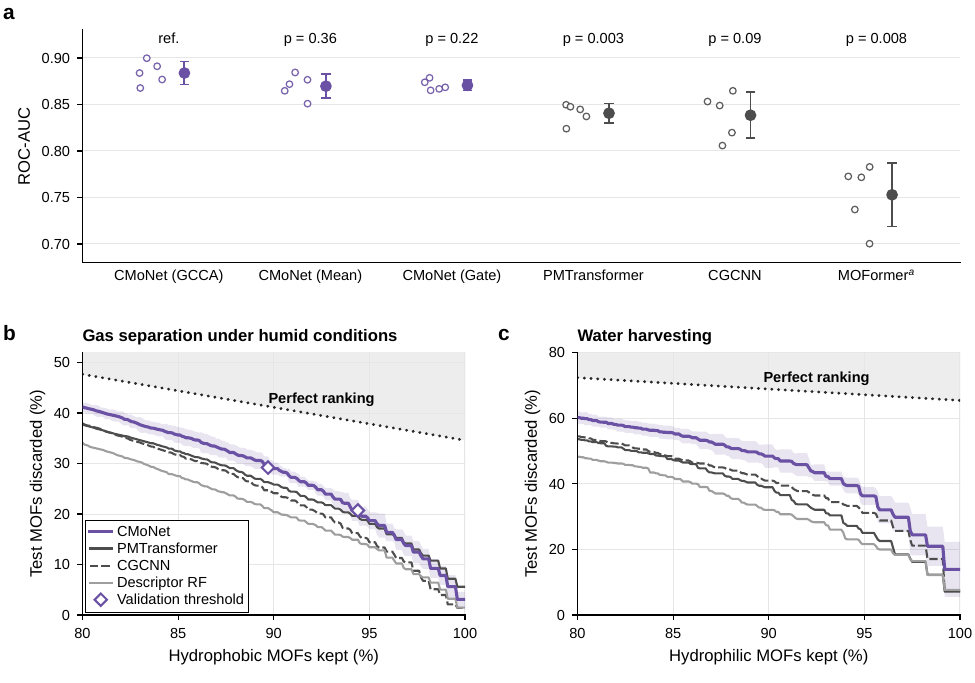}
\caption{Comparison of CMoNet (GCCA) with the other pooling strategies and the
benchmark models. (a) Test ROC-AUC. Open circles are split averages (mean of
three seeds); filled symbols and error bars are the mean and standard deviation
over the five splits. $p$-values are from the corrected resampled $t$-test
against CMoNet (GCCA). $^{a}$Evaluated on the 1,437 MOFs that MOFormer can
process; the $p$-value compares the two models on the 1,436 MOFs that all models
could process. (b, c) Percentage of the test MOFs discarded against the percentage of the
target-class MOFs kept in a screening for (b) gas separation under humid conditions,
which keeps the MOFs predicted as hydrophobic, and (c) water harvesting, which
keeps those predicted as hydrophilic, as the threshold is varied over the test
predictions. Lines are means over the splits, and the band is the standard
deviation for CMoNet (GCCA); line styles in (c) are as in (b). Diamonds mark the
thresholds chosen on the validation sets (Section~3.5). Dotted lines give a
perfect ranking (34.6\% of the test MOFs are hydrophilic); no ranking reaches the
shaded region above them.}
\label{fig:2}
\end{figure}

CMoNet has the highest mean ROC-AUC of the models in
\hyperref[tab:1]{Table~\ref*{tab:1}}. Compared with
PMTransformer, the strongest benchmark model, it has a higher ROC-AUC (0.88
versus 0.84; higher in all five splits; corrected $t$-test, $p = 0.003$), accuracy (0.81
versus 0.78; $p = 0.04$), and MCC (0.57 versus 0.51; $p = 0.04$). At the same
specificity, its hydrophilic recall is 0.07 to 0.10 higher ($p = 0.02$ and
0.04), and its precision--recall AUC is higher with the hydrophobic class as the
positive class (0.93 versus 0.90; $p = 0.01$) but not significantly with the
hydrophilic class (0.79 versus 0.76; $p = 0.09$). The balanced accuracy is
also higher but not significantly (0.77 versus 0.74; $p = 0.11$;
\sil{table}{14}{Table~S14}). Pooled over all runs,
the ROC-AUC is 0.90 for CMoNet and 0.85 for PMTransformer (\sil{figure}{2}{Figure~S2a}).
The PMTransformer checkpoints were selected by the validation ROC-AUC, as for
the other models (Section~2.5). Compared with CGCNN, CMoNet has a higher accuracy (0.81 versus
0.74), MCC (0.57 versus 0.39), and ROC-AUC (0.88 versus 0.84), each higher in
all five splits. The hierarchical bootstrap interval of the
difference excludes zero for all three (accuracy 0.04 to 0.10, MCC 0.10 to
0.28, ROC-AUC 0.02 to 0.07). The corrected $t$-test, which accounts for the overlap of the training
sets between splits, detects only the difference in accuracy
($p = 0.04$, 0.06, and 0.09; \sil{table}{12}{Table~S12}). MOFormer could process
1,437 of the MOFs, so it was trained and tested on these MOFs
alone (Section~2.5). On the 1,436 MOFs that all models could process,
CMoNet, trained on the full dataset, has a higher accuracy (0.81 versus
0.71; $p = 0.004$), MCC (0.57 versus 0.35; $p = 0.001$), and ROC-AUC (0.89
versus 0.75; higher in all five splits; $p = 0.008$)
(\hyperref[fig:2]{Figure~\ref*{fig:2}a}). The test MOFs that MOFormer could
not process are those for which no MOFid could be generated; of the 138 among
them that could be compared with a second version of the MOFid, 3 share it
with a MOF in the training or validation set.

The models also differ in training protocol, inputs, and size.
PMTransformer and MOFormer were fine-tuned with the settings
of the original studies without hyperparameter optimization, so these
comparisons reflect their performance under the published protocols rather
than their best attainable performance. None of the
benchmark models encodes partial atomic charges (Section~2.5); CMoNet
uses them both as atom features of its graph and as the potential of its grid. CMoNet also requires no
pretraining, whereas MOFormer and PMTransformer were pretrained on more than
0.4 million and 1.9 million structures, respectively (Section~2.5). It has
0.9 to 3.1 million trainable parameters, depending on the split, compared
with 11.7 million for MOFormer and 86.1 million for PMTransformer, or 4
to 13 and 28 to 97 times fewer within each split. The parameter count does
not measure the cost of the whole workflow: CMoNet requires PACMAN charges and
the electrostatic grid as inputs, and its hyperparameters were selected from
100 trials per split. The benchmark models were fine-tuned without a hyperparameter search.

Small models without charges trained from scratch reached the ROC-AUC of
PMTransformer:
CGCNN and the graph-only model without charges (Section~3.3) reach ROC-AUC of
0.84 and 0.85, compared with 0.84 for PMTransformer. The pretrained
transformer, fine-tuned with its published protocol, was therefore not more
accurate than these small models trained from scratch. Section~3.3 traces the
further gain of CMoNet within the same model, where architecture and training
are fixed. No architecture was trained with and without pretraining, so the
effect of pretraining itself was not tested. The PACMAN charges
are themselves predicted by a crystal graph model trained on DFT-derived
charges,\cite{Zhao2024Pacman} so CMoNet uses information learned from a separate
dataset even though it is not pretrained.

The previously reported classifiers\cite{Wu2025Large} achieved accuracies of up
to 0.78 (a large language model fine-tuned on simplified molecular-input line-entry
system (SMILES) strings) and 0.76 to 0.77
(support vector machines on geometric descriptors). These classifiers, however,
were evaluated on a different dataset of 2,642 MOFs with a single random
split without grouping, in which structures of the same MOF can appear in
both the training and test sets. Their higher accuracies may therefore
reflect the splitting protocol rather than better performance on unseen
MOFs; this effect is examined in Section~3.4.

The confusion matrices (\sil{figure}{5}{Figure~S5}) show that CMoNet
misclassifies fewer MOFs of both classes than PMTransformer: PMTransformer misses
218 of the 573 hydrophilic MOFs, compared with 190 of 574 for CMoNet, and
misclassifies more hydrophobic MOFs (123 versus 100), so it misclassifies
more MOFs in total (341 versus 290). MOFormer misclassifies 202 of the 951
hydrophobic MOFs as hydrophilic and has the lowest accuracy. CGCNN misses
twice as many hydrophilic MOFs as CMoNet (378 versus 190) but misclassifies
fewer hydrophobic MOFs (64 versus 100). For CGCNN, the fraction of MOFs predicted
as hydrophilic ranged from 3\% to 39\% across its 15 runs (five splits with
three random seeds each), compared with 19\% to 35\% for CMoNet. This
variation lowers its accuracy and recall but not its ROC-AUC, which does not depend on
the decision threshold (\sil{table}{13}{Table~S13}). In a screening for hydrophobic MOFs, a
hydrophilic MOF classified as hydrophobic enters the candidate list as a
false positive, whereas a hydrophobic MOF classified as hydrophilic is lost
from it; which error matters more depends on whether later steps of the
screening include water.
Precision is the fraction of MOFs
assigned to a class that belong to it. For the hydrophobic class, the
precision is 0.84 for CMoNet and 0.82 for PMTransformer. For the hydrophilic
class, which a screening for water harvesting would seek, it is 0.79 and 0.74.

The ranking by CMoNet also removes more candidates from a screening
(\hyperref[fig:2]{Figure~\ref*{fig:2}b, c}). A screening for gas separation under humid
conditions keeps the MOFs predicted as hydrophobic, so that water does not
compete with the target gas for the adsorption sites,\cite{Li2016High,Boyd2019Data}
and a screening for water harvesting keeps those predicted as
hydrophilic.\cite{Wang2024InSilico,Zhang2023Metal} With the threshold set to keep 90\% of the
hydrophobic MOFs, CMoNet discards 29\% of the test MOFs, compared with 26\% for
PMTransformer (difference 3.2 percentage points; all five splits; $p = 0.001$), 24\%
for CGCNN ($p = 0.09$), and 20\% for the descriptor RF ($p = 0.002$). A
perfect ranking would discard 41\%. At 95\%, CMoNet and PMTransformer discard
19\% and 18\% ($p = 0.73$), and above 96\% PMTransformer discards slightly
more. The advantage is larger for water harvesting. With the threshold set to
keep 90\% of the hydrophilic MOFs, CMoNet discards 48\% of the test MOFs,
compared with 39\% for PMTransformer (difference 9.5 percentage points; all five
splits; $p = 0.004$), 41\% for CGCNN ($p = 0.048$), and 32\% for the
descriptor RF ($p = 0.004$). A perfect ranking would discard 69\%. At 95\%,
CMoNet discards 36\% and PMTransformer 25\% ($p = 0.02$). This is consistent
with the higher hydrophilic recall of CMoNet at the same specificity
(\sil{table}{14}{Table~S14}). These curves set the threshold on the test predictions and are another
view of the ROC curves (\sil{figure}{2}{Figure~S2a}); the thresholds chosen on the validation sets
for gas separation (Section~3.5) fall on the curve of CMoNet.

\subsection{Ablation Study}

\begin{figure}[!htbp]
\centering
\figfile{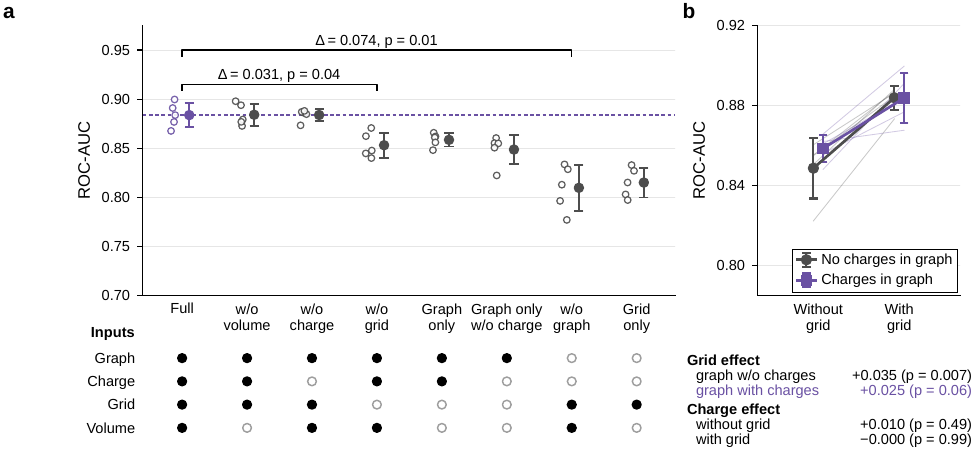}
\caption{Contributions of the inputs of CMoNet (GCCA). (a) Test ROC-AUC of the full
model and its ablation variants. Symbols are as in \hyperref[fig:2]{Figure~\ref*{fig:2}a}, and the dashed line
marks the mean of the full model. Brackets give the mean difference over the
splits and the $p$-value of the corrected resampled $t$-test. Filled circles
below the axis mark the inputs of each model. (b) Charges in the graph and in the grid:
models without and with the grid, with or without the charges in the graph.
Thin lines join the same split; symbols and error bars are the mean and standard
deviation over the splits. The models with the grid also receive the unit cell
volume. Paired differences below the panel are means over the splits with
$p$-values of the corrected resampled $t$-test.}
\label{fig:3}
\end{figure}

The charges improve CMoNet through the electrostatic grid, and the gain
of the grid comes from its potential and field values. To assess the
contribution of each input, we trained seven variants of
CMoNet (GCCA) that exclude one or more inputs (\hyperref[tab:2]{Table~\ref*{tab:2}} and
\hyperref[fig:3]{Figure~\ref*{fig:3}a}). The
variants w/o charge and w/o volume each remove a single input, the charge
embedding or the unit cell volume. Removing a single input leaves the
encoders and pooling unchanged and removes only a small fraction of the
trainable parameters, so w/o volume uses the hyperparameters of the full
model. Because hyperparameters
tuned with the charges could favor the models that use them, the variant w/o
charge was tuned separately for each split with the same search budget as the full
model. This variant removes the charges from the graph only; the
electrostatic grid, which is computed from the same charges, is kept, so
w/o charge still receives charge information through the grid. The variants
w/o grid and w/o graph each remove a whole branch, the grid or the graph.
Because removing a branch also removes its encoder and hyperparameters, these
two variants were tuned separately for each split with the same search budget as the
full model (\sil{table}{15}{Table~S15}). Graph only is w/o grid without the volume, and Grid
only is w/o graph without the volume. Each uses the hyperparameters of the
variant from which it is derived. Graph only w/o charge removes the
charge embedding from Graph only and was also tuned separately for each split.
Like CGCNN, it is a crystal graph model without charges, but it is trained
with the same code and optimization as CMoNet, so it separates the effect of
charge from the other differences between CMoNet and CGCNN. Because Graph only w/o charge receives no
charge information at all, its comparison with Graph only is the most direct
test of the charges. Finally, the mask grid is w/o charge with the four
channels of the grid replaced by a single channel that is 1 at the accessible
points and 0 elsewhere. It keeps the pore geometry that the grid encodes but no
electrostatic information, and it was trained with the hyperparameters of w/o charge.
 \begin{table}[!htbp]
\caption{Classification performance of CMoNet (GCCA) and its ablation
variants on the test sets, computed as in \hyperref[tab:1]{Table~\ref*{tab:1}}. Removed input lists the
inputs omitted from the full model; the hyperparameters of each variant are
described in Section~3.3.}
\label{tab:2}
\centering
\small
\setlength{\tabcolsep}{3.5pt}
\begin{tabular}{llccccc}
\toprule
Model & Removed input & ROC-AUC & Accuracy & F1-score & MCC & Recall \\
\midrule
CMoNet (GCCA) & -- & 0.88 (0.01) & 0.81 (0.01) & 0.80 (0.01) & 0.57 (0.03) & 0.64 (0.05) \\
w/o volume & Volume & 0.88 (0.01) & 0.82 (0.01) & 0.81 (0.01) & 0.59 (0.03) & 0.67 (0.03) \\
w/o charge & \makecell[l]{Charge\\embedding} & 0.88 (0.01) & 0.82 (0.01) & 0.81 (0.01) & 0.58 (0.02) & 0.65 (0.03) \\
w/o grid & Grid branch & 0.85 (0.01) & 0.78 (0.03) & 0.77 (0.04) & 0.52 (0.07) & 0.61 (0.10) \\
Graph only & Grid branch, volume & 0.86 (0.01) & 0.78 (0.03) & 0.77 (0.04) & 0.52 (0.05) & 0.65 (0.07) \\
\makecell[l]{Graph only\\w/o charge} & \makecell[l]{Grid branch, volume,\\charge embedding} & 0.85 (0.02) & 0.78 (0.02) & 0.77 (0.03) & 0.50 (0.05) & 0.57 (0.12) \\
w/o graph & Graph branch & 0.81 (0.02) & 0.76 (0.02) & 0.76 (0.02) & 0.46 (0.04) & 0.60 (0.06) \\
Grid only & Graph branch, volume & 0.82 (0.02) & 0.76 (0.02) & 0.75 (0.02) & 0.46 (0.05) & 0.62 (0.06) \\
\bottomrule
\end{tabular}
\end{table}

Most of the predictive information of CMoNet comes from the crystal graph, and
the grid adds a smaller part. Without the graph (w/o graph),
the ROC-AUC decreased from 0.88 to 0.81 in all five splits (mean difference
0.074; $p = 0.01$), and Grid only reached 0.82. Without the grid, it decreased
by 0.031 (higher in all five splits; $p = 0.043$; bootstrap interval 0.009 to 0.051).
Before the regression models were tuned, we had prespecified a single test of the
grid for CMoNet (Mean), the main model at that time: a difference from w/o grid
of at least 0.01 in ROC-AUC in at least four of the five splits. The criterion
was met (0.017 on average, in four of the five splits), although the difference is
not significant ($p = 0.39$; hierarchical bootstrap interval $-0.009$ to 0.042)
and close to the threshold. The larger difference for CMoNet (GCCA) was not
part of this test. Removing the unit cell volume did not change the
performance (mean difference $-0.000$; $p = 0.96$;
\sil{table}{12}{Table~S12}).

The charges enter CMoNet through two inputs, the atom features of the graph and
the electrostatic grid, and the grid makes the first redundant (\hyperref[fig:3]{Figure~\ref*{fig:3}b}).
Removing the charge embedding from the full model changed neither the
ROC-AUC (0.884 for both; mean difference $-0.000$; corrected $t$-test,
$p = 0.99$) nor the accuracy (0.81 versus 0.82;
\hyperref[tab:2]{Table~\ref*{tab:2}} and \sil{figure}{6}{Figure~S6}), because this variant still
receives the charges through the grid. Without the grid, adding charges to Graph only w/o charge increased the
ROC-AUC from 0.85 to 0.86 in four of the five splits (mean difference 0.010; 95\%
confidence interval of the corrected $t$-test $-0.027$ to 0.046, $p = 0.49$),
so a gain of up to 0.05 cannot be excluded. It also raised the hydrophilic
recall from 0.57 to 0.65 (hierarchical bootstrap interval of the difference
$-0.03$ to 0.19) but not the accuracy (0.78 for both). With mean pooling, removing the charges from the graph
lowered the ROC-AUC by 0.012, also not significantly ($p = 0.47$;
\sil{table}{16}{Table~S16}). Adding the grid raised the ROC-AUC more: by 0.035 without charges
in the graph (0.849 for Graph only w/o charge versus 0.884 for w/o charge; higher in
all five splits; $p = 0.007$) and by 0.025 with them (0.859 for Graph only
versus 0.884 for CMoNet; $p = 0.06$). The variant w/o charge, which receives the charges only
through the grid, also exceeds Graph only, which receives them only in the
graph, by 0.025 (all five splits; $p = 0.025$; \sil{table}{12}{Table~S12}). The two
inputs therefore do not carry the same information.

The gain from the grid comes from its potential and field values and not
from the geometry of the accessible pore space that the grid also encodes. The mask grid
lowered the ROC-AUC of w/o charge from 0.884 to 0.811 (lower in all five
splits, $p = 0.011$) and fell below Graph only w/o charge, which has no grid
(0.849; lower in all five splits, $p = 0.030$; \sil{table}{12}{Table~S12}). With
the auxiliary target averaged over all points of each patch instead of over
the accessible points, it reached 0.818, with the same outcome of both
comparisons ($p = 0.002$ and 0.034). The accessible pore geometry alone
therefore does not account for the 0.035 that the grid adds to Graph only
w/o charge.

Three other charge inputs to Graph only, trained with the same hyperparameters,
tested whether the PACMAN values themselves matter: the mean PACMAN charge of each element, the PACMAN charges
shuffled among atoms of the same element within each structure, and charges
from the extended charge equilibration (EQeq) method\cite{Wilmer2012Extended}
(\sil{table}{17}{Table~S17}). All three reached ROC-AUC values of 0.85, between
those of Graph only w/o charge (0.85) and Graph only (0.86), and the PACMAN
charges were 0.007 to 0.012 better than each of them, differences that were
not significant ($p = 0.09$ to 0.46). An RF on descriptors, by contrast,
improves by 0.026 ($p = 0.009$) when summary statistics of
the PACMAN charges are added (\hyperref[tab:1]{Table~\ref*{tab:1}}), in line with previous work showing that the charges of the framework atoms are important for predicting the adsorption of molecules with dipole or quadrupole moments.\cite{Hung2022Chemistry} With the same statistics of the EQeq charges, the gain was 0.012 (higher in all five splits; $p = 0.07$), smaller than with the PACMAN charges (difference 0.014; $p = 0.04$). The gain of the RF is therefore specific to the PACMAN charges, which were also used to compute the labels, rather than to charge statistics in general.

The Henry's constants were computed with the same PACMAN charges that
the model receives (Section~2.1), so the inputs contain the atoms, positions,
and charges that enter the label calculation. Adding the atomic charges
to the graph nevertheless changed the ROC-AUC by approximately 0.01. The PACMAN
charges are predicted from the crystal graph, so part of the charge
information may already be implied by the composition and bonding that the
graph encodes.

The graph-only models also clarify the comparison with CGCNN in Section~3.2.
Neither Graph only w/o charge nor CGCNN uses charge information. Graph only
w/o charge and CGCNN have similar accuracy (0.78 versus 0.74; $p = 0.21$) and
ROC-AUC (0.85 versus 0.84; higher in four of the five splits; $p = 0.70$).
CMoNet in turn has a higher ROC-AUC than Graph only w/o charge (0.88
versus 0.85; higher in all five splits; $p = 0.005$). Of the difference between
CMoNet and CGCNN in ROC-AUC (0.045), 0.035 therefore lies between Graph only
w/o charge and CMoNet, which differ in the charges, the grid, and the volume,
and of these only the removal of the grid lowered the ROC-AUC of CMoNet.

Two causes may explain why the grid adds 0.02 to 0.03 to the graph and not more, although
water affinity is generally understood to depend on both the local chemistry
around adsorption sites and the global structure of the
pore.\cite{Logan2020Reversible,Shih2025Water} First, the
Henry's constant describes adsorption at low loading, where its value may be
dominated by the most favorable adsorption sites. If so, these sites are
defined largely by local features, such as polar functional groups and atoms with large
partial charges, which the crystal graph with charges encodes explicitly. The global pore structure may
matter more at higher loadings, where water forms clusters, but this regime
is not described by a Henry's constant. This argument applies most
directly to the hydrophilic MOFs, whose $\KH$ was obtained at 100~Pa or
below; for many hydrophobic MOFs, $\KH$ was obtained at 1,000~Pa or higher
(Section~2.1). Second, the grid encoder processes patches of 2.5~\AA{}
without exchanging information between them and without a positional
encoding. The arrangement of the patches therefore enters only through the
pooling. The points near the atoms do not dominate the grid, because it
excludes the points inside the framework, has a fixed spacing, and keeps
differences in magnitude between structures. In IRMOF-1, the points within
1.5~\AA{} of an atomic center make up 19\% of the grid but, being inaccessible
and set to zero, carry 0.5\% of the variance of the potential (\sil{figure}{7}{Figure~S7b}).

For this low-loading property, the local information of the crystal graph is
therefore the main source of predictive information in the representations
tested here, and the grid adds a smaller part. A global electrostatic
representation may matter more for properties governed by pore-scale
interactions, such as water uptake at higher loadings, which can be examined
with the same architecture. For screening by
$\KH$, the graph-only model reaches a ROC-AUC of 0.86, 0.025 below
CMoNet ($p = 0.06$), without computing the grid, which takes approximately half of
the 1~s per structure (\sil{table}{21}{Table~S21}).

\subsection{Effect of Data Leakage}

\begin{figure}[!htbp]
\centering
\figfile{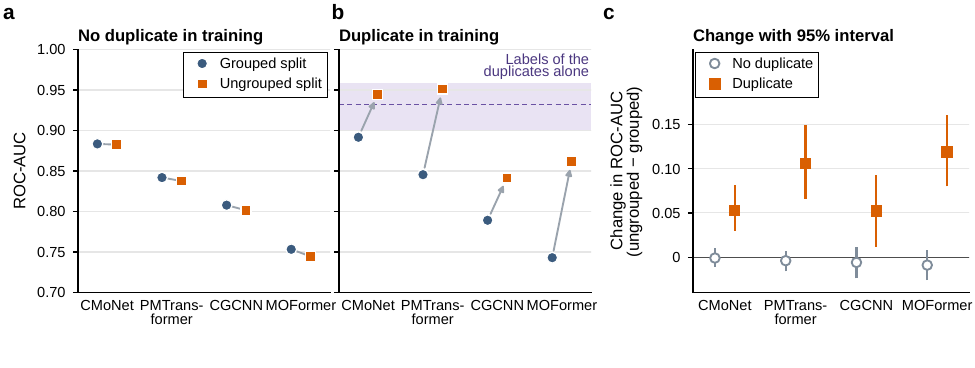}
\caption{Leakage between duplicate structures. (a, b) ROC-AUC of the test MOFs of the
ungrouped splits (a) without and (b) with another structure of the same MOF in
the training or validation set, under the grouped (circles) and ungrouped
(squares) split, with the predictions pooled over the five splits (1,378 and 715
MOF--split pairs; PMTransformer, 1,377 and 715; MOFormer, 1,162 and 617). In (b),
the dashed line and band give the ROC-AUC, with its bootstrap 95\% interval, of
scoring each MOF by the labels of its duplicates in the training and validation
sets. (c) Change in ROC-AUC under the ungrouped split, with 95\% intervals from a
bootstrap over the duplicate groups (\sil{table}{18}{Table~S18}). CMoNet denotes CMoNet (GCCA).}
\label{fig:4}
\end{figure}

Without grouping, every model appears more accurate, and the gain comes
from the test MOFs whose duplicates are in the training data. To examine the
effect of data leakage between duplicate structures, we
repeated the five-fold cross-validation of CMoNet, PMTransformer,
CGCNN, and MOFormer with ungrouped splits, which ignore the duplicate groups.
The ungrouped splits were stratified by class and had the same training,
validation, and test set sizes as the grouped splits. Each ungrouped
split used the hyperparameters selected for the corresponding grouped
split, whose training and validation MOFs overlap the ungrouped test set,
which may slightly favor the ungrouped models. As a result, only the splitting differed between the two comparisons,
together with two consequences of not grouping: the loss has no group weights,
so the effective class balance changes, and the validation ROC-AUC used to
select the epoch is computed per structure rather than per MOF. Under the ungrouped splits, 34\% of the
test MOFs had another deposited structure of the same MOF in the training or
validation set, compared with none under the grouped splits. ROC-AUC
increased for all four models by 0.02 to 0.04 in the mean of the split
averages (\sil{figure}{8}{Figure~S8c}). Accuracy and weighted F1-score increased by 0.03 to
0.05 for CMoNet, PMTransformer, and MOFormer (\sil{figure}{8}{Figure~S8a, b}). The accuracy of CGCNN increased by 0.01, although its ROC-AUC
increased by 0.03, consistent with its unstable decision threshold (Section~3.2).
Because the effective class weighting also changes under the ungrouped
splits, part of the gain in accuracy may come from the position of the
decision threshold; the ROC-AUC, which does not depend on it, is the more
reliable measure of the leakage.
Because a MOF with several deposited structures can be tested in more
than one ungrouped split, the split averages (\sil{figure}{8}{Figure~S8}) weight
such MOFs more heavily. When each MOF is counted once over all five splits,
the increase in ROC-AUC is smaller: 0.011 for CMoNet (bootstrap 95\%
confidence interval $-0.006$ to 0.027) and 0.010 to 0.016 for the other models,
and all intervals include zero. The comparison of the same MOFs in \hyperref[fig:4]{Figure~\ref*{fig:4}} does not
depend on this weighting.

Because the ungrouped split also changes which structures are tested, the
increase could in principle reflect a different composition of the test sets
rather than leakage. To separate these effects, we divided the test MOFs of
the ungrouped splits according to whether another structure of the same MOF
was in the training or validation set and evaluated the same MOFs under the
grouped splits (\hyperref[fig:4]{Figure~\ref*{fig:4}}). No model was retrained for this
analysis. For each MOF, we used the prediction from the grouped split in
which that MOF was in the test set. For MOFs without such a duplicate,
ROC-AUC did not change between the two splits ($-0.009$ to $-0.001$; for
CMoNet, 0.88 under both splits, with a cluster bootstrap 95\% confidence
interval of the change of $-0.011$ to 0.010; \hyperref[fig:4]{Figure~\ref*{fig:4}a, c}). For MOFs with a duplicate in the training or validation set,
ROC-AUC under the ungrouped split was 0.05 to 0.12 higher than under the
grouped split, reaching 0.94 for CMoNet and 0.95 for PMTransformer
(\hyperref[fig:4]{Figure~\ref*{fig:4}b, c}). The
difference between the two changes is positive for all four models, with
intervals that exclude zero (CMoNet 0.054, 0.028 to 0.084; PMTransformer
0.110; CGCNN 0.058; MOFormer 0.128; \sil{table}{18}{Table~S18}). With the
split average instead of the pooled ROC-AUC, the difference is positive in
all five splits for all four models (CMoNet 0.055; corrected $t$-test, $p = 0.04$),
although for CGCNN it is not significant ($p = 0.08$). The increase under the ungrouped split is
therefore concentrated in test MOFs whose duplicates were seen during
training. Because the two subsets contain different MOFs, their values are
not compared with each other.

Two further analyses indicate that the models reuse the labels of the
duplicates. First, scoring each of these MOFs by the fraction of hydrophilic
structures of the same MOF in the training and validation sets, without any
model, gives a ROC-AUC of 0.93 (0.90 to 0.96; dashed line in \hyperref[fig:4]{Figure~\ref*{fig:4}b}), close to CMoNet (0.94) and
PMTransformer (0.95) under the ungrouped split. Second, for the 27 MOFs whose
duplicates all carry the opposite label, the ungrouped split lowered the
accuracy of PMTransformer, CGCNN, and MOFormer (from 0.48 to 0.37, from 0.48
to 0.41, and from 0.56 to 0.32) and raised that of CMoNet from 0.41 to 0.52,
a change of three MOFs. For the 598 MOFs whose
duplicates carry the same label, the accuracy of CMoNet increased from 0.88 to
0.94 (\sil{table}{19}{Table~S19}).

Sharing the metal and linker with a training MOF, but not its net, did not
make the structure-based models more accurate. The duplicate groups are defined by the
MOFid together with the net topology, so a MOF with the same metal and
linker but a different net is treated as a different MOF. Within the
grouped splits, CMoNet, PMTransformer, and CGCNN were not more accurate
for test MOFs whose metal and linker occur in the training set with another
net (ROC-AUC 0.88 for both subsets for CMoNet), whereas MOFormer, which
represents a MOF by its MOFid string, was (0.82 versus 0.74;
\sil{table}{19}{Table~S19}).

The increase for MOFs with a duplicate occurred for all four models,
although they represent MOFs by text strings, crystal graphs, or energy
grids, so each of these representations allows a model to benefit
from another structure of the same MOF seen during training. Because an
ungrouped split inflates performance in this way, the accuracies reported for
the previous classifiers\cite{Wu2025Large} (up to 0.78) may overestimate their
performance on unseen MOFs. Under ungrouped splits, CMoNet itself reaches an
accuracy of 0.84, or 0.86 when each deposited structure is counted separately
as in the study of these classifiers. Duplicate structures therefore need to
be grouped by MOF identity before MOF databases are split.
Grouping by structural identity has been recommended before, for example
in the mofdscribe library, which splits CoRE MOF structures by a hash of their
scaffold;\cite{Jablonka2023Ecosystem} the present results give the size of the effect for a
water-affinity label. The two splits also answer different questions: the
grouped split estimates the performance on MOFs not seen during
training, whereas the ungrouped split estimates the performance on new
depositions of MOFs already in the training set, whose labels are already
available in the database.

\subsection{Practical Use and Generalization}

CMoNet reduces the number of simulations in a screening, and outside the
conditions of the cross-validation it is less accurate on MOFs reported after
the training data, as every model is. Adding MOFs with OMS to the training
data did not lower its accuracy on the other MOFs.

CMoNet can serve as a prescreening filter that discards MOFs without simulation:
those predicted as hydrophilic in a screening for gas separation under humid
conditions, and those predicted as hydrophobic in a screening for water
harvesting. For gas separation, the threshold on the predicted $\log_{10}\KH$ was
chosen on the validation set of each split to keep 95\% of the hydrophobic MOFs.
With this threshold, 21\% (standard deviation 2\%) of the test
MOFs are discarded and 94\% of the hydrophobic MOFs are kept; for a target
of 90\%, 29\% are discarded (\sil{table}{20}{Table~S20} and diamonds in \hyperref[fig:2]{Figure~\ref*{fig:2}b}). Of the discarded MOFs, 83\%
and 77\% are hydrophilic. For water harvesting, keeping 90\% of the
hydrophilic MOFs discards 48\% of the test MOFs (\hyperref[fig:2]{Figure~\ref*{fig:2}c}). A rule with a reject option leaves an intermediate range
of predicted values undecided and assigns 59\% of the test MOFs automatically.
Its precision on the test sets (0.91 for the hydrophobic and 0.92 for the
hydrophilic class), however, falls below the 0.95 for which the thresholds were chosen
on the validation sets. CMoNet is therefore useful as a prescreening filter that
removes a fifth to a half of the candidates before simulation, depending on the
screening, not as a replacement for it. The MOFs kept still need the water
isotherm, because the classes describe the affinity at low pressure and not
the pressure of pore filling or the uptake (Section~2.1).

In a screening for hydrophobic MOFs, the time saved is larger than the fraction
of MOFs discarded, because MOFs with higher $\KH$ take longer to simulate
(Spearman correlation between the Widom insertion time and $\log_{10}\KH$ of 0.77 for
the 30 structures of \sil{table}{21}{Table~S21}). The discarded MOFs account
for an estimated 44\% of the simulation time for the 95\% target and 59\% for
the 90\% target. Computing the inputs and the prediction takes approximately 1~s per
structure (sum of the median times of the steps for 30 structures on one CPU core), compared with 120~s
for a Widom insertion calculation of $\KH$ to a relative error of 10\%
(\sil{table}{21}{Table~S21}). Including this cost, the prescreening filter would
shorten the Widom insertion step of a screening for hydrophobic MOFs by an estimated
factor of 1.8 for the 95\% target and 2.4 for the 90\% target; these estimates
rest on few structures with high $\KH$. In a screening for water harvesting,
the discarded MOFs have low $\KH$ and take less time to simulate, so the time
saved is smaller than their fraction of the candidates.

A grouped split still tests MOFs that were deposited during the same
period as the training MOFs. To estimate the performance on MOFs reported
later, we used a time split: the models were trained on the MOFs first deposited before 2019 and
tested on those first deposited from 2019 to 2024 (454 MOFs; 60
structures without a deposition year were excluded; \sil{table}{22}{Table~S22}). All models were
less accurate on these MOFs than under the grouped splits, with ROC-AUC
lower by 0.04 to 0.11. CMoNet (0.82), Graph only (0.82), and Graph only w/o charge
(0.81) did not differ significantly, and these three
models exceeded CGCNN (0.76), PMTransformer (0.74), and the
descriptor RF (0.72) by 0.05 to 0.13 (bootstrap 95\% intervals
excluding zero). The decrease was largest for the pretrained PMTransformer and
occurred for all models, so it reflects a difference between older and newer
MOFs rather than a weakness of one model, and the graph models trained with the
CMoNet code kept their advantage over the other models. Adding the
charges to the graph-only model did not change its ROC-AUC significantly on
this split.

Because the comparison with cross-validation involves training
sets of different size and composition, we also held out one fifth of the
MOFs first deposited before 2019 (232 MOFs) and tested the models trained on
the remaining older MOFs both on these held-out MOFs and on the newer MOFs
(\sil{table}{22}{Table~S22}). For every model, the ROC-AUC on the newer MOFs
was 0.08 to 0.15 lower than on the held-out older MOFs (CMoNet 0.88 versus
0.78; bootstrap 95\% intervals excluding zero), and the decrease was again largest
for PMTransformer (0.15). The newer MOFs differ from the older ones in two
respects: more of them lie within 0.5 log units of the threshold (19\% versus
13\% of the structures), and their linker combinations rarely occur among the
older training MOFs (0.7\% versus 13\% of the held-out older structures).
Graph only trained and tested on the newer MOFs alone, by five-fold
cross-validation with fewer than a third as many training structures,
reached 0.74, so a model trained on newer MOFs does not remove the gap
either. The decrease therefore reflects both MOFs that are harder to classify and
chemistry not seen during training, which these data do not separate.
Cross-validated values, including those in
\hyperref[tab:1]{Table~\ref*{tab:1}}, therefore overestimate the performance on
MOFs reported after the training data.

The dataset excludes MOFs with OMS (Section~2.1). To test
whether this selection affects the conclusions, we also trained CMoNet and Graph
only on the 5,126 labeled CR MOFs with a Henry's constant with the same procedure. The ROC-AUC of CMoNet on the
non-OMS test MOFs (0.90) was not lower than that of the model trained on the
non-OMS MOFs alone (0.88), and the OMS MOFs were classified with a ROC-AUC of
0.92 (\sil{table}{23}{Table~S23}). Among the non-OMS MOFs, structures with
lanthanides (Ln), yttrium (Y), or scandium (Sc) make up 51\% of those with $\log_{10} \KH > 0$ and
85\% of those with $\log_{10} \KH > 2$. Removing them from the test sets or
from all sets changed the ROC-AUC of CMoNet by at most 0.005 and that of Graph only by at most 0.007. Neither exclusion
therefore drives the conclusions. The high ROC-AUC for the OMS MOFs does not
show that their labels are reliable, because the force field describes
water at OMS poorly (Section~2.1).

\section{Conclusion}

Framework charges improve a deep learning model of MOF water affinity when
they enter as the electrostatic potential and field in the pores. CMoNet,
trained from scratch, reached a ROC-AUC of 0.88 on 2,674 experimental MOFs
without OMS under grouped cross-validation, above the pretrained transformers
MOFormer and PMTransformer. The gain over a crystal graph alone came from the
potential and field values on the grid: a grid that kept only the accessible
pore space lowered the ROC-AUC, and charges on the atoms added nothing once the
grid was present. For water, whose adsorption is dominated by electrostatics, a
small model that receives the charges as a pore potential therefore ranked MOFs
better than larger pretrained models whose inputs do not encode
electrostatics.

In practice, CMoNet works as a prescreening filter before simulation. At
approximately 1~s per structure, it discarded a fifth to a half of the
candidates, depending on the application, while keeping 90\% to 94\% of the
MOFs sought. The MOFs kept still need a water isotherm, because the classes
describe the water affinity only at low pressure.

Two results concern the evaluation of any model trained on a MOF database.
Duplicate structures of the same MOF need to be grouped before the database is
split, because a model otherwise recovers the labels of the duplicates seen in
training. Cross-validated values are upper bounds, because every model was less
accurate on MOFs reported after the training data.

Several questions remain open. The labels were computed with the same
charges that the model receives, so the gain from the grid still needs to be
confirmed with labels from experiments or from a different charge model. CMoNet
was trained only on experimental MOFs without OMS and has not been applied to
hypothetical MOFs. The effect of pretraining itself was not tested. Because the
electrostatic grid depends on the framework alone and not on an adsorbate
model, the same grid can serve as an input for other polar adsorbates and for
properties at higher loading, such as the pressure of pore filling.

\section*{Data and Software Availability}
The crystal structures, partial atomic charges, Henry's constants of water,
and OMS annotations used in this study were obtained from the
CoRE MOF 2024 database.\cite{Zhao2025Core} The code for constructing the crystal graphs
with charges, generating the electrostatic grids, splitting the data, and
training, tuning, and evaluating CMoNet is available at
\url{https://github.com/Chung-Research-Group/CMoNet}, together with the
trained model weights. The repository also provides, for each structure,
the CoRE MOF 2024 identifier, label, Henry's constant, OMS flag,
results of the four CR checks, MOFid, CrystalNets topology, and
duplicate-group assignment, together with the grouped and ungrouped
splits, the run configurations, the test predictions of every run, and the
scripts that produce every table and figure. The benchmark models were run
with wrappers around their original public code\cite{Xie2018Crystal,Cao2023Moformer,Park2023Enhancing} that apply
the same splits, weighted loss, and checkpoint selection described in
Section~2.5; these wrappers are included in the repository. The software
dependencies and their versions are listed in the repository.

\begin{suppinfo}
The Supporting Information is available free of charge at \url{https://pubs.acs.org/doi/}.
\begin{itemize}
\item Criteria used to identify CR structures and the number of structures removed by each method (\sil{table}{1}{Table~S1}); convergence of the Ewald real space sum (\sil{table}{2}{Table~S2}); selection of the pooling strategy (\sil{table}{3}{Table~S3}); evaluation per structure, per MOF, and per group (\sil{table}{4}{Table~S4}); hyperparameter search space for CMoNet (\sil{table}{5}{Table~S5}); classification versus regression on $\log_{10}\KH$ (\sil{table}{6}{Table~S6}); hyperparameter search space for CGCNN (\sil{table}{7}{Table~S7}); fine-tuning settings of the pretrained benchmark models (\sil{table}{8}{Table~S8}); class composition of the cross-validation folds by structure and by MOF (\sil{figure}{1}{Figure~S1}); ROC curves and misclassification by distance from the threshold (\sil{figure}{2}{Figure~S2}); exclusion of groups with both labels (\sil{table}{9}{Table~S9}); distributions of the geometric descriptors for hydrophobic and hydrophilic MOFs (\sil{figure}{3}{Figure~S3}); metals and topologies of hydrophobic and hydrophilic MOFs (\sil{figure}{4}{Figure~S4}); optimal hyperparameters of CMoNet in each split (\sil{table}{10}{Table~S10}); optimal hyperparameters of CGCNN in each split (\sil{table}{11}{Table~S11}); pairwise statistical comparisons between models (\sil{table}{12}{Table~S12}); ROC-AUC, accuracy, and percentage of MOFs predicted as hydrophilic for each model in each split (\sil{table}{13}{Table~S13}); threshold-independent metrics (\sil{table}{14}{Table~S14}); confusion matrices of the pooling strategies and benchmark models (\sil{figure}{5}{Figure~S5}); optimal hyperparameters of the separately tuned ablation variants (\sil{table}{15}{Table~S15}); confusion matrices of the ablation variants (\sil{figure}{6}{Figure~S6}); ablations of the inputs with mean pooling (\sil{table}{16}{Table~S16}); Graph only with alternative charges (\sil{table}{17}{Table~S17}); electrostatic grid of IRMOF-1 (\sil{figure}{7}{Figure~S7}); accuracy, weighted F1-score, and ROC-AUC under grouped and ungrouped splits (\sil{figure}{8}{Figure~S8}); confidence intervals of the leakage analysis (\sil{table}{18}{Table~S18}); predictions for MOFs with duplicates of opposite label and for MOFs sharing metal and linker (\sil{table}{19}{Table~S19}); simulations saved by prescreening (\sil{table}{20}{Table~S20}); computing time per structure (\sil{table}{21}{Table~S21}); time split by deposition year (\sil{table}{22}{Table~S22}); training with MOFs with OMS and without Ln, Y, and Sc (\sil{table}{23}{Table~S23})
(PDF)
\end{itemize}
\end{suppinfo}

\section*{Author Information}
\subsection*{Corresponding Author}
Yongchul G. Chung -- School of Chemical Engineering, Pusan National
University, Busan 46241, Republic of Korea; Graduate School of Data Science,
Pusan National University, Busan 46241, Republic of Korea;
orcid.org/0000-0002-7756-0589; Email: drygchung@gmail.com
\subsection*{Authors}
Sunghyun Yoon -- School of Chemical Engineering, Pusan National University,
Busan 46241, Republic of Korea\\
Juhwan Noh -- Department of AI Convergence Computational Science, Pusan
National University, Busan 46241, Republic of Korea
\subsection*{Author Contributions}
S.Y.: methodology, formal analysis, investigation, data curation,
writing--original draft, writing--review \& editing, visualization.
J.N.: writing--review \& editing.
Y.G.C.: conceptualization, methodology, formal analysis, investigation,
resources, writing--original draft, writing--review \& editing, supervision,
project administration, funding acquisition.
\subsection*{Notes}
The authors declare no competing financial interest.

\begin{acknowledgement}
S.Y. and Y.G.C. acknowledge the National Research Foundation of Korea (NRF)
for financial support from a grant funded by the Korea government (MSIT)
(RS-2024-00449431). The authors acknowledge the computational resources
provided by KISTI (KSC-2025-CRE-0496). During the preparation of this work,
the authors used Claude (Anthropic) to revise and edit the text, to check the
consistency of the reported numbers, and to prepare the figures and the TOC
graphic. After using this tool, the authors reviewed and edited the content as
needed and take full responsibility for the content of the publication.
\end{acknowledgement}

\bibliography{references}

\providecommand{\latin}[1]{#1}
\makeatletter
\providecommand{\doi}
  {\begingroup\let\do\@makeother\dospecials
  \catcode`\{=1 \catcode`\}=2 \doi@aux}
\providecommand{\doi@aux}[1]{\endgroup\texttt{#1}}
\makeatother
\providecommand*\mcitethebibliography{\thebibliography}
\csname @ifundefined\endcsname{endmcitethebibliography}
  {\let\endmcitethebibliography\endthebibliography}{}
\begin{mcitethebibliography}{97}
\providecommand*\natexlab[1]{#1}
\providecommand*\mciteSetBstSublistMode[1]{}
\providecommand*\mciteSetBstMaxWidthForm[2]{}
\providecommand*\mciteBstWouldAddEndPuncttrue
  {\def\EndOfBibitem{\unskip.}}
\providecommand*\mciteBstWouldAddEndPunctfalse
  {\let\EndOfBibitem\relax}
\providecommand*\mciteSetBstMidEndSepPunct[3]{}
\providecommand*\mciteSetBstSublistLabelBeginEnd[3]{}
\providecommand*\EndOfBibitem{}
\mciteSetBstSublistMode{f}
\mciteSetBstMaxWidthForm{subitem}{(\alph{mcitesubitemcount})}
\mciteSetBstSublistLabelBeginEnd
  {\mcitemaxwidthsubitemform\space}
  {\relax}
  {\relax}

\bibitem[Yaghi \latin{et~al.}(2019)Yaghi, Kalmutzki, and
  Diercks]{Yaghi2019Introduction}
Yaghi,~O.~M.; Kalmutzki,~M.~J.; Diercks,~C.~S. \emph{Introduction to Reticular
  Chemistry: Metal-Organic Frameworks and Covalent Organic Frameworks};
  Wiley-VCH: Weinheim, 2019\relax
\mciteBstWouldAddEndPuncttrue
\mciteSetBstMidEndSepPunct{\mcitedefaultmidpunct}
{\mcitedefaultendpunct}{\mcitedefaultseppunct}\relax
\EndOfBibitem
\bibitem[Wright \latin{et~al.}(2025)Wright, Kapelewski, Marx, Farha, and
  Morris]{Wright2025Transitioning}
Wright,~A.~M.; Kapelewski,~M.~T.; Marx,~S.; Farha,~O.~K.; Morris,~W.
  Transitioning metal--organic frameworks from the laboratory to market through
  applied research. \emph{Nat. Mater.} \textbf{2025}, \emph{24}, 178--187, DOI:
  \doi{10.1038/s41563-024-01947-4}\relax
\mciteBstWouldAddEndPuncttrue
\mciteSetBstMidEndSepPunct{\mcitedefaultmidpunct}
{\mcitedefaultendpunct}{\mcitedefaultseppunct}\relax
\EndOfBibitem
\bibitem[Gopalsamy \latin{et~al.}(2024)Gopalsamy, Fan, Naskar, Magnin, and
  Maurin]{Gopalsamy2024Engineering}
Gopalsamy,~K.; Fan,~D.; Naskar,~S.; Magnin,~Y.; Maurin,~G. Engineering of an
  Isoreticular Series of CALF-20 Metal--Organic Frameworks for
  CO\textsubscript{2} Capture. \emph{ACS Appl. Eng. Mater.} \textbf{2024},
  \emph{2}, 96--103, DOI: \doi{10.1021/acsaenm.3c00622}\relax
\mciteBstWouldAddEndPuncttrue
\mciteSetBstMidEndSepPunct{\mcitedefaultmidpunct}
{\mcitedefaultendpunct}{\mcitedefaultseppunct}\relax
\EndOfBibitem
\bibitem[Zhang \latin{et~al.}(2025)Zhang, Palakkal, Wu, Jiang, and
  Jiang]{Zhang2025Discovering}
Zhang,~Z.; Palakkal,~A.~S.; Wu,~X.; Jiang,~J.; Jiang,~Z. Discovering
  Ultra-Stable Metal--Organic Frameworks for CO\textsubscript{2} Capture from A
  Wet Flue Gas: Integrating Machine Learning and Molecular Simulation.
  \emph{Environ. Sci. Technol.} \textbf{2025}, \emph{59}, 9123--9133, DOI:
  \doi{10.1021/acs.est.5c00768}\relax
\mciteBstWouldAddEndPuncttrue
\mciteSetBstMidEndSepPunct{\mcitedefaultmidpunct}
{\mcitedefaultendpunct}{\mcitedefaultseppunct}\relax
\EndOfBibitem
\bibitem[Kwon \latin{et~al.}(2025)Kwon, Gibaldi, Pai, Rajendran, and
  Woo]{Kwon2025Identification}
Kwon,~O.; Gibaldi,~M.; Pai,~K.~N.; Rajendran,~A.; Woo,~T.~K. Identification of
  Metal--Organic Frameworks for near Practical Energy Limit CO\textsubscript{2}
  Capture from Wet Flue Gases: An Integrated Atomistic and Process Simulation
  Screening of Experimental MOFs. \emph{ACS Cent. Sci.} \textbf{2025},
  \emph{11}, 1438--1451, DOI: \doi{10.1021/acscentsci.5c00777}\relax
\mciteBstWouldAddEndPuncttrue
\mciteSetBstMidEndSepPunct{\mcitedefaultmidpunct}
{\mcitedefaultendpunct}{\mcitedefaultseppunct}\relax
\EndOfBibitem
\bibitem[Luo \latin{et~al.}(2026)Luo, Gibaldi, Rostom, Symonds, Hughes, and
  Woo]{Luo2026High}
Luo,~J.; Gibaldi,~M.; Rostom,~S.; Symonds,~R.~T.; Hughes,~R.~W.; Woo,~T.~K.
  High-Throughput Screening of Experimental Metal--organic Frameworks for High
  Water Content Syngas Hydrogen Purification under Pressure Swing Adsorption
  Conditions. \emph{ACS Appl. Mater. Interfaces} \textbf{2026}, \emph{18},
  5146--5158, DOI: \doi{10.1021/acsami.5c19342}\relax
\mciteBstWouldAddEndPuncttrue
\mciteSetBstMidEndSepPunct{\mcitedefaultmidpunct}
{\mcitedefaultendpunct}{\mcitedefaultseppunct}\relax
\EndOfBibitem
\bibitem[Kim \latin{et~al.}(2022)Kim, Han, Lee, Kang, Yoon, Park, Shin, Kim,
  Chung, and Bae]{Kim2022Discovery}
Kim,~S.-Y.; Han,~S.; Lee,~S.; Kang,~J.~H.; Yoon,~S.; Park,~W.; Shin,~M.~W.;
  Kim,~J.; Chung,~Y.~G.; Bae,~Y.-S. Discovery of High-Performing Metal--Organic
  Frameworks for On-Board Methane Storage and Delivery via LNG--ANG Coupling:
  High-Throughput Screening, Machine Learning, and Experimental Validation.
  \emph{Adv. Sci.} \textbf{2022}, \emph{9}, 2201559, DOI:
  \doi{10.1002/advs.202201559}\relax
\mciteBstWouldAddEndPuncttrue
\mciteSetBstMidEndSepPunct{\mcitedefaultmidpunct}
{\mcitedefaultendpunct}{\mcitedefaultseppunct}\relax
\EndOfBibitem
\bibitem[Lin \latin{et~al.}(2024)Lin, Yang, Hsu, Zhang, Welton, Afolabi, Loo,
  and Zhou]{Lin2024Metal}
Lin,~H.; Yang,~Y.; Hsu,~Y.-C.; Zhang,~J.; Welton,~C.; Afolabi,~I.; Loo,~M.;
  Zhou,~H.-C. Metal--Organic Frameworks for Water Harvesting and Concurrent
  Carbon Capture: A Review for Hygroscopic Materials. \emph{Adv. Mater.}
  \textbf{2024}, \emph{36}, 2209073, DOI: \doi{10.1002/adma.202209073}\relax
\mciteBstWouldAddEndPuncttrue
\mciteSetBstMidEndSepPunct{\mcitedefaultmidpunct}
{\mcitedefaultendpunct}{\mcitedefaultseppunct}\relax
\EndOfBibitem
\bibitem[Yoon \latin{et~al.}(2025)Yoon, Mun, Ga, Park, Lee, and
  Chung]{Yoon2025Modeling}
Yoon,~S.; Mun,~H.; Ga,~S.; Park,~J.; Lee,~I.; Chung,~Y.~G. Modeling, screening,
  and techno-economic evaluation of metal--organic frameworks for boil-off gas
  capture during intercontinental transportation of LNG. \emph{Chem. Eng. J.}
  \textbf{2025}, \emph{507}, 160517, DOI: \doi{10.1016/j.cej.2025.160517}\relax
\mciteBstWouldAddEndPuncttrue
\mciteSetBstMidEndSepPunct{\mcitedefaultmidpunct}
{\mcitedefaultendpunct}{\mcitedefaultseppunct}\relax
\EndOfBibitem
\bibitem[Kim \latin{et~al.}(2025)Kim, Lee, An, Furukawa, Jeong, Kim, Long,
  Jeong, and Lee]{Kim2025Machine}
Kim,~W.-T.; Lee,~W.-G.; An,~H.-E.; Furukawa,~H.; Jeong,~W.; Kim,~S.-C.;
  Long,~J.~R.; Jeong,~S.; Lee,~J.-H. Machine learning-assisted design of
  metal--organic frameworks for hydrogen storage: A high-throughput screening
  and experimental approach. \emph{Chem. Eng. J.} \textbf{2025}, \emph{507},
  160766, DOI: \doi{10.1016/j.cej.2025.160766}\relax
\mciteBstWouldAddEndPuncttrue
\mciteSetBstMidEndSepPunct{\mcitedefaultmidpunct}
{\mcitedefaultendpunct}{\mcitedefaultseppunct}\relax
\EndOfBibitem
\bibitem[Harriman \latin{et~al.}(2025)Harriman, Ke, Vlugt, Howarth, and
  Simon]{Harriman2025Optimizing}
Harriman,~C.; Ke,~Q.; Vlugt,~T. J.~H.; Howarth,~A.~J.; Simon,~C.~M. Optimizing
  Mixtures of Metal--Organic Frameworks for Robust and Bespoke Passive
  Atmospheric Water Harvesting. \emph{ACS Eng. Au} \textbf{2025}, \emph{5},
  707--725, DOI: \doi{10.1021/acsengineeringau.5c00051}\relax
\mciteBstWouldAddEndPuncttrue
\mciteSetBstMidEndSepPunct{\mcitedefaultmidpunct}
{\mcitedefaultendpunct}{\mcitedefaultseppunct}\relax
\EndOfBibitem
\bibitem[Gu \latin{et~al.}(2022)Gu, Anjali, Yoon, Choe, Chung, and
  Park]{Gu2022Defect}
Gu,~Y.; Anjali,~B.~A.; Yoon,~S.; Choe,~Y.; Chung,~Y.~G.; Park,~D.-W.
  Defect-engineered MOF-801 for cycloaddition of CO\textsubscript{2} with
  epoxides. \emph{J. Mater. Chem. A} \textbf{2022}, \emph{10}, 10051--10061,
  DOI: \doi{10.1039/D2TA00503D}\relax
\mciteBstWouldAddEndPuncttrue
\mciteSetBstMidEndSepPunct{\mcitedefaultmidpunct}
{\mcitedefaultendpunct}{\mcitedefaultseppunct}\relax
\EndOfBibitem
\bibitem[Adamji \latin{et~al.}(2023)Adamji, Nandy, Kevlishvili, Román-Leshkov,
  and Kulik]{Adamji2023Computational}
Adamji,~H.; Nandy,~A.; Kevlishvili,~I.; Román-Leshkov,~Y.; Kulik,~H.~J.
  Computational Discovery of Stable Metal--Organic Frameworks for
  Methane-to-Methanol Catalysis. \emph{J. Am. Chem. Soc.} \textbf{2023},
  \emph{145}, 14365--14378, DOI: \doi{10.1021/jacs.3c03351}\relax
\mciteBstWouldAddEndPuncttrue
\mciteSetBstMidEndSepPunct{\mcitedefaultmidpunct}
{\mcitedefaultendpunct}{\mcitedefaultseppunct}\relax
\EndOfBibitem
\bibitem[Gu \latin{et~al.}(2024)Gu, Yoon, Babu, Chung, and Park]{Gu2024Linker}
Gu,~Y.; Yoon,~S.; Babu,~R.; Chung,~Y.~G.; Park,~D.-W. Linker-defect assisted
  catalytic fixation of CO\textsubscript{2} in a dual-linker metal--organic
  framework. \emph{React. Kinet., Mech. Catal.} \textbf{2024}, \emph{137},
  2197--2213, DOI: \doi{10.1007/s11144-024-02656-4}\relax
\mciteBstWouldAddEndPuncttrue
\mciteSetBstMidEndSepPunct{\mcitedefaultmidpunct}
{\mcitedefaultendpunct}{\mcitedefaultseppunct}\relax
\EndOfBibitem
\bibitem[Xie \latin{et~al.}(2025)Xie, Khoshooei, Mandal, Vornholt, Hofmann,
  Tufaro, Kirlikovali, Grimes, Lee, Su, and {\relax
  et~al.}]{Xie2025Introducing}
Xie,~H.; Khoshooei,~M.~A.; Mandal,~M.; Vornholt,~S.~M.; Hofmann,~J.;
  Tufaro,~L.~M.; Kirlikovali,~K.~O.; Grimes,~D.~A.; Lee,~S.; Su,~S.; {\relax
  et~al.} Introducing metal--sulfur active sites in metal--organic frameworks
  via post-synthetic modification for hydrogenation catalysis. \emph{Nat.
  Chem.} \textbf{2025}, \emph{17}, 1514--1523, DOI:
  \doi{10.1038/s41557-025-01876-y}\relax
\mciteBstWouldAddEndPuncttrue
\mciteSetBstMidEndSepPunct{\mcitedefaultmidpunct}
{\mcitedefaultendpunct}{\mcitedefaultseppunct}\relax
\EndOfBibitem
\bibitem[Kim \latin{et~al.}(2017)Kim, Yang, Rao, Narayanan, Kapustin, Furukawa,
  Umans, Yaghi, and Wang]{Kim2017Water}
Kim,~H.; Yang,~S.; Rao,~S.~R.; Narayanan,~S.; Kapustin,~E.~A.; Furukawa,~H.;
  Umans,~A.~S.; Yaghi,~O.~M.; Wang,~E.~N. Water Harvesting from Air with
  Metal--Organic Frameworks Powered by Natural Sunlight. \emph{Science}
  \textbf{2017}, \emph{356}, 430--434, DOI: \doi{10.1126/science.aam8743}\relax
\mciteBstWouldAddEndPuncttrue
\mciteSetBstMidEndSepPunct{\mcitedefaultmidpunct}
{\mcitedefaultendpunct}{\mcitedefaultseppunct}\relax
\EndOfBibitem
\bibitem[Hanikel \latin{et~al.}(2021)Hanikel, Pei, Chheda, Lyu, Jeong, Sauer,
  Gagliardi, and Yaghi]{Hanikel2021Evolution}
Hanikel,~N.; Pei,~X.; Chheda,~S.; Lyu,~H.; Jeong,~W.; Sauer,~J.; Gagliardi,~L.;
  Yaghi,~O.~M. Evolution of Water Structures in Metal--Organic Frameworks for
  Improved Atmospheric Water Harvesting. \emph{Science} \textbf{2021},
  \emph{374}, 454--459, DOI: \doi{10.1126/science.abj0890}\relax
\mciteBstWouldAddEndPuncttrue
\mciteSetBstMidEndSepPunct{\mcitedefaultmidpunct}
{\mcitedefaultendpunct}{\mcitedefaultseppunct}\relax
\EndOfBibitem
\bibitem[Zhao \latin{et~al.}(2025)Zhao, Brabson, Chheda, Huang, Kim, Liu,
  Mochida, Pham, Prerna, Terrones, and {\relax et~al.}]{Zhao2025Core}
Zhao,~G.; Brabson,~L.~M.; Chheda,~S.; Huang,~J.; Kim,~H.; Liu,~K.; Mochida,~K.;
  Pham,~T.~D.; Prerna; Terrones,~G.~G.; {\relax et~al.} CoRE MOF DB: A curated
  experimental metal-organic framework database with machine-learned properties
  for integrated material-process screening. \emph{Matter} \textbf{2025},
  \emph{8}, 102140, DOI: \doi{10.1016/j.matt.2025.102140}\relax
\mciteBstWouldAddEndPuncttrue
\mciteSetBstMidEndSepPunct{\mcitedefaultmidpunct}
{\mcitedefaultendpunct}{\mcitedefaultseppunct}\relax
\EndOfBibitem
\bibitem[Nandy \latin{et~al.}(2023)Nandy, Yue, Oh, Duan, Terrones, Chung, and
  Kulik]{Nandy2023Database}
Nandy,~A.; Yue,~S.; Oh,~C.; Duan,~C.; Terrones,~G.~G.; Chung,~Y.~G.;
  Kulik,~H.~J. A database of ultrastable MOFs reassembled from stable fragments
  with machine learning models. \emph{Matter} \textbf{2023}, \emph{6},
  1585--1603, DOI: \doi{10.1016/j.matt.2023.03.009}\relax
\mciteBstWouldAddEndPuncttrue
\mciteSetBstMidEndSepPunct{\mcitedefaultmidpunct}
{\mcitedefaultendpunct}{\mcitedefaultseppunct}\relax
\EndOfBibitem
\bibitem[Kang \latin{et~al.}(2023)Kang, Park, Smit, and Kim]{Kang2023Multi}
Kang,~Y.; Park,~H.; Smit,~B.; Kim,~J. A multi-modal pre-training transformer
  for universal transfer learning in metal--organic frameworks. \emph{Nat.
  Mach. Intell.} \textbf{2023}, \emph{5}, 309--318, DOI:
  \doi{10.1038/s42256-023-00628-2}\relax
\mciteBstWouldAddEndPuncttrue
\mciteSetBstMidEndSepPunct{\mcitedefaultmidpunct}
{\mcitedefaultendpunct}{\mcitedefaultseppunct}\relax
\EndOfBibitem
\bibitem[Kancharlapalli and Snurr(2023)Kancharlapalli, and
  Snurr]{Kancharlapalli2023High}
Kancharlapalli,~S.; Snurr,~R.~Q. High-Throughput Screening of the CoRE-MOF-2019
  Database for CO\textsubscript{2} Capture from Wet Flue Gas: A Multi-Scale
  Modeling Strategy. \emph{ACS Appl. Mater. Interfaces} \textbf{2023},
  \emph{15}, 28084--28092, DOI: \doi{10.1021/acsami.3c04079}\relax
\mciteBstWouldAddEndPuncttrue
\mciteSetBstMidEndSepPunct{\mcitedefaultmidpunct}
{\mcitedefaultendpunct}{\mcitedefaultseppunct}\relax
\EndOfBibitem
\bibitem[Sajid \latin{et~al.}(2026)Sajid, Duquette, and Miller]{Sajid2026High}
Sajid,~H.; Duquette,~J.; Miller,~R.~E. High-Throughput Screening for Practical
  Applications of Metal--Organic Frameworks to Advanced Water-Based Thermal
  Storage Technologies. \emph{ACS Appl. Mater. Interfaces} \textbf{2026},
  \emph{18}, 23146--23158, DOI: \doi{10.1021/acsami.6c00565}\relax
\mciteBstWouldAddEndPuncttrue
\mciteSetBstMidEndSepPunct{\mcitedefaultmidpunct}
{\mcitedefaultendpunct}{\mcitedefaultseppunct}\relax
\EndOfBibitem
\bibitem[Bonakala \latin{et~al.}(2026)Bonakala, Wahiduzzaman, Watanabe,
  Hamzaoui, and Maurin]{Bonakala2026Towards}
Bonakala,~S.; Wahiduzzaman,~M.; Watanabe,~T.; Hamzaoui,~K.; Maurin,~G. Towards
  accurate and scalable high-throughput MOF adsorption screening: merging
  classical force fields and universal machine learned interatomic potentials.
  \emph{Chem. Sci.} \textbf{2026}, \emph{17}, 12084--12093, DOI:
  \doi{10.1039/d6sc00831c}\relax
\mciteBstWouldAddEndPuncttrue
\mciteSetBstMidEndSepPunct{\mcitedefaultmidpunct}
{\mcitedefaultendpunct}{\mcitedefaultseppunct}\relax
\EndOfBibitem
\bibitem[Mohamed \latin{et~al.}(2023)Mohamed, Zhao, and
  Jiang]{Mohamed2023Integrating}
Mohamed,~S.~A.; Zhao,~D.; Jiang,~J. Integrating stability metrics with
  high-throughput computational screening of metal--organic frameworks for
  CO\textsubscript{2} capture. \emph{Commun. Mater.} \textbf{2023}, \emph{4},
  79, DOI: \doi{10.1038/s43246-023-00409-9}\relax
\mciteBstWouldAddEndPuncttrue
\mciteSetBstMidEndSepPunct{\mcitedefaultmidpunct}
{\mcitedefaultendpunct}{\mcitedefaultseppunct}\relax
\EndOfBibitem
\bibitem[Zhang \latin{et~al.}(2023)Zhang, Tang, Wang, Lyu, Jiang, and
  Jiang]{Zhang2023Metal}
Zhang,~Z.; Tang,~H.; Wang,~M.; Lyu,~B.; Jiang,~Z.; Jiang,~J. Metal--Organic
  Frameworks for Water Harvesting: Machine Learning-Based Prediction and Rapid
  Screening. \emph{ACS Sustainable Chem. Eng.} \textbf{2023}, \emph{11},
  8148--8160, DOI: \doi{10.1021/acssuschemeng.3c01233}\relax
\mciteBstWouldAddEndPuncttrue
\mciteSetBstMidEndSepPunct{\mcitedefaultmidpunct}
{\mcitedefaultendpunct}{\mcitedefaultseppunct}\relax
\EndOfBibitem
\bibitem[Zheng \latin{et~al.}(2024)Zheng, Li, Wu, Liu, Wu, and
  Zhang]{Zheng2024Regulating}
Zheng,~X.; Li,~Z.; Wu,~Y.; Liu,~Y.; Wu,~Z.; Zhang,~P. Regulating the
  hydrophilicity of metal--organic framework CAU-1 with mild thermal treatment
  strategy for improved atmospheric water harvesting. \emph{Chem. Eng. J.}
  \textbf{2024}, \emph{483}, 148920, DOI: \doi{10.1016/j.cej.2024.148920}\relax
\mciteBstWouldAddEndPuncttrue
\mciteSetBstMidEndSepPunct{\mcitedefaultmidpunct}
{\mcitedefaultendpunct}{\mcitedefaultseppunct}\relax
\EndOfBibitem
\bibitem[Li \latin{et~al.}(2016)Li, Chung, and Snurr]{Li2016High}
Li,~S.; Chung,~Y.~G.; Snurr,~R.~Q. High-Throughput Screening of Metal--Organic
  Frameworks for CO\textsubscript{2} Capture in the Presence of Water.
  \emph{Langmuir} \textbf{2016}, \emph{32}, 10368--10376, DOI:
  \doi{10.1021/acs.langmuir.6b02803}\relax
\mciteBstWouldAddEndPuncttrue
\mciteSetBstMidEndSepPunct{\mcitedefaultmidpunct}
{\mcitedefaultendpunct}{\mcitedefaultseppunct}\relax
\EndOfBibitem
\bibitem[Boyd \latin{et~al.}(2019)Boyd, Chidambaram, Garc{\'i}a-D{\'i}ez,
  Ireland, Daff, Bounds, G{\l}adysiak, Schouwink, Moosavi, Maroto-Valer,
  Reimer, Navarro, Woo, Garcia, Stylianou, and Smit]{Boyd2019Data}
Boyd,~P.~G. \latin{et~al.}  Data-Driven Design of Metal--Organic Frameworks for
  Wet Flue Gas CO\textsubscript{2} Capture. \emph{Nature} \textbf{2019},
  \emph{576}, 253--256, DOI: \doi{10.1038/s41586-019-1798-7}\relax
\mciteBstWouldAddEndPuncttrue
\mciteSetBstMidEndSepPunct{\mcitedefaultmidpunct}
{\mcitedefaultendpunct}{\mcitedefaultseppunct}\relax
\EndOfBibitem
\bibitem[Lin \latin{et~al.}(2021)Lin, Nguyen, Vaidhyanathan, Burner, Taylor,
  Durekova, Akhtar, Mah, Ghaffari-Nik, Marx, Fylstra, Iremonger, Dawson,
  Sarkar, Hovington, Rajendran, Woo, and Shimizu]{Lin2021Scalable}
Lin,~J.-B. \latin{et~al.}  A Scalable Metal--Organic Framework as a Durable
  Physisorbent for Carbon Dioxide Capture. \emph{Science} \textbf{2021},
  \emph{374}, 1464--1469, DOI: \doi{10.1126/science.abi7281}\relax
\mciteBstWouldAddEndPuncttrue
\mciteSetBstMidEndSepPunct{\mcitedefaultmidpunct}
{\mcitedefaultendpunct}{\mcitedefaultseppunct}\relax
\EndOfBibitem
\bibitem[Palakkal \latin{et~al.}(2024)Palakkal, Mohamed, and
  Jiang]{Palakkal2024Hydrostable}
Palakkal,~A.~S.; Mohamed,~S.~A.; Jiang,~J. Hydrostable Fluorinated
  Metal--Organic Frameworks for CO\textsubscript{2} Capture from a Wet Flue
  Gas: Multiscale Computational Screening. \emph{Chem Bio Eng.} \textbf{2024},
  \emph{1}, 970--978, DOI: \doi{10.1021/cbe.4c00111}\relax
\mciteBstWouldAddEndPuncttrue
\mciteSetBstMidEndSepPunct{\mcitedefaultmidpunct}
{\mcitedefaultendpunct}{\mcitedefaultseppunct}\relax
\EndOfBibitem
\bibitem[Grigoletto \latin{et~al.}(2025)Grigoletto, Karami, Maye,
  Padunnappattu, Ravichandran, Wahiduzzaman, Vanduyfhuys, Van~Speybroeck,
  Thommes, Denayer, and {\relax et~al.}]{Grigoletto2025High}
Grigoletto,~S.; Karami,~K.; Maye,~I.; Padunnappattu,~A.; Ravichandran,~S.;
  Wahiduzzaman,~M.; Vanduyfhuys,~L.; Van~Speybroeck,~V.; Thommes,~M.;
  Denayer,~J. F.~M.; {\relax et~al.} High-performance hydrophobic MOFs for
  selective acetone capture under humid conditions. \emph{J. Mater. Chem. A}
  \textbf{2025}, \emph{13}, 26401--26412, DOI: \doi{10.1039/D5TA03712C}\relax
\mciteBstWouldAddEndPuncttrue
\mciteSetBstMidEndSepPunct{\mcitedefaultmidpunct}
{\mcitedefaultendpunct}{\mcitedefaultseppunct}\relax
\EndOfBibitem
\bibitem[Canivet \latin{et~al.}(2014)Canivet, Fateeva, Guo, Coasne, and
  Farrusseng]{Canivet2014Water}
Canivet,~J.; Fateeva,~A.; Guo,~Y.; Coasne,~B.; Farrusseng,~D. Water adsorption
  in {MOFs}: fundamentals and applications. \emph{Chem. Soc. Rev.}
  \textbf{2014}, \emph{43}, 5594--5617, DOI: \doi{10.1039/C4CS00078A}\relax
\mciteBstWouldAddEndPuncttrue
\mciteSetBstMidEndSepPunct{\mcitedefaultmidpunct}
{\mcitedefaultendpunct}{\mcitedefaultseppunct}\relax
\EndOfBibitem
\bibitem[Xie \latin{et~al.}(2020)Xie, Xu, Liu, Zhao, and
  Li]{Xie2020Hydrophobic}
Xie,~L.-H.; Xu,~M.-M.; Liu,~X.-M.; Zhao,~M.-J.; Li,~J.-R. Hydrophobic
  Metal--Organic Frameworks: Assessment, Construction, and Diverse
  Applications. \emph{Adv. Sci.} \textbf{2020}, \emph{7}, 1901758, DOI:
  \doi{10.1002/advs.201901758}\relax
\mciteBstWouldAddEndPuncttrue
\mciteSetBstMidEndSepPunct{\mcitedefaultmidpunct}
{\mcitedefaultendpunct}{\mcitedefaultseppunct}\relax
\EndOfBibitem
\bibitem[Moghadam \latin{et~al.}(2016)Moghadam, Fairen-Jimenez, and
  Snurr]{Moghadam2016Efficient}
Moghadam,~P.~Z.; Fairen-Jimenez,~D.; Snurr,~R.~Q. Efficient identification of
  hydrophobic MOFs: application in the capture of toxic industrial chemicals.
  \emph{J. Mater. Chem. A} \textbf{2016}, \emph{4}, 529--536, DOI:
  \doi{10.1039/C5TA06472D}\relax
\mciteBstWouldAddEndPuncttrue
\mciteSetBstMidEndSepPunct{\mcitedefaultmidpunct}
{\mcitedefaultendpunct}{\mcitedefaultseppunct}\relax
\EndOfBibitem
\bibitem[Wang \latin{et~al.}(2024)Wang, Datar, Xu, and Lin]{Wang2024InSilico}
Wang,~Y.-M.; Datar,~A.; Xu,~Z.-X.; Lin,~L.-C. In Silico Screening of
  Metal--organic Frameworks for Water Harvesting. \emph{J. Phys. Chem. C}
  \textbf{2024}, \emph{128}, 384--395, DOI:
  \doi{10.1021/acs.jpcc.3c05868}\relax
\mciteBstWouldAddEndPuncttrue
\mciteSetBstMidEndSepPunct{\mcitedefaultmidpunct}
{\mcitedefaultendpunct}{\mcitedefaultseppunct}\relax
\EndOfBibitem
\bibitem[Jamdade \latin{et~al.}(2024)Jamdade, Yu, Boulfelfel, Cai, Thyagarajan,
  Fang, and Sholl]{Jamdade2024Probing}
Jamdade,~S.; Yu,~Z.; Boulfelfel,~S.~E.; Cai,~X.; Thyagarajan,~R.; Fang,~H.;
  Sholl,~D.~S. Probing Structural Defects in MOFs Using Water Stability.
  \emph{J. Phys. Chem. C} \textbf{2024}, \emph{128}, 3975--3984, DOI:
  \doi{10.1021/acs.jpcc.3c07497}\relax
\mciteBstWouldAddEndPuncttrue
\mciteSetBstMidEndSepPunct{\mcitedefaultmidpunct}
{\mcitedefaultendpunct}{\mcitedefaultseppunct}\relax
\EndOfBibitem
\bibitem[Shih and Lin(2025)Shih, and Lin]{Shih2025Water}
Shih,~S.~M.; Lin,~L.~C. Water Adsorption in Metal-Organic Frameworks:
  Characteristics, Mechanisms, and Structure-Property Relationships. \emph{J.
  Am. Chem. Soc.} \textbf{2025}, \emph{147}, 34791--34803, DOI:
  \doi{10.1021/jacs.5c10686}\relax
\mciteBstWouldAddEndPuncttrue
\mciteSetBstMidEndSepPunct{\mcitedefaultmidpunct}
{\mcitedefaultendpunct}{\mcitedefaultseppunct}\relax
\EndOfBibitem
\bibitem[Widom(1963)]{Widom1963Some}
Widom,~B. Some topics in the theory of fluids. \emph{J. Chem. Phys.}
  \textbf{1963}, \emph{39}, 2808, DOI: \doi{10.1063/1.1734110}\relax
\mciteBstWouldAddEndPuncttrue
\mciteSetBstMidEndSepPunct{\mcitedefaultmidpunct}
{\mcitedefaultendpunct}{\mcitedefaultseppunct}\relax
\EndOfBibitem
\bibitem[Hu \latin{et~al.}(2022)Hu, Cui, Gao, Yang, Ding, Li, Mo, Chen, Cui,
  and Xing]{Hu2022Machine}
Hu,~J.; Cui,~J.; Gao,~B.; Yang,~L.; Ding,~Q.; Li,~Y.; Mo,~Y.; Chen,~H.;
  Cui,~X.; Xing,~H. Machine-learning-assisted exploration of anion-pillared
  metal organic frameworks for gas separation. \emph{Matter} \textbf{2022},
  \emph{5}, 3901--3911, DOI: \doi{10.1016/j.matt.2022.07.029}\relax
\mciteBstWouldAddEndPuncttrue
\mciteSetBstMidEndSepPunct{\mcitedefaultmidpunct}
{\mcitedefaultendpunct}{\mcitedefaultseppunct}\relax
\EndOfBibitem
\bibitem[Deng and Sarkisov(2024)Deng, and Sarkisov]{Deng2024Engineering}
Deng,~Z.; Sarkisov,~L. Engineering Machine Learning Features to Predict
  Adsorption of Carbon Dioxide and Nitrogen in Metal--Organic Frameworks.
  \emph{J. Phys. Chem. C} \textbf{2024}, \emph{128}, 10202--10215, DOI:
  \doi{10.1021/acs.jpcc.4c01692}\relax
\mciteBstWouldAddEndPuncttrue
\mciteSetBstMidEndSepPunct{\mcitedefaultmidpunct}
{\mcitedefaultendpunct}{\mcitedefaultseppunct}\relax
\EndOfBibitem
\bibitem[Sung \latin{et~al.}(2025)Sung, Cheng, Hsieh, and Lin]{Sung2025Machine}
Sung,~I.~T.; Cheng,~Y.-H.; Hsieh,~C.-M.; Lin,~L.-C. Machine Learning for Gas
  Adsorption in Metal--Organic Frameworks: A Review on Predictive Descriptors.
  \emph{Ind. Eng. Chem. Res.} \textbf{2025}, \emph{64}, 1859--1875, DOI:
  \doi{10.1021/acs.iecr.4c03500}\relax
\mciteBstWouldAddEndPuncttrue
\mciteSetBstMidEndSepPunct{\mcitedefaultmidpunct}
{\mcitedefaultendpunct}{\mcitedefaultseppunct}\relax
\EndOfBibitem
\bibitem[Rosen \latin{et~al.}(2022)Rosen, Fung, Huck, O'Donnell, Horton,
  Truhlar, Persson, Notestein, and Snurr]{Rosen2022High}
Rosen,~A.~S.; Fung,~V.; Huck,~P.; O'Donnell,~C.~T.; Horton,~M.~K.;
  Truhlar,~D.~G.; Persson,~K.~A.; Notestein,~J.~M.; Snurr,~R.~Q.
  High-throughput predictions of metal--organic framework electronic
  properties: theoretical challenges, graph neural networks, and data
  exploration. \emph{npj Comput. Mater.} \textbf{2022}, \emph{8}, 112, DOI:
  \doi{10.1038/s41524-022-00796-6}\relax
\mciteBstWouldAddEndPuncttrue
\mciteSetBstMidEndSepPunct{\mcitedefaultmidpunct}
{\mcitedefaultendpunct}{\mcitedefaultseppunct}\relax
\EndOfBibitem
\bibitem[Zhang \latin{et~al.}(2023)Zhang, Zhang, Zhang, Deng, Yang, Su, and
  She]{Zhang2023Predicting}
Zhang,~Z.; Zhang,~C.; Zhang,~Y.; Deng,~S.; Yang,~Y.-F.; Su,~A.; She,~Y.-B.
  Predicting band gaps of MOFs on small data by deep transfer learning with
  data augmentation strategies. \emph{RSC Adv.} \textbf{2023}, \emph{13},
  16952--16962, DOI: \doi{10.1039/D3RA02142D}\relax
\mciteBstWouldAddEndPuncttrue
\mciteSetBstMidEndSepPunct{\mcitedefaultmidpunct}
{\mcitedefaultendpunct}{\mcitedefaultseppunct}\relax
\EndOfBibitem
\bibitem[Zhao and Chung(2024)Zhao, and Chung]{Zhao2024Pacman}
Zhao,~G.; Chung,~Y.~G. PACMAN: A Robust Partial Atomic Charge Predicter for
  Nanoporous Materials Based on Crystal Graph Convolution Networks. \emph{J.
  Chem. Theory Comput.} \textbf{2024}, \emph{20}, 5368--5380, DOI:
  \doi{10.1021/acs.jctc.4c00434}\relax
\mciteBstWouldAddEndPuncttrue
\mciteSetBstMidEndSepPunct{\mcitedefaultmidpunct}
{\mcitedefaultendpunct}{\mcitedefaultseppunct}\relax
\EndOfBibitem
\bibitem[Nandy \latin{et~al.}(2022)Nandy, Terrones, Arunachalam, Duan, Kastner,
  and Kulik]{Nandy2022Mofsimplify}
Nandy,~A.; Terrones,~G.; Arunachalam,~N.; Duan,~C.; Kastner,~D.~W.;
  Kulik,~H.~J. MOFSimplify, machine learning models with extracted stability
  data of three thousand metal--organic frameworks. \emph{Sci. Data}
  \textbf{2022}, \emph{9}, 74, DOI: \doi{10.1038/s41597-022-01181-0}\relax
\mciteBstWouldAddEndPuncttrue
\mciteSetBstMidEndSepPunct{\mcitedefaultmidpunct}
{\mcitedefaultendpunct}{\mcitedefaultseppunct}\relax
\EndOfBibitem
\bibitem[Terrones \latin{et~al.}(2024)Terrones, Huang, Rivera, Yue, Hernandez,
  and Kulik]{Terrones2024Metal}
Terrones,~G.~G.; Huang,~S.-P.; Rivera,~M.~P.; Yue,~S.; Hernandez,~A.;
  Kulik,~H.~J. Metal--Organic Framework Stability in Water and Harsh
  Environments from Data-Driven Models Trained on the Diverse WS24 Data Set.
  \emph{J. Am. Chem. Soc.} \textbf{2024}, \emph{146}, 20333--20348, DOI:
  \doi{10.1021/jacs.4c05879}\relax
\mciteBstWouldAddEndPuncttrue
\mciteSetBstMidEndSepPunct{\mcitedefaultmidpunct}
{\mcitedefaultendpunct}{\mcitedefaultseppunct}\relax
\EndOfBibitem
\bibitem[Zhang \latin{et~al.}(2025)Zhang, Wang, Gao, and
  Zhou]{Zhang2025Multitask}
Zhang,~S.; Wang,~Z.; Gao,~H.; Zhou,~T. A Multitask Learning Model for
  Predicting Various Types of Metal--Organic Framework Stability. \emph{Ind.
  Eng. Chem. Res.} \textbf{2025}, \emph{64}, 14576--14589, DOI:
  \doi{10.1021/acs.iecr.5c01161}\relax
\mciteBstWouldAddEndPuncttrue
\mciteSetBstMidEndSepPunct{\mcitedefaultmidpunct}
{\mcitedefaultendpunct}{\mcitedefaultseppunct}\relax
\EndOfBibitem
\bibitem[Wu and Jiang(2025)Wu, and Jiang]{Wu2025Large}
Wu,~X.; Jiang,~J. Can large language models predict the hydrophobicity of
  metal--organic frameworks? \emph{J. Mater. Chem. A} \textbf{2025}, \emph{13},
  19307--19315, DOI: \doi{10.1039/D5TA01139F}\relax
\mciteBstWouldAddEndPuncttrue
\mciteSetBstMidEndSepPunct{\mcitedefaultmidpunct}
{\mcitedefaultendpunct}{\mcitedefaultseppunct}\relax
\EndOfBibitem
\bibitem[Logan \latin{et~al.}(2020)Logan, Langevin, and
  Xia]{Logan2020Reversible}
Logan,~M.~W.; Langevin,~S.; Xia,~Z. Reversible Atmospheric Water Harvesting
  Using Metal-Organic Frameworks. \emph{Sci. Rep.} \textbf{2020}, \emph{10},
  1492, DOI: \doi{10.1038/s41598-020-58405-9}\relax
\mciteBstWouldAddEndPuncttrue
\mciteSetBstMidEndSepPunct{\mcitedefaultmidpunct}
{\mcitedefaultendpunct}{\mcitedefaultseppunct}\relax
\EndOfBibitem
\bibitem[Chu and Lin(2026)Chu, and Lin]{Chu2026Effects}
Chu,~Y.-J.; Lin,~L.-C. Effects of Pore Connectivity on Water Adsorption in
  Metal--Organic Frameworks. \emph{Langmuir} \textbf{2026}, \emph{42},
  24443--24454, DOI: \doi{10.1021/acs.langmuir.6c03373}\relax
\mciteBstWouldAddEndPuncttrue
\mciteSetBstMidEndSepPunct{\mcitedefaultmidpunct}
{\mcitedefaultendpunct}{\mcitedefaultseppunct}\relax
\EndOfBibitem
\bibitem[Eddaoudi \latin{et~al.}(2026)Eddaoudi, Smoljan, Magdalenski, Bailey,
  Xie, Su, Kirlikovali, Snurr, and Farha]{Eddaoudi2026Investigating}
Eddaoudi,~M.~A.; Smoljan,~C.~S.; Magdalenski,~J.~S.; Bailey,~O.~J.; Xie,~H.;
  Su,~S.; Kirlikovali,~K.~O.; Snurr,~R.~Q.; Farha,~O.~K. Investigating
  Competing Effects of Pore Size and Hydrophobicity on Water Adsorption in
  Nanoporous Metal-Organic Frameworks. \emph{ACS Appl. Nano Mater.}
  \textbf{2026}, \emph{9}, 19748--19757, DOI:
  \doi{10.1021/acsanm.6c03023}\relax
\mciteBstWouldAddEndPuncttrue
\mciteSetBstMidEndSepPunct{\mcitedefaultmidpunct}
{\mcitedefaultendpunct}{\mcitedefaultseppunct}\relax
\EndOfBibitem
\bibitem[Zou \latin{et~al.}(2026)Zou, Lv, Tan, Wang, Lin, Wang, Yang, Li, Li,
  Yan, and {\relax et~al.}]{Zou2026Data}
Zou,~J.; Lv,~Z.; Tan,~W.; Wang,~T.; Lin,~R.; Wang,~Z.; Yang,~Y.; Li,~Q.;
  Li,~X.; Yan,~B.; {\relax et~al.} A data-efficient foundation model for porous
  materials based on expert-guided supervised learning. \emph{Nat. Commun.}
  \textbf{2026}, \emph{17}, 2618, DOI: \doi{10.1038/s41467-026-69245-y}\relax
\mciteBstWouldAddEndPuncttrue
\mciteSetBstMidEndSepPunct{\mcitedefaultmidpunct}
{\mcitedefaultendpunct}{\mcitedefaultseppunct}\relax
\EndOfBibitem
\bibitem[Gómez-Gualdrón \latin{et~al.}(2026)Gómez-Gualdrón, de~Vilas,
  Ardila, Fajardo-Rojas, and Pak]{GomezGualdron2026Machine}
Gómez-Gualdrón,~D.~A.; de~Vilas,~T.~G.; Ardila,~K.; Fajardo-Rojas,~F.;
  Pak,~A.~J. Machine learning to design metal--organic frameworks: progress and
  challenges from a data efficiency perspective. \emph{Mater. Horiz.}
  \textbf{2026}, \emph{13}, 1694--1715, DOI: \doi{10.1039/d5mh01467k}\relax
\mciteBstWouldAddEndPuncttrue
\mciteSetBstMidEndSepPunct{\mcitedefaultmidpunct}
{\mcitedefaultendpunct}{\mcitedefaultseppunct}\relax
\EndOfBibitem
\bibitem[Xu \latin{et~al.}(2020)Xu, Liu, Huai, Lou, and Guo]{Xu2020Screening}
Xu,~M.; Liu,~Z.; Huai,~X.; Lou,~L.; Guo,~J. Screening of metal--organic
  frameworks for water adsorption heat transformation using structure--property
  relationships. \emph{RSC Adv.} \textbf{2020}, \emph{10}, 34621--34631, DOI:
  \doi{10.1039/d0ra06363k}\relax
\mciteBstWouldAddEndPuncttrue
\mciteSetBstMidEndSepPunct{\mcitedefaultmidpunct}
{\mcitedefaultendpunct}{\mcitedefaultseppunct}\relax
\EndOfBibitem
\bibitem[de~Vilas \latin{et~al.}(2026)de~Vilas, Fajardo-Rojas, Mansurov,
  Devaisher, Toberer, and G{\'o}mez-Gualdr{\'o}n]{deVilas2026Two}
de~Vilas,~T.~G.; Fajardo-Rojas,~F.; Mansurov,~O.; Devaisher,~R.;
  Toberer,~E.~S.; G{\'o}mez-Gualdr{\'o}n,~D.~A. Two-dimensional interaction
  parameter histograms as a simple and versatile nanoporous material
  representation for machine learning prediction of adsorption properties.
  \emph{Mol. Syst. Des. Eng.} \textbf{2026}, DOI:
  \doi{10.1039/d6me00034g}\relax
\mciteBstWouldAddEndPuncttrue
\mciteSetBstMidEndSepPunct{\mcitedefaultmidpunct}
{\mcitedefaultendpunct}{\mcitedefaultseppunct}\relax
\EndOfBibitem
\bibitem[Orhan \latin{et~al.}(2023)Orhan, Le, Babarao, and
  Thornton]{Orhan2023Accelerating}
Orhan,~I.~B.; Le,~T.~C.; Babarao,~R.; Thornton,~A.~W. Accelerating the
  Prediction of {CO$_2$} Capture at Low Partial Pressures in Metal-Organic
  Frameworks Using New Machine Learning Descriptors. \emph{Commun. Chem.}
  \textbf{2023}, \emph{6}, 214, DOI: \doi{10.1038/s42004-023-01009-x}\relax
\mciteBstWouldAddEndPuncttrue
\mciteSetBstMidEndSepPunct{\mcitedefaultmidpunct}
{\mcitedefaultendpunct}{\mcitedefaultseppunct}\relax
\EndOfBibitem
\bibitem[Alkhatib \latin{et~al.}(2026)Alkhatib, Abed~Alrhman, and
  Kirmizialtin]{Alkhatib2025Machine}
Alkhatib,~N.; Abed~Alrhman,~S.; Kirmizialtin,~S. Machine Learning Highlights
  Chemistry as the Key Factor in Metal--Organic Frameworks for Atmospheric
  Water Harvesting. \emph{Mol. Syst. Des. Eng.} \textbf{2026}, DOI:
  \doi{10.1039/d5me00101c}\relax
\mciteBstWouldAddEndPuncttrue
\mciteSetBstMidEndSepPunct{\mcitedefaultmidpunct}
{\mcitedefaultendpunct}{\mcitedefaultseppunct}\relax
\EndOfBibitem
\bibitem[Sarikas \latin{et~al.}(2024)Sarikas, Gkagkas, and
  Froudakis]{Sarikas2024Gas}
Sarikas,~A.~P.; Gkagkas,~K.; Froudakis,~G.~E. Gas Adsorption Meets Deep
  Learning: Voxelizing the Potential Energy Surface of Metal-Organic
  Frameworks. \emph{Sci. Rep.} \textbf{2024}, \emph{14}, 2242, DOI:
  \doi{10.1038/s41598-023-50309-8}\relax
\mciteBstWouldAddEndPuncttrue
\mciteSetBstMidEndSepPunct{\mcitedefaultmidpunct}
{\mcitedefaultendpunct}{\mcitedefaultseppunct}\relax
\EndOfBibitem
\bibitem[Xie and Grossman(2018)Xie, and Grossman]{Xie2018Crystal}
Xie,~T.; Grossman,~J.~C. Crystal Graph Convolutional Neural Networks for an
  Accurate and Interpretable Prediction of Material Properties. \emph{Phys.
  Rev. Lett.} \textbf{2018}, \emph{120}, 145301, DOI:
  \doi{10.1103/PhysRevLett.120.145301}\relax
\mciteBstWouldAddEndPuncttrue
\mciteSetBstMidEndSepPunct{\mcitedefaultmidpunct}
{\mcitedefaultendpunct}{\mcitedefaultseppunct}\relax
\EndOfBibitem
\bibitem[Cao \latin{et~al.}(2023)Cao, Magar, Wang, and
  Barati~Farimani]{Cao2023Moformer}
Cao,~Z.; Magar,~R.; Wang,~Y.; Barati~Farimani,~A. MOFormer: Self-Supervised
  Transformer Model for Metal--Organic Framework Property Prediction. \emph{J.
  Am. Chem. Soc.} \textbf{2023}, \emph{145}, 2958--2967, DOI:
  \doi{10.1021/jacs.2c11420}\relax
\mciteBstWouldAddEndPuncttrue
\mciteSetBstMidEndSepPunct{\mcitedefaultmidpunct}
{\mcitedefaultendpunct}{\mcitedefaultseppunct}\relax
\EndOfBibitem
\bibitem[Park \latin{et~al.}(2023)Park, Kang, and Kim]{Park2023Enhancing}
Park,~H.; Kang,~Y.; Kim,~J. Enhancing Structure--Property Relationships in
  Porous Materials through Transfer Learning and Cross-Material Few-Shot
  Learning. \emph{ACS Appl. Mater. Interfaces} \textbf{2023}, \emph{15},
  56375--56385, DOI: \doi{10.1021/acsami.3c10323}\relax
\mciteBstWouldAddEndPuncttrue
\mciteSetBstMidEndSepPunct{\mcitedefaultmidpunct}
{\mcitedefaultendpunct}{\mcitedefaultseppunct}\relax
\EndOfBibitem
\bibitem[Chen and Manz(2020)Chen, and Manz]{Chen2020Identifying}
Chen,~T.; Manz,~T.~A. Identifying misbonded atoms in the 2019 CoRE
  metal--organic framework database. \emph{RSC Adv.} \textbf{2020}, \emph{10},
  26944--26951, DOI: \doi{10.1039/D0RA02498H}\relax
\mciteBstWouldAddEndPuncttrue
\mciteSetBstMidEndSepPunct{\mcitedefaultmidpunct}
{\mcitedefaultendpunct}{\mcitedefaultseppunct}\relax
\EndOfBibitem
\bibitem[Jin \latin{et~al.}(2025)Jin, Jablonka, Moubarak, Li, and
  Smit]{Jin2025Mofchecker}
Jin,~X.; Jablonka,~K.~M.; Moubarak,~E.; Li,~Y.; Smit,~B. MOFChecker: a package
  for validating and correcting metal--organic framework (MOF) structures.
  \emph{Digital Discovery} \textbf{2025}, \emph{4}, 1560--1569, DOI:
  \doi{10.1039/D5DD00109A}\relax
\mciteBstWouldAddEndPuncttrue
\mciteSetBstMidEndSepPunct{\mcitedefaultmidpunct}
{\mcitedefaultendpunct}{\mcitedefaultseppunct}\relax
\EndOfBibitem
\bibitem[White \latin{et~al.}(2025)White, Gibaldi, Burner, Mayo, and
  Woo]{White2025High}
White,~A.~J.; Gibaldi,~M.; Burner,~J.; Mayo,~R.~A.; Woo,~T.~K. High Structural
  Error Rates in ``Computation-Ready'' MOF Databases Discovered by Checking
  Metal Oxidation States. \emph{J. Am. Chem. Soc.} \textbf{2025}, \emph{147},
  17579--17583, DOI: \doi{10.1021/jacs.5c04914}\relax
\mciteBstWouldAddEndPuncttrue
\mciteSetBstMidEndSepPunct{\mcitedefaultmidpunct}
{\mcitedefaultendpunct}{\mcitedefaultseppunct}\relax
\EndOfBibitem
\bibitem[Zhao \latin{et~al.}(2025)Zhao, Zhao, and Chung]{Zhao2025Mofclassifier}
Zhao,~G.; Zhao,~P.; Chung,~Y.~G. MOFClassifier: A Machine Learning Approach for
  Validating Computation-Ready Metal--Organic Frameworks. \emph{J. Am. Chem.
  Soc.} \textbf{2025}, \emph{147}, 33343--33349, DOI:
  \doi{10.1021/jacs.5c10126}\relax
\mciteBstWouldAddEndPuncttrue
\mciteSetBstMidEndSepPunct{\mcitedefaultmidpunct}
{\mcitedefaultendpunct}{\mcitedefaultseppunct}\relax
\EndOfBibitem
\bibitem[Panagiotopoulos \latin{et~al.}(1988)Panagiotopoulos, Quirke,
  Stapleton, and Tildesley]{Panagiotopoulos1988Phase}
Panagiotopoulos,~A.~Z.; Quirke,~N.; Stapleton,~M.; Tildesley,~D.~J. Phase
  equilibria by simulation in the {Gibbs} ensemble: alternative derivation,
  generalization and application to mixture and membrane equilibria. \emph{Mol.
  Phys.} \textbf{1988}, \emph{63}, 527--545, DOI:
  \doi{10.1080/00268978800100361}\relax
\mciteBstWouldAddEndPuncttrue
\mciteSetBstMidEndSepPunct{\mcitedefaultmidpunct}
{\mcitedefaultendpunct}{\mcitedefaultseppunct}\relax
\EndOfBibitem
\bibitem[Jorgensen \latin{et~al.}(1983)Jorgensen, Chandrasekhar, Madura, Impey,
  and Klein]{Jorgensen1983Comparison}
Jorgensen,~W.~L.; Chandrasekhar,~J.; Madura,~J.~D.; Impey,~R.~W.; Klein,~M.~L.
  Comparison of simple potential functions for simulating liquid water.
  \emph{J. Chem. Phys.} \textbf{1983}, \emph{79}, 926--935, DOI:
  \doi{10.1063/1.445869}\relax
\mciteBstWouldAddEndPuncttrue
\mciteSetBstMidEndSepPunct{\mcitedefaultmidpunct}
{\mcitedefaultendpunct}{\mcitedefaultseppunct}\relax
\EndOfBibitem
\bibitem[Addicoat \latin{et~al.}(2014)Addicoat, Vankova, Akter, and
  Heine]{Addicoat2014Extension}
Addicoat,~M.~A.; Vankova,~N.; Akter,~I.~F.; Heine,~T. Extension of the
  universal force field to metal--organic frameworks. \emph{J. Chem. Theory
  Comput.} \textbf{2014}, \emph{10}, 880--891, DOI:
  \doi{10.1021/ct400952t}\relax
\mciteBstWouldAddEndPuncttrue
\mciteSetBstMidEndSepPunct{\mcitedefaultmidpunct}
{\mcitedefaultendpunct}{\mcitedefaultseppunct}\relax
\EndOfBibitem
\bibitem[Coupry \latin{et~al.}(2016)Coupry, Addicoat, and
  Heine]{Coupry2016Extension}
Coupry,~D.~E.; Addicoat,~M.~A.; Heine,~T. Extension of the universal force
  field for metal--organic frameworks. \emph{J. Chem. Theory Comput.}
  \textbf{2016}, \emph{12}, 5215--5225, DOI:
  \doi{10.1021/acs.jctc.6b00664}\relax
\mciteBstWouldAddEndPuncttrue
\mciteSetBstMidEndSepPunct{\mcitedefaultmidpunct}
{\mcitedefaultendpunct}{\mcitedefaultseppunct}\relax
\EndOfBibitem
\bibitem[Leem and Chen(2023)Leem, and Chen]{Leem2023Simulating}
Leem,~A.~Y.; Chen,~H. Simulating water adsorption in metal--organic frameworks
  with open metal sites using the 12-6-4 Lennard--Jones potential. \emph{Mol.
  Simul.} \textbf{2023}, \emph{49}, 1135--1142, DOI:
  \doi{10.1080/08927022.2023.2220411}\relax
\mciteBstWouldAddEndPuncttrue
\mciteSetBstMidEndSepPunct{\mcitedefaultmidpunct}
{\mcitedefaultendpunct}{\mcitedefaultseppunct}\relax
\EndOfBibitem
\bibitem[Jablonka \latin{et~al.}(2023)Jablonka, Rosen, Krishnapriyan, and
  Smit]{Jablonka2023Ecosystem}
Jablonka,~K.~M.; Rosen,~A.~S.; Krishnapriyan,~A.~S.; Smit,~B. An Ecosystem for
  Digital Reticular Chemistry. \emph{ACS Cent. Sci.} \textbf{2023}, \emph{9},
  563--581, DOI: \doi{10.1021/acscentsci.2c01177}\relax
\mciteBstWouldAddEndPuncttrue
\mciteSetBstMidEndSepPunct{\mcitedefaultmidpunct}
{\mcitedefaultendpunct}{\mcitedefaultseppunct}\relax
\EndOfBibitem
\bibitem[Kapoor and Narayanan(2023)Kapoor, and Narayanan]{Kapoor2023Leakage}
Kapoor,~S.; Narayanan,~A. Leakage and the reproducibility crisis in
  machine-learning-based science. \emph{Patterns} \textbf{2023}, \emph{4},
  100804, DOI: \doi{10.1016/j.patter.2023.100804}\relax
\mciteBstWouldAddEndPuncttrue
\mciteSetBstMidEndSepPunct{\mcitedefaultmidpunct}
{\mcitedefaultendpunct}{\mcitedefaultseppunct}\relax
\EndOfBibitem
\bibitem[Bucior \latin{et~al.}(2019)Bucior, Rosen, Haranczyk, Yao, Ziebel,
  Farha, Hupp, Siepmann, Aspuru-Guzik, and Snurr]{Bucior2019Identification}
Bucior,~B.~J.; Rosen,~A.~S.; Haranczyk,~M.; Yao,~Z.; Ziebel,~M.~E.;
  Farha,~O.~K.; Hupp,~J.~T.; Siepmann,~J.~I.; Aspuru-Guzik,~A.; Snurr,~R.~Q.
  Identification Schemes for Metal--Organic Frameworks To Enable Rapid Search
  and Cheminformatics Analysis. \emph{Cryst. Growth Des.} \textbf{2019},
  \emph{19}, 6682--6697, DOI: \doi{10.1021/acs.cgd.9b01050}\relax
\mciteBstWouldAddEndPuncttrue
\mciteSetBstMidEndSepPunct{\mcitedefaultmidpunct}
{\mcitedefaultendpunct}{\mcitedefaultseppunct}\relax
\EndOfBibitem
\bibitem[Zoubritzky and Coudert(2022)Zoubritzky, and
  Coudert]{Zoubritzky2022Crystalnets}
Zoubritzky,~L.; Coudert,~F.-X. CrystalNets.jl: identification of crystal
  topologies. \emph{SciPost Chem.} \textbf{2022}, \emph{1}, 005, DOI:
  \doi{10.21468/SciPostChem.1.2.005}\relax
\mciteBstWouldAddEndPuncttrue
\mciteSetBstMidEndSepPunct{\mcitedefaultmidpunct}
{\mcitedefaultendpunct}{\mcitedefaultseppunct}\relax
\EndOfBibitem
\bibitem[O'Keeffe \latin{et~al.}(2008)O'Keeffe, Peskov, Ramsden, and
  Yaghi]{OKeeffe2008Reticular}
O'Keeffe,~M.; Peskov,~M.~A.; Ramsden,~S.~J.; Yaghi,~O.~M. The {Reticular
  Chemistry Structure Resource} ({RCSR}) database of, and symbols for, crystal
  nets. \emph{Acc. Chem. Res.} \textbf{2008}, \emph{41}, 1782--1789, DOI:
  \doi{10.1021/ar800124u}\relax
\mciteBstWouldAddEndPuncttrue
\mciteSetBstMidEndSepPunct{\mcitedefaultmidpunct}
{\mcitedefaultendpunct}{\mcitedefaultseppunct}\relax
\EndOfBibitem
\bibitem[Ong \latin{et~al.}(2013)Ong, Richards, Jain, Hautier, Kocher, Cholia,
  Gunter, Chevrier, Persson, and Ceder]{Ong2013Python}
Ong,~S.~P.; Richards,~W.~D.; Jain,~A.; Hautier,~G.; Kocher,~M.; Cholia,~S.;
  Gunter,~D.; Chevrier,~V.~L.; Persson,~K.~A.; Ceder,~G. Python Materials
  Genomics (pymatgen): A robust, open-source python library for materials
  analysis. \emph{Comput. Mater. Sci.} \textbf{2013}, \emph{68}, 314--319, DOI:
  \doi{10.1016/j.commatsci.2012.10.028}\relax
\mciteBstWouldAddEndPuncttrue
\mciteSetBstMidEndSepPunct{\mcitedefaultmidpunct}
{\mcitedefaultendpunct}{\mcitedefaultseppunct}\relax
\EndOfBibitem
\bibitem[Eddaoudi \latin{et~al.}(2002)Eddaoudi, Kim, Rosi, Vodak, Wachter,
  O'Keeffe, and Yaghi]{Eddaoudi2002Systematic}
Eddaoudi,~M.; Kim,~J.; Rosi,~N.; Vodak,~D.; Wachter,~J.; O'Keeffe,~M.;
  Yaghi,~O.~M. Systematic design of pore size and functionality in isoreticular
  {MOFs} and their application in methane storage. \emph{Science}
  \textbf{2002}, \emph{295}, 469--472, DOI: \doi{10.1126/science.1067208}\relax
\mciteBstWouldAddEndPuncttrue
\mciteSetBstMidEndSepPunct{\mcitedefaultmidpunct}
{\mcitedefaultendpunct}{\mcitedefaultseppunct}\relax
\EndOfBibitem
\bibitem[Park \latin{et~al.}(2006)Park, Ni, C{\^o}t{\'e}, Choi, Huang,
  Uribe-Romo, Chae, O'Keeffe, and Yaghi]{Park2006Exceptional}
Park,~K.~S.; Ni,~Z.; C{\^o}t{\'e},~A.~P.; Choi,~J.~Y.; Huang,~R.;
  Uribe-Romo,~F.~J.; Chae,~H.~K.; O'Keeffe,~M.; Yaghi,~O.~M. Exceptional
  chemical and thermal stability of zeolitic imidazolate frameworks.
  \emph{Proc. Natl. Acad. Sci. U.S.A.} \textbf{2006}, \emph{103}, 10186--10191,
  DOI: \doi{10.1073/pnas.0602439103}\relax
\mciteBstWouldAddEndPuncttrue
\mciteSetBstMidEndSepPunct{\mcitedefaultmidpunct}
{\mcitedefaultendpunct}{\mcitedefaultseppunct}\relax
\EndOfBibitem
\bibitem[Ewald(1921)]{Ewald1921Die}
Ewald,~P.~P. Die Berechnung optischer und elektrostatischer Gitterpotentiale.
  \emph{Ann. Phys.} \textbf{1921}, \emph{369}, 253--287, DOI:
  \doi{10.1002/andp.19213690304}\relax
\mciteBstWouldAddEndPuncttrue
\mciteSetBstMidEndSepPunct{\mcitedefaultmidpunct}
{\mcitedefaultendpunct}{\mcitedefaultseppunct}\relax
\EndOfBibitem
\bibitem[Dubbeldam \latin{et~al.}(2016)Dubbeldam, Calero, Ellis, and
  Snurr]{Dubbeldam2016Raspa}
Dubbeldam,~D.; Calero,~S.; Ellis,~D.~E.; Snurr,~R.~Q. RASPA: molecular
  simulation software for adsorption and diffusion in flexible nanoporous
  materials. \emph{Mol. Simul.} \textbf{2016}, \emph{42}, 81--101, DOI:
  \doi{10.1080/08927022.2015.1010082}\relax
\mciteBstWouldAddEndPuncttrue
\mciteSetBstMidEndSepPunct{\mcitedefaultmidpunct}
{\mcitedefaultendpunct}{\mcitedefaultseppunct}\relax
\EndOfBibitem
\bibitem[Willems \latin{et~al.}(2012)Willems, Rycroft, Kazi, Meza, and
  Haranczyk]{Willems2012Algorithms}
Willems,~T.~F.; Rycroft,~C.~H.; Kazi,~M.; Meza,~J.~C.; Haranczyk,~M. Algorithms
  and Tools for High-Throughput Geometry-Based Analysis of Crystalline Porous
  Materials. \emph{Microporous Mesoporous Mater.} \textbf{2012}, \emph{149},
  134--141, DOI: \doi{10.1016/j.micromeso.2011.08.020}\relax
\mciteBstWouldAddEndPuncttrue
\mciteSetBstMidEndSepPunct{\mcitedefaultmidpunct}
{\mcitedefaultendpunct}{\mcitedefaultseppunct}\relax
\EndOfBibitem
\bibitem[Akiba \latin{et~al.}(2019)Akiba, Sano, Yanase, Ohta, and
  Koyama]{Akiba2019Optuna}
Akiba,~T.; Sano,~S.; Yanase,~T.; Ohta,~T.; Koyama,~M. Optuna: A next-generation
  hyperparameter optimization framework. Proceedings of the 25th ACM SIGKDD
  International Conference on Knowledge Discovery \& Data Mining. 2019; pp
  2623--2631, DOI: \doi{10.1145/3292500.3330701}\relax
\mciteBstWouldAddEndPuncttrue
\mciteSetBstMidEndSepPunct{\mcitedefaultmidpunct}
{\mcitedefaultendpunct}{\mcitedefaultseppunct}\relax
\EndOfBibitem
\bibitem[Loshchilov and Hutter(2019)Loshchilov, and
  Hutter]{Loshchilov2019Decoupled}
Loshchilov,~I.; Hutter,~F. Decoupled weight decay regularization. International
  Conference on Learning Representations (ICLR). 2019\relax
\mciteBstWouldAddEndPuncttrue
\mciteSetBstMidEndSepPunct{\mcitedefaultmidpunct}
{\mcitedefaultendpunct}{\mcitedefaultseppunct}\relax
\EndOfBibitem
\bibitem[Loshchilov and Hutter(2016)Loshchilov, and Hutter]{Loshchilov2016Sgdr}
Loshchilov,~I.; Hutter,~F. {SGDR}: Stochastic gradient descent with warm
  restarts. arXiv:1608.03983, 2016\relax
\mciteBstWouldAddEndPuncttrue
\mciteSetBstMidEndSepPunct{\mcitedefaultmidpunct}
{\mcitedefaultendpunct}{\mcitedefaultseppunct}\relax
\EndOfBibitem
\bibitem[Nadeau and Bengio(2003)Nadeau, and Bengio]{Nadeau2003Inference}
Nadeau,~C.; Bengio,~Y. Inference for the Generalization Error. \emph{Mach.
  Learn.} \textbf{2003}, \emph{52}, 239--281, DOI:
  \doi{10.1023/A:1024068626366}\relax
\mciteBstWouldAddEndPuncttrue
\mciteSetBstMidEndSepPunct{\mcitedefaultmidpunct}
{\mcitedefaultendpunct}{\mcitedefaultseppunct}\relax
\EndOfBibitem
\bibitem[Kingma and Ba(2015)Kingma, and Ba]{Kingma2015Adam}
Kingma,~D.~P.; Ba,~J. Adam: A method for stochastic optimization. International
  Conference on Learning Representations (ICLR). 2015\relax
\mciteBstWouldAddEndPuncttrue
\mciteSetBstMidEndSepPunct{\mcitedefaultmidpunct}
{\mcitedefaultendpunct}{\mcitedefaultseppunct}\relax
\EndOfBibitem
\bibitem[Volkringer \latin{et~al.}(2009)Volkringer, Loiseau, Guillou,
  F{\'e}rey, Elka{\"i}m, and Vimont]{Volkringer2009Xrd}
Volkringer,~C.; Loiseau,~T.; Guillou,~N.; F{\'e}rey,~G.; Elka{\"i}m,~E.;
  Vimont,~A. {XRD} and {IR} structural investigations of a particular breathing
  effect in the {MOF}-type gallium terephthalate {MIL-53(Ga)}. \emph{Dalton
  Trans.} \textbf{2009}, 2241--2249, DOI: \doi{10.1039/B817563B}\relax
\mciteBstWouldAddEndPuncttrue
\mciteSetBstMidEndSepPunct{\mcitedefaultmidpunct}
{\mcitedefaultendpunct}{\mcitedefaultseppunct}\relax
\EndOfBibitem
\bibitem[Loiseau \latin{et~al.}(2004)Loiseau, Serre, Huguenard, Fink, Taulelle,
  Henry, Bataille, and F{\'e}rey]{Loiseau2004Rationale}
Loiseau,~T.; Serre,~C.; Huguenard,~C.; Fink,~G.; Taulelle,~F.; Henry,~M.;
  Bataille,~T.; F{\'e}rey,~G. A rationale for the large breathing of the porous
  aluminum terephthalate ({MIL-53}) upon hydration. \emph{Chem. Eur. J.}
  \textbf{2004}, \emph{10}, 1373--1382, DOI: \doi{10.1002/chem.200305413}\relax
\mciteBstWouldAddEndPuncttrue
\mciteSetBstMidEndSepPunct{\mcitedefaultmidpunct}
{\mcitedefaultendpunct}{\mcitedefaultseppunct}\relax
\EndOfBibitem
\bibitem[Serre \latin{et~al.}(2002)Serre, Millange, Thouvenot, Nogu{\`e}s,
  Marsolier, Lou{\"e}r, and F{\'e}rey]{Serre2002Very}
Serre,~C.; Millange,~F.; Thouvenot,~C.; Nogu{\`e}s,~M.; Marsolier,~G.;
  Lou{\"e}r,~D.; F{\'e}rey,~G. Very large breathing effect in the first
  nanoporous chromium({III})-based solids: {MIL-53} or
  {Cr$^{III}$(OH)$\cdot$\{O$_2$C--C$_6$H$_4$--CO$_2$\}$\cdot$\{HO$_2$C--C$_6$H$_4$--CO$_2$H\}$_x\cdot$H$_2$O$_y$}.
  \emph{J. Am. Chem. Soc.} \textbf{2002}, \emph{124}, 13519--13526\relax
\mciteBstWouldAddEndPuncttrue
\mciteSetBstMidEndSepPunct{\mcitedefaultmidpunct}
{\mcitedefaultendpunct}{\mcitedefaultseppunct}\relax
\EndOfBibitem
\bibitem[Yang \latin{et~al.}(2012)Yang, Sun, Ramirez-Cuesta, Callear, David,
  Anderson, Newby, Blake, Parker, Tang, and Schr{\"o}der]{Yang2012Selectivity}
Yang,~S.; Sun,~J.; Ramirez-Cuesta,~A.~J.; Callear,~S.~K.; David,~W. I.~F.;
  Anderson,~D.~P.; Newby,~R.; Blake,~A.~J.; Parker,~J.~E.; Tang,~C.~C.;
  Schr{\"o}der,~M. Selectivity and direct visualization of carbon dioxide and
  sulfur dioxide in a decorated porous host. \emph{Nat. Chem.} \textbf{2012},
  \emph{4}, 887--894, DOI: \doi{10.1038/nchem.1457}\relax
\mciteBstWouldAddEndPuncttrue
\mciteSetBstMidEndSepPunct{\mcitedefaultmidpunct}
{\mcitedefaultendpunct}{\mcitedefaultseppunct}\relax
\EndOfBibitem
\bibitem[Barthelet \latin{et~al.}(2002)Barthelet, Marrot, Riou, and
  F{\'e}rey]{Barthelet2002Breathing}
Barthelet,~K.; Marrot,~J.; Riou,~D.; F{\'e}rey,~G. A breathing hybrid
  organic--inorganic solid with very large pores and high magnetic
  characteristics. \emph{Angew. Chem., Int. Ed.} \textbf{2002}, \emph{41},
  281--284, DOI:
  \doi{10.1002/1521-3773(20020118)41:2<281::AID-ANIE281>3.0.CO;2-Y}\relax
\mciteBstWouldAddEndPuncttrue
\mciteSetBstMidEndSepPunct{\mcitedefaultmidpunct}
{\mcitedefaultendpunct}{\mcitedefaultseppunct}\relax
\EndOfBibitem
\bibitem[McInnes \latin{et~al.}(2018)McInnes, Healy, and
  Melville]{McInnes2018Umap}
McInnes,~L.; Healy,~J.; Melville,~J. UMAP: Uniform manifold approximation and
  projection for dimension reduction. \emph{arXiv} \textbf{2018},
  arXiv:1802.03426\relax
\mciteBstWouldAddEndPuncttrue
\mciteSetBstMidEndSepPunct{\mcitedefaultmidpunct}
{\mcitedefaultendpunct}{\mcitedefaultseppunct}\relax
\EndOfBibitem
\bibitem[Breiman(2001)]{Breiman2001Random}
Breiman,~L. Random forests. \emph{Mach. Learn.} \textbf{2001}, \emph{45},
  5--32, DOI: \doi{10.1023/A:1010933404324}\relax
\mciteBstWouldAddEndPuncttrue
\mciteSetBstMidEndSepPunct{\mcitedefaultmidpunct}
{\mcitedefaultendpunct}{\mcitedefaultseppunct}\relax
\EndOfBibitem
\bibitem[Pedregosa \latin{et~al.}(2011)Pedregosa, Varoquaux, Gramfort, Michel,
  Thirion, Grisel, Blondel, Prettenhofer, Weiss, Dubourg, Vanderplas, Passos,
  Cournapeau, Brucher, Perrot, and Duchesnay]{Pedregosa2011Scikit}
Pedregosa,~F. \latin{et~al.}  Scikit-learn: Machine learning in {Python}.
  \emph{J. Mach. Learn. Res.} \textbf{2011}, \emph{12}, 2825--2830\relax
\mciteBstWouldAddEndPuncttrue
\mciteSetBstMidEndSepPunct{\mcitedefaultmidpunct}
{\mcitedefaultendpunct}{\mcitedefaultseppunct}\relax
\EndOfBibitem
\bibitem[Wilmer \latin{et~al.}(2012)Wilmer, Kim, and Snurr]{Wilmer2012Extended}
Wilmer,~C.~E.; Kim,~K.~C.; Snurr,~R.~Q. An Extended Charge Equilibration
  Method. \emph{J. Phys. Chem. Lett.} \textbf{2012}, \emph{3}, 2506--2511, DOI:
  \doi{10.1021/jz3008485}\relax
\mciteBstWouldAddEndPuncttrue
\mciteSetBstMidEndSepPunct{\mcitedefaultmidpunct}
{\mcitedefaultendpunct}{\mcitedefaultseppunct}\relax
\EndOfBibitem
\bibitem[Hung \latin{et~al.}(2022)Hung, Xu, Kang, and Lin]{Hung2022Chemistry}
Hung,~T.-H.; Xu,~Z.-X.; Kang,~D.-Y.; Lin,~L.-C. Chemistry-Encoded Convolutional
  Neural Networks for Predicting Gaseous Adsorption in Porous Materials.
  \emph{J. Phys. Chem. C} \textbf{2022}, \emph{126}, 2813--2822, DOI:
  \doi{10.1021/acs.jpcc.1c09649}\relax
\mciteBstWouldAddEndPuncttrue
\mciteSetBstMidEndSepPunct{\mcitedefaultmidpunct}
{\mcitedefaultendpunct}{\mcitedefaultseppunct}\relax
\EndOfBibitem
\end{mcitethebibliography}


\providecommand{\latin}[1]{#1}
\makeatletter
\providecommand{\doi}
  {\begingroup\let\do\@makeother\dospecials
  \catcode`\{=1 \catcode`\}=2 \doi@aux}
\providecommand{\doi@aux}[1]{\endgroup\texttt{#1}}
\makeatother
\providecommand*\mcitethebibliography{\thebibliography}
\csname @ifundefined\endcsname{endmcitethebibliography}
  {\let\endmcitethebibliography\endthebibliography}{}
\begin{mcitethebibliography}{4}
\providecommand*\natexlab[1]{#1}
\providecommand*\mciteSetBstSublistMode[1]{}
\providecommand*\mciteSetBstMaxWidthForm[2]{}
\providecommand*\mciteBstWouldAddEndPuncttrue
  {\def\EndOfBibitem{\unskip.}}
\providecommand*\mciteBstWouldAddEndPunctfalse
  {\let\EndOfBibitem\relax}
\providecommand*\mciteSetBstMidEndSepPunct[3]{}
\providecommand*\mciteSetBstSublistLabelBeginEnd[3]{}
\providecommand*\EndOfBibitem{}
\mciteSetBstSublistMode{f}
\mciteSetBstMaxWidthForm{subitem}{(\alph{mcitesubitemcount})}
\mciteSetBstSublistLabelBeginEnd
  {\mcitemaxwidthsubitemform\space}
  {\relax}
  {\relax}

\bibitem[Ran \latin{et~al.}(2024)Ran, Sharma, Balestra, Li, Calero, Vlugt,
  Snurr, and Dubbeldam]{Ran2024Raspa3}
Ran,~Y.~A.; Sharma,~S.; Balestra,~S. R.~G.; Li,~Z.; Calero,~S.; Vlugt,~T.
  J.~H.; Snurr,~R.~Q.; Dubbeldam,~D. {RASPA3}: A {Monte Carlo} code for
  computing adsorption and diffusion in nanoporous materials and thermodynamics
  properties of fluids. \emph{J. Chem. Phys.} \textbf{2024}, \emph{161},
  114106, DOI: \doi{10.1063/5.0226249}\relax
\mciteBstWouldAddEndPuncttrue
\mciteSetBstMidEndSepPunct{\mcitedefaultmidpunct}
{\mcitedefaultendpunct}{\mcitedefaultseppunct}\relax
\EndOfBibitem
\bibitem[Abascal and Vega(2005)Abascal, and Vega]{Abascal2005General}
Abascal,~J. L.~F.; Vega,~C. A general purpose model for the condensed phases of
  water: {TIP4P/2005}. \emph{J. Chem. Phys.} \textbf{2005}, \emph{123}, 234505,
  DOI: \doi{10.1063/1.2121687}\relax
\mciteBstWouldAddEndPuncttrue
\mciteSetBstMidEndSepPunct{\mcitedefaultmidpunct}
{\mcitedefaultendpunct}{\mcitedefaultseppunct}\relax
\EndOfBibitem
\bibitem[Rapp{\'e} \latin{et~al.}(1992)Rapp{\'e}, Casewit, Colwell, Goddard,
  and Skiff]{Rappe1992Uff}
Rapp{\'e},~A.~K.; Casewit,~C.~J.; Colwell,~K.~S.; Goddard,~W.~A.; Skiff,~W.~M.
  {UFF}, a full periodic table force field for molecular mechanics and
  molecular dynamics simulations. \emph{J. Am. Chem. Soc.} \textbf{1992},
  \emph{114}, 10024--10035, DOI: \doi{10.1021/ja00051a040}\relax
\mciteBstWouldAddEndPuncttrue
\mciteSetBstMidEndSepPunct{\mcitedefaultmidpunct}
{\mcitedefaultendpunct}{\mcitedefaultseppunct}\relax
\EndOfBibitem
\end{mcitethebibliography}

\begin{tocentry}
\centering
\includegraphics[width=3.25in,height=1.75in,keepaspectratio]{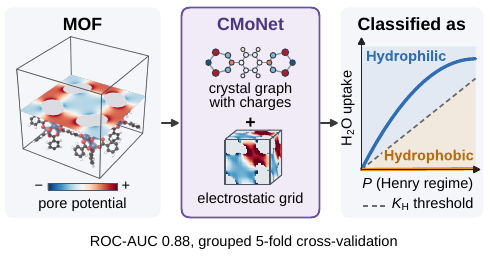}
\end{tocentry}

\end{document}


\singlespacing

\begin{table}[H]\hypertarget{SItable1}{}
\caption{Criteria used to identify computation-ready (CR) structures.}
\label{tab:S1}
\centering
\begin{tabular}{lll}
\toprule
Method & Criterion & CR condition \\
\midrule
\multirow{4}{*}{Chen--Manz} & overbonded carbon & False \\
 & underbonded carbon & False \\
 & atom overlapping & False \\
 & isolated & False \\
\midrule
\multirow{12}{*}{MOFChecker} & has\_atomic\_overlaps & False \\
 & has\_overcoordinated\_c & False \\
 & has\_overcoordinated\_n & False \\
 & has\_overcoordinated\_h & False \\
 & has\_suspicious\_terminal\_oxo & False \\
 & has\_undercoordinated\_c & False \\
 & has\_undercoordinated\_n & False \\
 & has\_high\_charges & False \\
 & has\_metal & True \\
 & has\_lone\_molecule & False \\
 & has\_carbon & True \\
 & is\_porous & True \\
\midrule
\multirow{8}{*}{MOSAEC} & impossible & False \\
 & unknown & False \\
 & zero\_valence & False \\
 & noint\_flag & False \\
 & low\_prob\_1 & False \\
 & low\_prob\_2 & False \\
 & low\_prob\_3 & False \\
 & low\_prob\_multi & False \\
\midrule
MOFClassifier & CLscore & $\geq 0.5$ \\
\bottomrule
\end{tabular}
\par\vspace{2pt}
{\footnotesize\raggedright Of the 8,856 ASR structures, 6,594 passed all four methods. Structures failing each method (a structure can fail more than one): Chen--Manz 0, MOFChecker 8, MOSAEC 1,514, MOFClassifier ($\mathrm{CLscore} < 0.5$) 1,882, and one structure that MOFClassifier could not score was also removed; 2,262 structures were removed in total. All structures were scored directly with MOFClassifier; where the database provides a score, the two agree (largest difference $4\times10^{-7}$).\par}
\end{table}

\begin{table}[H]\hypertarget{SItable2}{}
\caption{Convergence of the real space sum of the Ewald potential. Grids computed with the periodic images up to $\pm1$ (as used) and $\pm3$ lattice translations along each axis in the real space sum; $\pm3$ and $\pm5$ differ by less than $10^{-5}$~V. Maximum absolute difference at the accessible grid points, given in units of the training standard deviation of each channel, and the correlation between the two grids. For the field, the worst of the three components is given. The cells were chosen by their smallest perpendicular width: the narrowest cell, the 2nd percentile, the cell with the 2nd-percentile lattice length, and the median.}
\label{tab:S2}
\centering
\small
\begin{tabular}{lcccc}
\toprule
Structure (minimum width) & $\max|\Delta\phi|$ & $r(\phi)$ & $\max|\Delta E|$ & $r(E)$ \\
\midrule
2022[Ce][nan]3[ASR]1 (4.04~\AA) & 0.24 & 0.9992 & 0.59 & 0.843 \\
2014[Cd][svg]3[ASR]1 (5.88~\AA) & 0.05 & 0.993 & 0.16 & 0.9945 \\
2022[Zn][nan]3[ASR]16 (6.32~\AA) & 0.03 & 0.99987 & 0.11 & 0.9994 \\
2012[Co][sqp]3[ASR]1 (9.97~\AA) & 0.0004 & 1.0000 & 0.001 & 1.0000 \\
\bottomrule
\end{tabular}

\end{table}

\begin{table}[H]\hypertarget{SItable3}{}
\caption{Selection of the pooling strategy. Validation and test ROC-AUC of the three pooling strategies of CMoNet in each split (mean of the three runs with different random seeds), computed per MOF (duplicate group and label) at the selected epoch of each run. The main model was chosen by the validation ROC-AUC.}
\label{tab:S3}
\centering
\small
\setlength{\tabcolsep}{4pt}
\begin{tabular}{lcccc}
\toprule
Split & CMoNet (Mean) & CMoNet (Gate) & CMoNet (GCCA) & \makecell{Validation rank\\(Mean, Gate, GCCA)} \\
\midrule
1 & 0.896 / 0.884 & 0.900 / 0.879 & 0.921 / 0.891 & 3, 2, 1 \\
2 & 0.909 / 0.851 & 0.908 / 0.865 & 0.920 / 0.900 & 2, 3, 1 \\
3 & 0.927 / 0.865 & 0.926 / 0.868 & 0.938 / 0.868 & 2, 3, 1 \\
4 & 0.850 / 0.877 & 0.865 / 0.874 & 0.872 / 0.884 & 3, 2, 1 \\
5 & 0.901 / 0.872 & 0.899 / 0.867 & 0.909 / 0.877 & 2, 3, 1 \\
\makecell[l]{Mean (standard\\deviation)} & \makecell{0.897 (0.029) /\\0.870 (0.013)} & \makecell{0.900 (0.022) /\\0.871 (0.006)} & \makecell{0.912 (0.025) /\\0.884 (0.012)} & -- \\
\bottomrule
\end{tabular}
\par\smallskip
{\footnotesize\raggedright Values are validation / test ROC-AUC. On the validation sets, CMoNet (GCCA) exceeds CMoNet (Mean) by 0.015 (higher in all five splits).\par}
\end{table}

\begin{table}[H]\hypertarget{SItable4}{}
\caption{ROC-AUC (accuracy) evaluated at three levels: each structure, each MOF (duplicate group and label) as in the main text, and each group with its majority label (groups with equal numbers of each label excluded). Mean over the five split averages.}
\label{tab:S4}
\centering
\small
\begin{tabular}{lccc}
\toprule
Model & Structure (2,674) & MOF (1,659) & Group, majority label (1,618) \\
\midrule
CMoNet (GCCA) & 0.896 (0.842) & 0.884 (0.809) & 0.891 (0.818) \\
CMoNet (Mean) & 0.888 (0.825) & 0.870 (0.796) & 0.875 (0.802) \\
CMoNet (Gate) & 0.891 (0.831) & 0.871 (0.793) & 0.875 (0.800) \\
PMTransformer & 0.855 (0.812) & 0.841 (0.785) & 0.847 (0.792) \\
CGCNN & 0.851 (0.791) & 0.838 (0.740) & 0.843 (0.747) \\
MOFormer & 0.783 (0.753) & 0.753 (0.710) & 0.759 (0.715) \\
\bottomrule
\end{tabular}
\end{table}

\begin{table}[H]\hypertarget{SItable5}{}
\caption{Hyperparameter search space for CMoNet. The learning rate and
weight decay were sampled log-uniformly; the remaining parameters were
sampled from the listed values.}
\label{tab:S5}
\centering
\begin{tabular}{lll}
\toprule
Parameter & Range & Component \\
\midrule
Learning rate & \sci{3}{-5} to \sci{1}{-3} & Training \\
Weight decay & \sci{1}{-4} to 1 & Training \\
Batch size & [32, 64, 128, 256] & Training \\
Dropout & [0.10, 0.15, 0.20, 0.30] & Training \\
Atom feature length & [64, 128, 256] & Graph encoder \\
Number of convolution layers & [3, 4, 5] & Graph encoder \\
Graph hidden dimension & [128, 256, 512] & Graph encoder \\
Grid hidden dimension & [128, 256, 512] & Grid encoder \\
Embedding dimension & [128, 256] & Fusion \\
Fusion hidden dimension & [128, 256] & Fusion \\
Number of attention heads & [2, 4, 8] & Fusion (GCCA only) \\
\bottomrule
\end{tabular}
\end{table}

\begin{table}[H]\hypertarget{SItable6}{}
\caption{ROC-AUC of the models trained as classifiers and by regression on
$\log_{10}\KH$, on the same 2,609 test structures. Mean (standard deviation)
over the five split averages; the difference (regression minus classification)
is given with the number of splits in which regression is higher, the $p$-value
of the corrected resampled $t$-test, and the hierarchical bootstrap 95\%
interval. The classifiers (Section~2.4 of the main text) were tuned with 100
epochs and a patience of 10 and trained with 300 epochs and a patience of 30.
The classification models w/o volume and w/o charge use mean pooling and are
compared with the regression models of the same pooling.}
\label{tab:S6}
\centering
\footnotesize
\begin{tabular}{lccccc}
\toprule
Model & Classification & Regression & Difference & Splits higher, $p$ & 95\% interval \\
\midrule
CMoNet (GCCA) & 0.843 (0.018) & 0.884 (0.014) & $+0.042$ & 5/5, 0.024 & $+0.024$, $+0.061$ \\
CMoNet (Mean) & 0.833 (0.022) & 0.871 (0.010) & $+0.038$ & 5/5, 0.10 & $+0.014$, $+0.063$ \\
CMoNet (Gate) & 0.847 (0.008) & 0.873 (0.004) & $+0.026$ & 5/5, 0.011 & $+0.012$, $+0.040$ \\
PMTransformer & 0.811 (0.025) & 0.843 (0.011) & $+0.032$ & 5/5, 0.048 & $+0.016$, $+0.050$ \\
CGCNN & 0.813 (0.016) & 0.842 (0.026) & $+0.029$ & 5/5, 0.28 & $+0.002$, $+0.060$ \\
MOFormer & 0.756 (0.021) & 0.757 (0.039) & $+0.001$ & 2/5, 0.96 & $-0.024$, $+0.027$ \\
w/o volume (Mean) & 0.838 (0.019) & 0.869 (0.009) & $+0.031$ & 5/5, 0.18 & $+0.006$, $+0.058$ \\
w/o charge (Mean) & 0.837 (0.018) & 0.859 (0.015) & $+0.022$ & 5/5, 0.20 & $+0.002$, $+0.044$ \\
w/o grid & 0.841 (0.015) & 0.857 (0.018) & $+0.017$ & 4/5, 0.25 & $-0.003$, $+0.036$ \\
Graph only & 0.845 (0.012) & 0.862 (0.010) & $+0.017$ & 4/5, 0.24 & $-0.003$, $+0.036$ \\
Graph only w/o charge & 0.821 (0.012) & 0.855 (0.014) & $+0.034$ & 5/5, 0.048 & $+0.014$, $+0.053$ \\
w/o graph & 0.774 (0.016) & 0.811 (0.029) & $+0.036$ & 5/5, 0.074 & $+0.015$, $+0.059$ \\
Grid only & 0.769 (0.023) & 0.818 (0.018) & $+0.049$ & 5/5, 0.040 & $+0.026$, $+0.074$ \\
\bottomrule
\end{tabular}
\end{table}

\begin{table}[H]\hypertarget{SItable7}{}
\caption{Hyperparameter search space for CGCNN. The learning rate and weight
decay were sampled log-uniformly; the remaining parameters were sampled from
the listed values.}
\label{tab:S7}
\centering
\begin{tabular}{ll}
\toprule
Parameter & Range \\
\midrule
Learning rate & \sci{3}{-5} to \sci{1}{-3} \\
Weight decay & \sci{1}{-4} to 1 \\
Batch size & [32, 64, 128, 256] \\
Atom feature length & [64, 128, 256] \\
Number of convolution layers & [3, 4, 5] \\
Hidden feature length & [128, 256, 512] \\
Number of hidden layers & [1, 2, 3] \\
\bottomrule
\end{tabular}
\end{table}

\begin{table}[H]\hypertarget{SItable8}{}
\caption{Fine-tuning settings of the pretrained benchmark models in the original implementations and in this work.}
\label{tab:S8}
\centering
\small
\begin{tabular}{>{\raggedright\arraybackslash}p{4.1cm}>{\raggedright\arraybackslash}p{4.9cm}>{\raggedright\arraybackslash}p{5.6cm}}
\toprule
Setting & Original implementation & This work \\
\midrule
\multicolumn{3}{l}{\textit{MOFormer}} \\
Optimizer & Adam & Adam \\
Batch size & 64 & 64 \\
Weight decay & \sci{1}{-6} & \sci{1}{-6} \\
Learning rate (head / encoder) & 0.01 / \sci{5}{-5} & 0.01 / \sci{5}{-5} \\
Learning-rate schedule & constant & cosine annealing over 200 epochs \\
Gradient clipping & none & norm 1.0 \\
Regression head & four linear layers & four linear layers (512--256--128--64--1) \\
Target & standardized by the training set & $\log_{10}\KH$, standardized by the training set \\
Loss & mean squared error & mean squared error with group weights (Section~2.4) \\
Epochs & 200 & at most 200, early stopping (patience 10) \\
Model selection & best validation MAE (regression) & best validation ROC-AUC per MOF \\
\midrule
\multicolumn{3}{l}{\textit{PMTransformer}} \\
Optimizer & AdamW & AdamW \\
Batch size & 32 & 32 \\
Weight decay & 0.01 & 0.01 \\
Learning rate & \sci{1}{-4}, 5\% warm-up, linear decay & \sci{1}{-4}, 5\% warm-up, linear decay \\
Epochs & 20 & 20, no early stopping \\
Target & standardized by the training set & $\log_{10}\KH$, standardized by the training set \\
Loss & mean squared error (regression) & mean squared error with group weights (Section~2.4) \\
Model selection & best value of its validation metric & best validation ROC-AUC per MOF \\
\bottomrule
\end{tabular}
\end{table}

\begin{figure}[H]\hypertarget{SIfigure1}{}
\centering
\figfile{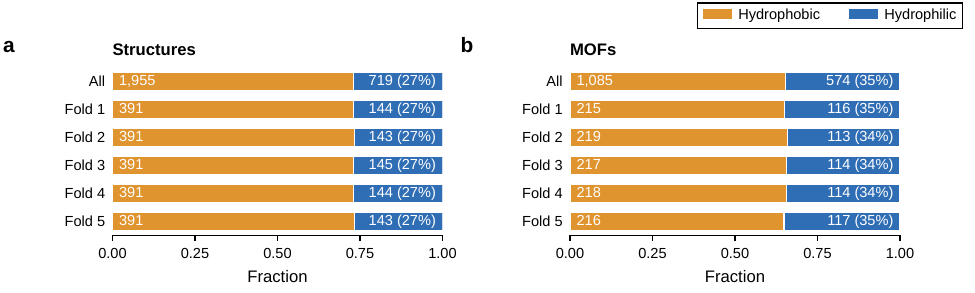}
\caption{Class composition of the full dataset and of the test sets of the five folds,
counted (a) by structure and (b) by MOF, where a MOF is a duplicate group, divided by class when
its structures carry both labels. The numbers give the hydrophobic and hydrophilic
counts. For 58 of the 2,674 structures, the database marks the water
simulation as failed or incomplete; their labels were used as reported.}
\label{fig:S1}
\end{figure}

\begin{figure}[H]\hypertarget{SIfigure2}{}
\centering
\figfile{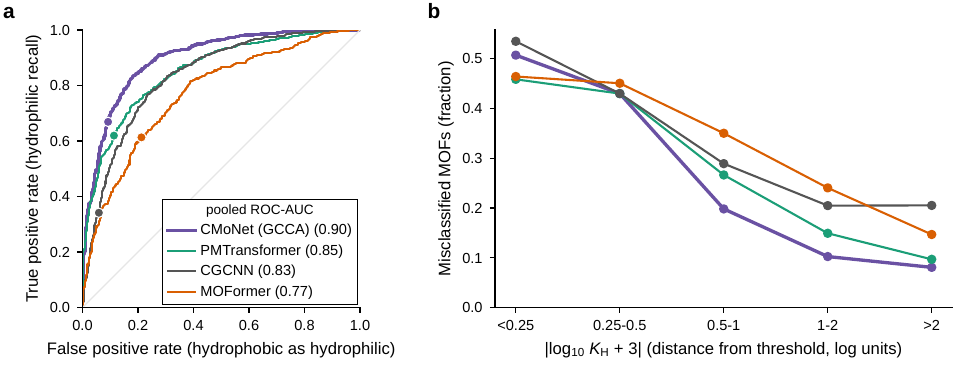}
\caption{ROC curves and misclassification by distance from the threshold. (a) ROC
curves with the predictions of all runs pooled; markers give the operating point
at the threshold of $-3$. (b) Fraction of test MOFs misclassified against the
distance of the reference $\log_{10}\KH$ from the threshold. The bins contain
144, 128, 308, 645, and 434 MOFs (MOFormer: 125, 111, 260, 566, and 375).}
\label{fig:S2}
\end{figure}

\begin{table}[H]\hypertarget{SItable9}{}
\caption{Change in ROC-AUC when the 228 structures of the 33 groups with both labels are removed from the test sets. No model was retrained.}
\label{tab:S9}
\centering
\small
\begin{tabular}{lc}
\toprule
Model & ROC-AUC, all $\to$ without mixed-label groups \\
\midrule
CMoNet (GCCA) & 0.884 $\to$ 0.892 ($+0.008$) \\
CMoNet (Mean) & $+0.007$ \\
CMoNet (Gate) & $+0.006$ \\
PMTransformer & $+0.011$ \\
CGCNN & $+0.009$ \\
MOFormer & $+0.009$ \\
Descriptor RF & $+0.009$ \\
Ablation variants & $+0.006$ to $+0.011$ \\
\bottomrule
\end{tabular}
\end{table}

\begin{figure}[H]\hypertarget{SIfigure3}{}
\centering
\figfile{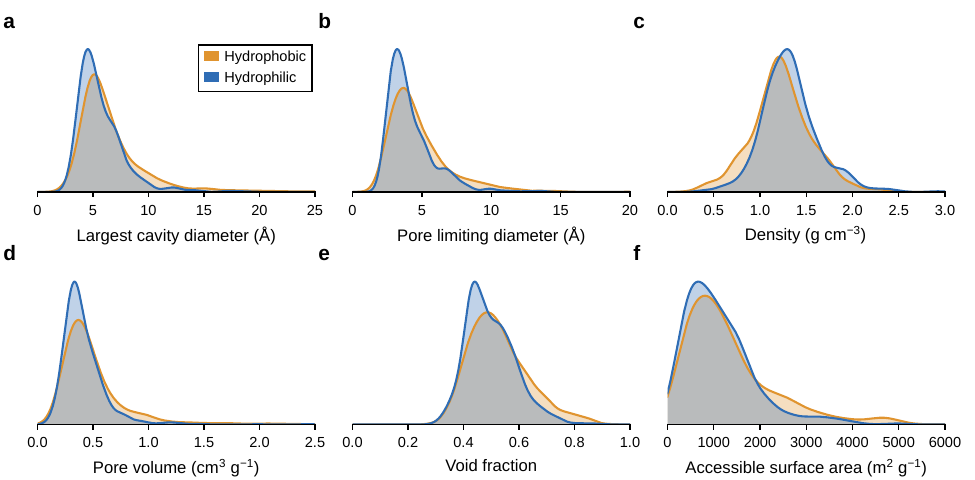}
\caption{Distributions of (a) largest cavity diameter, (b) pore limiting diameter, (c)
density, (d) pore volume, (e) void fraction, and (f) accessible surface area
for hydrophobic and hydrophilic MOFs. The kernel density estimates weight each
structure by the inverse of the number of structures in its MOF, so that each
MOF counts once. Panel (f) excludes the structures with zero accessible
surface area.}
\label{fig:S3}
\end{figure}

\begin{figure}[H]\hypertarget{SIfigure4}{}
\centering
\figfile{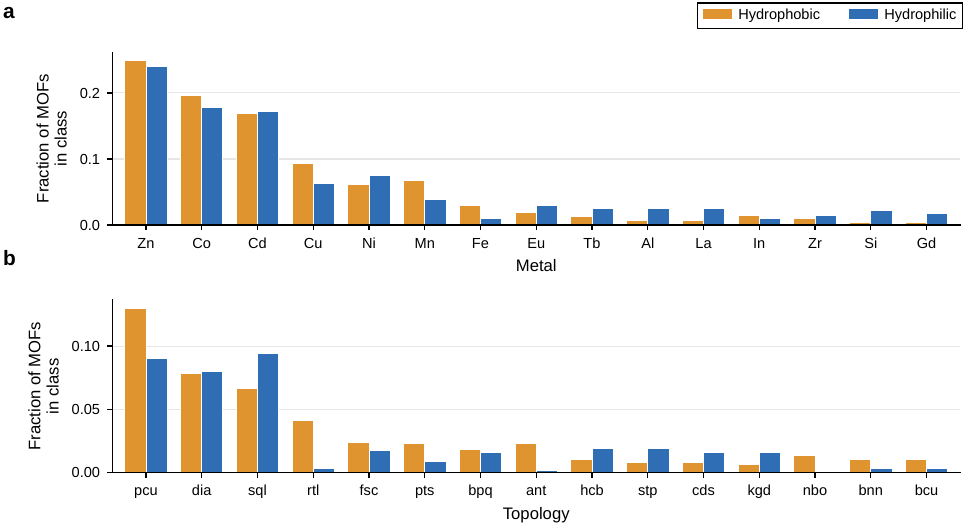}
\caption{Fraction of hydrophobic and hydrophilic MOFs containing (a) each of the 15 most common metals and (b) each of the 15 most common topologies, with each MOF counted once. A MOF with several metals is counted for each; unnamed, unstable, and mismatched topologies are excluded.}
\label{fig:S4}
\end{figure}

\begin{table}[H]\hypertarget{SItable10}{}
\caption{Optimal hyperparameters of CMoNet for the three pooling strategies
in each split. The number of attention heads applies only to GCCA.}
\label{tab:S10}
\centering
\small
\resizebox{\linewidth}{!}{%
\begin{tabular}{lccccc}
\toprule
Parameter & Split 1 & Split 2 & Split 3 & Split 4 & Split 5 \\
\midrule
\multicolumn{6}{l}{\textit{CMoNet (GCCA)}} \\
Learning rate & \sci{5.39}{-4} & \sci{4.21}{-4} & \sci{1.40}{-4} & \sci{6.15}{-5} & \sci{2.92}{-4} \\
Weight decay & \sci{7.14}{-4} & \sci{1.06}{-4} & \sci{2.98}{-3} & \sci{4.34}{-2} & \sci{8.82}{-4} \\
Batch size & 128 & 64 & 128 & 64 & 64 \\
Dropout & 0.15 & 0.30 & 0.15 & 0.30 & 0.30 \\
Atom feature length & 64 & 64 & 256 & 128 & 64 \\
Number of convolution layers & 5 & 5 & 3 & 4 & 4 \\
Graph hidden dimension & 256 & 128 & 128 & 512 & 128 \\
Grid hidden dimension & 512 & 256 & 512 & 512 & 256 \\
Embedding dimension & 256 & 128 & 256 & 128 & 256 \\
Fusion hidden dimension & 128 & 256 & 128 & 256 & 256 \\
Number of attention heads & 4 & 8 & 8 & 2 & 2 \\
\midrule
\multicolumn{6}{l}{\textit{CMoNet (Mean)}} \\
Learning rate & \sci{4.76}{-4} & \sci{1.94}{-4} & \sci{1.23}{-4} & \sci{2.03}{-4} & \sci{3.76}{-4} \\
Weight decay & \sci{3.29}{-2} & \sci{3.41}{-4} & \sci{6.79}{-3} & \sci{2.50}{-4} & \sci{2.20}{-2} \\
Batch size & 32 & 256 & 32 & 128 & 256 \\
Dropout & 0.15 & 0.15 & 0.30 & 0.30 & 0.10 \\
Atom feature length & 64 & 64 & 64 & 64 & 64 \\
Number of convolution layers & 5 & 5 & 4 & 4 & 4 \\
Graph hidden dimension & 512 & 512 & 256 & 256 & 512 \\
Grid hidden dimension & 128 & 128 & 512 & 256 & 256 \\
Embedding dimension & 128 & 256 & 128 & 128 & 128 \\
Fusion hidden dimension & 128 & 256 & 128 & 128 & 256 \\
\midrule
\multicolumn{6}{l}{\textit{CMoNet (Gate)}} \\
Learning rate & \sci{4.56}{-4} & \sci{8.93}{-5} & \sci{4.99}{-5} & \sci{6.58}{-5} & \sci{1.89}{-4} \\
Weight decay & \sci{1.28}{-4} & \sci{1.14}{-4} & \sci{1.70}{-4} & \sci{4.55}{-3} & \sci{5.03}{-4} \\
Batch size & 64 & 32 & 32 & 256 & 128 \\
Dropout & 0.30 & 0.10 & 0.10 & 0.10 & 0.10 \\
Atom feature length & 64 & 256 & 128 & 128 & 64 \\
Number of convolution layers & 4 & 5 & 5 & 5 & 5 \\
Graph hidden dimension & 128 & 256 & 512 & 128 & 512 \\
Grid hidden dimension & 256 & 512 & 256 & 256 & 256 \\
Embedding dimension & 256 & 256 & 256 & 256 & 128 \\
Fusion hidden dimension & 128 & 128 & 128 & 128 & 256 \\
\bottomrule
\end{tabular}}
\end{table}

\begin{table}[H]\hypertarget{SItable11}{}
\caption{Optimal hyperparameters of CGCNN in each split.}
\label{tab:S11}
\centering
\small
\setlength{\tabcolsep}{5pt}
\begin{tabular}{lccccc}
\toprule
Parameter & Split 1 & Split 2 & Split 3 & Split 4 & Split 5 \\
\midrule
Learning rate & \sci{1.37}{-4} & \sci{8.40}{-5} & \sci{3.27}{-4} & \sci{2.51}{-4} & \sci{9.95}{-5} \\
Weight decay & \sci{2.20}{-2} & \sci{2.97}{-3} & \sci{3.67}{-4} & \sci{1.21}{-4} & \sci{6.64}{-2} \\
Batch size & 64 & 32 & 64 & 32 & 128 \\
Atom feature length & 128 & 128 & 64 & 64 & 256 \\
Number of convolution layers & 3 & 3 & 5 & 4 & 4 \\
Hidden feature length & 512 & 512 & 128 & 256 & 512 \\
Number of hidden layers & 3 & 3 & 3 & 1 & 1 \\
\bottomrule
\end{tabular}
\end{table}

\begin{table}[H]\hypertarget{SItable12}{}
\caption{Pairwise comparisons between models (A minus B). Mean over the five splits of
the differences between split averages, with the number of splits in which A is
higher and the $p$-value of the corrected resampled $t$-test in parentheses, and
the hierarchical bootstrap 95\% interval below (Section~2.4 of the main text).
Recall refers to the hydrophilic class.}
\label{tab:S12}
\centering
\footnotesize
\setlength{\tabcolsep}{4pt}
\resizebox{\linewidth}{!}{%
\begin{tabular}{lcccc}
\toprule
Comparison (A vs B) & $\Delta$ROC-AUC & $\Delta$Accuracy & $\Delta$MCC & $\Delta$Recall \\
\midrule
\multicolumn{5}{l}{\textit{Pooling strategies}} \\
CMoNet (Mean) vs CMoNet (Gate) & \makecell{$-0.001$ (3/5, 0.885)\\{[}$-0.012$, $+0.009${]}} & \makecell{$+0.003$ (3/5, 0.760)\\{[}$-0.014$, $+0.020${]}} & \makecell{$+0.021$ (4/5, 0.571)\\{[}$-0.031$, $+0.064${]}} & \makecell{$+0.088$ (4/5, 0.409)\\{[}$-0.033$, $+0.178${]}} \\
CMoNet (GCCA) vs CMoNet (Mean) & \makecell{$+0.014$ (5/5, 0.356)\\{[}$-0.002$, $+0.034${]}} & \makecell{$+0.013$ (2/5, 0.553)\\{[}$-0.010$, $+0.041${]}} & \makecell{$+0.016$ (2/5, 0.780)\\{[}$-0.040$, $+0.089${]}} & \makecell{$-0.048$ (1/5, 0.657)\\{[}$-0.151$, $+0.075${]}} \\
CMoNet (GCCA) vs CMoNet (Gate) & \makecell{$+0.013$ (4/5, 0.216)\\{[}$-0.001$, $+0.028${]}} & \makecell{$+0.016$ (3/5, 0.342)\\{[}$-0.004$, $+0.037${]}} & \makecell{$+0.037$ (4/5, 0.304)\\{[}$-0.007$, $+0.081${]}} & \makecell{$+0.040$ (3/5, 0.440)\\{[}$-0.019$, $+0.102${]}} \\
\midrule
\multicolumn{5}{l}{\textit{Benchmark models}} \\
CMoNet (GCCA) vs PMTransformer & \makecell{$+0.043$ (5/5, 0.003)\\{[}$+0.023$, $+0.064${]}} & \makecell{$+0.025$ (5/5, 0.044)\\{[}$+0.004$, $+0.045${]}} & \makecell{$+0.060$ (5/5, 0.037)\\{[}$+0.013$, $+0.107${]}} & \makecell{$+0.041$ (4/5, 0.360)\\{[}$-0.017$, $+0.095${]}} \\
CMoNet (GCCA) vs CGCNN & \makecell{$+0.045$ (5/5, 0.088)\\{[}$+0.016$, $+0.072${]}} & \makecell{$+0.070$ (5/5, 0.035)\\{[}$+0.041$, $+0.101${]}} & \makecell{$+0.185$ (5/5, 0.059)\\{[}$+0.101$, $+0.276${]}} & \makecell{$+0.259$ (4/5, 0.109)\\{[}$+0.095$, $+0.403${]}} \\
CMoNet (GCCA) vs MOFormer\textsuperscript{\emph{a}} & \makecell{$+0.135$ (5/5, 0.008)\\{[}$+0.098$, $+0.174${]}} & \makecell{$+0.102$ (5/5, 0.004)\\{[}$+0.074$, $+0.131${]}} & \makecell{$+0.222$ (5/5, 0.001)\\{[}$+0.167$, $+0.279${]}} & \makecell{$+0.084$ (5/5, 0.075)\\{[}$+0.028$, $+0.140${]}} \\
CMoNet (GCCA) vs Descriptor RF & \makecell{$+0.096$ (5/5, 0.002)\\{[}$+0.070$, $+0.125${]}} & \makecell{$+0.072$ (5/5, 0.005)\\{[}$+0.048$, $+0.100${]}} & \makecell{$+0.174$ (5/5, 0.003)\\{[}$+0.120$, $+0.234${]}} & \makecell{$+0.123$ (5/5, 0.027)\\{[}$+0.061$, $+0.181${]}} \\
\midrule
\multicolumn{5}{l}{\textit{Ablation variants}} \\
CMoNet (GCCA) vs w/o volume & \makecell{$-0.000$ (2/5, 0.962)\\{[}$-0.011$, $+0.010${]}} & \makecell{$-0.009$ (1/5, 0.396)\\{[}$-0.023$, $+0.005${]}} & \makecell{$-0.021$ (1/5, 0.374)\\{[}$-0.053$, $+0.010${]}} & \makecell{$-0.024$ (3/5, 0.535)\\{[}$-0.073$, $+0.018${]}} \\
CMoNet (GCCA) vs w/o charge & \makecell{$-0.000$ (2/5, 0.987)\\{[}$-0.011$, $+0.011${]}} & \makecell{$-0.007$ (1/5, 0.429)\\{[}$-0.020$, $+0.007${]}} & \makecell{$-0.014$ (1/5, 0.455)\\{[}$-0.046$, $+0.018${]}} & \makecell{$-0.010$ (3/5, 0.672)\\{[}$-0.046$, $+0.023${]}} \\
CMoNet (GCCA) vs w/o grid & \makecell{$+0.031$ (5/5, 0.043)\\{[}$+0.009$, $+0.051${]}} & \makecell{$+0.028$ (4/5, 0.297)\\{[}$-0.001$, $+0.063${]}} & \makecell{$+0.054$ (4/5, 0.292)\\{[}$-0.006$, $+0.119${]}} & \makecell{$+0.034$ (3/5, 0.692)\\{[}$-0.044$, $+0.138${]}} \\
CMoNet (GCCA) vs Graph only & \makecell{$+0.025$ (5/5, 0.062)\\{[}$+0.004$, $+0.045${]}} & \makecell{$+0.033$ (5/5, 0.116)\\{[}$+0.011$, $+0.058${]}} & \makecell{$+0.055$ (5/5, 0.115)\\{[}$+0.008$, $+0.100${]}} & \makecell{$-0.002$ (2/5, 0.967)\\{[}$-0.051$, $+0.050${]}} \\
CMoNet (GCCA) vs Graph only w/o charge & \makecell{$+0.035$ (5/5, 0.005)\\{[}$+0.017$, $+0.054${]}} & \makecell{$+0.032$ (5/5, 0.010)\\{[}$+0.015$, $+0.051${]}} & \makecell{$+0.075$ (5/5, 0.030)\\{[}$+0.032$, $+0.121${]}} & \makecell{$+0.076$ (4/5, 0.412)\\{[}$-0.022$, $+0.181${]}} \\
CMoNet (GCCA) vs w/o graph & \makecell{$+0.074$ (5/5, 0.010)\\{[}$+0.050$, $+0.100${]}} & \makecell{$+0.049$ (5/5, 0.034)\\{[}$+0.025$, $+0.074${]}} & \makecell{$+0.108$ (5/5, 0.044)\\{[}$+0.054$, $+0.166${]}} & \makecell{$+0.047$ (4/5, 0.536)\\{[}$-0.044$, $+0.122${]}} \\
CMoNet (GCCA) vs Grid only & \makecell{$+0.069$ (5/5, 0.004)\\{[}$+0.049$, $+0.090${]}} & \makecell{$+0.053$ (5/5, 0.026)\\{[}$+0.029$, $+0.079${]}} & \makecell{$+0.113$ (5/5, 0.050)\\{[}$+0.055$, $+0.174${]}} & \makecell{$+0.025$ (3/5, 0.660)\\{[}$-0.043$, $+0.094${]}} \\
CMoNet (Mean) vs w/o grid & \makecell{$+0.017$ (4/5, 0.387)\\{[}$-0.009$, $+0.042${]}} & \makecell{$+0.015$ (3/5, 0.663)\\{[}$-0.026$, $+0.055${]}} & \makecell{$+0.038$ (4/5, 0.648)\\{[}$-0.060$, $+0.123${]}} & \makecell{$+0.082$ (4/5, 0.567)\\{[}$-0.079$, $+0.209${]}} \\
\bottomrule
\end{tabular}}
\par\smallskip
{\footnotesize\raggedright \textsuperscript{\emph{a}}Compared on the 1,436 MOFs that all models could process, with the predictions of both models averaged over the structures that MOFormer could process.\par}
\end{table}

\begin{table}[H]
\ContinuedFloat
\captionsetup{singlelinecheck=false}
\caption[]{(continued)}
\centering
\footnotesize
\setlength{\tabcolsep}{4pt}
\resizebox{\linewidth}{!}{%
\begin{tabular}{lcccc}
\toprule
Comparison (A vs B) & $\Delta$ROC-AUC & $\Delta$Accuracy & $\Delta$MCC & $\Delta$Recall \\
\midrule
\multicolumn{5}{l}{\textit{Charge inputs (graph and grid)}} \\
w/o charge vs Graph only & \makecell{$+0.025$ (5/5, 0.025)\\{[}$+0.005$, $+0.045${]}} & \makecell{$+0.040$ (5/5, 0.153)\\{[}$+0.011$, $+0.071${]}} & \makecell{$+0.069$ (5/5, 0.168)\\{[}$+0.010$, $+0.128${]}} & \makecell{$+0.009$ (3/5, 0.857)\\{[}$-0.053$, $+0.067${]}} \\
w/o charge vs Graph only w/o charge & \makecell{$+0.035$ (5/5, 0.007)\\{[}$+0.017$, $+0.055${]}} & \makecell{$+0.039$ (5/5, 0.014)\\{[}$+0.020$, $+0.059${]}} & \makecell{$+0.090$ (5/5, 0.035)\\{[}$+0.039$, $+0.142${]}} & \makecell{$+0.087$ (4/5, 0.277)\\{[}$+0.003$, $+0.177${]}} \\
Graph only vs Graph only w/o charge & \makecell{$+0.010$ (4/5, 0.494)\\{[}$-0.008$, $+0.029${]}} & \makecell{$-0.001$ (3/5, 0.955)\\{[}$-0.026$, $+0.024${]}} & \makecell{$+0.021$ (2/5, 0.646)\\{[}$-0.029$, $+0.081${]}} & \makecell{$+0.078$ (4/5, 0.444)\\{[}$-0.026$, $+0.192${]}} \\
Graph only w/o charge vs CGCNN & \makecell{$+0.010$ (4/5, 0.697)\\{[}$-0.022$, $+0.039${]}} & \makecell{$+0.038$ (5/5, 0.212)\\{[}$+0.005$, $+0.072${]}} & \makecell{$+0.109$ (5/5, 0.208)\\{[}$+0.021$, $+0.202${]}} & \makecell{$+0.182$ (5/5, 0.132)\\{[}$+0.068$, $+0.297${]}} \\
w/o graph vs Grid only & \makecell{$-0.005$ (2/5, 0.436)\\{[}$-0.019$, $+0.004${]}} & \makecell{$+0.004$ (4/5, 0.405)\\{[}$-0.008$, $+0.016${]}} & \makecell{$+0.004$ (3/5, 0.464)\\{[}$-0.021$, $+0.031${]}} & \makecell{$-0.022$ (1/5, 0.505)\\{[}$-0.060$, $+0.021${]}} \\
\midrule
\multicolumn{5}{l}{\textit{Grid with the accessibility mask only}\textsuperscript{\emph{b}}} \\
Mask grid vs w/o charge & \makecell{$-0.073$ (0/5, 0.011)\\{[}$-0.099$, $-0.049${]}} & -- & -- & -- \\
Mask grid (all points) vs w/o charge & \makecell{$-0.066$ (0/5, 0.002)\\{[}$-0.085$, $-0.046${]}} & -- & -- & -- \\
Mask grid vs Graph only w/o charge & \makecell{$-0.038$ (0/5, 0.030)\\{[}$-0.058$, $-0.018${]}} & -- & -- & -- \\
Mask grid (all points) vs Graph only w/o charge & \makecell{$-0.031$ (0/5, 0.034)\\{[}$-0.048$, $-0.012${]}} & -- & -- & -- \\
\bottomrule
\end{tabular}}

\par\smallskip
{\footnotesize\raggedright \textsuperscript{\emph{b}}Mask grid: w/o charge with the four channels of the grid replaced by the accessibility mask (1 at accessible points, 0 elsewhere), trained with the hyperparameters of w/o charge. The auxiliary target is the mean of each patch over its accessible points, or over all of its points for ``all points''. ROC-AUC: 0.811 (0.029) and 0.818 (0.013), mean (standard deviation) over the splits. Only the ROC-AUC was computed.\par}
\end{table}

\begin{table}[p]\hypertarget{SItable13}{}
\caption{Results of each model in each split: ROC-AUC and accuracy as the mean
$\pm$ standard deviation over the three runs with different random seeds, and
the lowest and highest percentage of test MOFs predicted as hydrophilic among
the three runs.}
\label{tab:S13}
\centering
\small
\begin{tabular}{lccccc}
\toprule
Model & Split 1 & Split 2 & Split 3 & Split 4 & Split 5 \\
\midrule
\multicolumn{6}{l}{\textit{ROC-AUC}} \\
CMoNet (GCCA) & 0.89 $\pm$ 0.02 & 0.90 $\pm$ 0.01 & 0.87 $\pm$ 0.01 & 0.88 $\pm$ 0.00 & 0.88 $\pm$ 0.01 \\
CMoNet (Mean) & 0.88 $\pm$ 0.01 & 0.85 $\pm$ 0.02 & 0.86 $\pm$ 0.00 & 0.88 $\pm$ 0.02 & 0.87 $\pm$ 0.01 \\
CMoNet (Gate) & 0.88 $\pm$ 0.01 & 0.87 $\pm$ 0.01 & 0.87 $\pm$ 0.01 & 0.87 $\pm$ 0.01 & 0.87 $\pm$ 0.00 \\
CGCNN & 0.82 $\pm$ 0.01 & 0.85 $\pm$ 0.01 & 0.86 $\pm$ 0.02 & 0.85 $\pm$ 0.01 & 0.81 $\pm$ 0.02 \\
PMTransformer & 0.85 $\pm$ 0.01 & 0.85 $\pm$ 0.01 & 0.84 $\pm$ 0.01 & 0.84 $\pm$ 0.01 & 0.82 $\pm$ 0.02 \\
MOFormer & 0.70 $\pm$ 0.02 & 0.78 $\pm$ 0.01 & 0.77 $\pm$ 0.02 & 0.74 $\pm$ 0.01 & 0.77 $\pm$ 0.01 \\
w/o volume & 0.88 $\pm$ 0.02 & 0.89 $\pm$ 0.00 & 0.87 $\pm$ 0.01 & 0.90 $\pm$ 0.01 & 0.88 $\pm$ 0.02 \\
w/o charge & 0.89 $\pm$ 0.01 & 0.89 $\pm$ 0.01 & 0.87 $\pm$ 0.01 & 0.88 $\pm$ 0.02 & 0.89 $\pm$ 0.01 \\
w/o grid & 0.85 $\pm$ 0.00 & 0.87 $\pm$ 0.01 & 0.86 $\pm$ 0.01 & 0.84 $\pm$ 0.01 & 0.84 $\pm$ 0.02 \\
Graph only & 0.85 $\pm$ 0.01 & 0.87 $\pm$ 0.01 & 0.86 $\pm$ 0.02 & 0.86 $\pm$ 0.02 & 0.86 $\pm$ 0.01 \\
Graph only w/o charge & 0.86 $\pm$ 0.01 & 0.86 $\pm$ 0.02 & 0.82 $\pm$ 0.01 & 0.85 $\pm$ 0.00 & 0.85 $\pm$ 0.01 \\
w/o graph & 0.83 $\pm$ 0.00 & 0.81 $\pm$ 0.00 & 0.80 $\pm$ 0.01 & 0.78 $\pm$ 0.02 & 0.83 $\pm$ 0.00 \\
Grid only & 0.83 $\pm$ 0.00 & 0.82 $\pm$ 0.00 & 0.80 $\pm$ 0.01 & 0.80 $\pm$ 0.01 & 0.83 $\pm$ 0.01 \\
\midrule
\multicolumn{6}{l}{\textit{Accuracy}} \\
CMoNet (GCCA) & 0.80 $\pm$ 0.02 & 0.83 $\pm$ 0.01 & 0.80 $\pm$ 0.02 & 0.82 $\pm$ 0.01 & 0.80 $\pm$ 0.01 \\
CMoNet (Mean) & 0.81 $\pm$ 0.03 & 0.77 $\pm$ 0.02 & 0.80 $\pm$ 0.00 & 0.80 $\pm$ 0.02 & 0.81 $\pm$ 0.00 \\
CMoNet (Gate) & 0.81 $\pm$ 0.02 & 0.79 $\pm$ 0.01 & 0.78 $\pm$ 0.01 & 0.79 $\pm$ 0.02 & 0.81 $\pm$ 0.01 \\
CGCNN & 0.72 $\pm$ 0.05 & 0.77 $\pm$ 0.02 & 0.75 $\pm$ 0.03 & 0.78 $\pm$ 0.00 & 0.69 $\pm$ 0.03 \\
PMTransformer & 0.79 $\pm$ 0.00 & 0.79 $\pm$ 0.01 & 0.78 $\pm$ 0.02 & 0.79 $\pm$ 0.00 & 0.77 $\pm$ 0.01 \\
MOFormer & 0.68 $\pm$ 0.01 & 0.72 $\pm$ 0.03 & 0.72 $\pm$ 0.02 & 0.69 $\pm$ 0.02 & 0.73 $\pm$ 0.00 \\
w/o volume & 0.81 $\pm$ 0.02 & 0.82 $\pm$ 0.01 & 0.80 $\pm$ 0.01 & 0.84 $\pm$ 0.01 & 0.82 $\pm$ 0.02 \\
w/o charge & 0.82 $\pm$ 0.01 & 0.82 $\pm$ 0.02 & 0.80 $\pm$ 0.02 & 0.82 $\pm$ 0.00 & 0.82 $\pm$ 0.03 \\
w/o grid & 0.78 $\pm$ 0.00 & 0.82 $\pm$ 0.00 & 0.81 $\pm$ 0.02 & 0.74 $\pm$ 0.06 & 0.76 $\pm$ 0.02 \\
Graph only & 0.77 $\pm$ 0.03 & 0.81 $\pm$ 0.02 & 0.78 $\pm$ 0.03 & 0.79 $\pm$ 0.03 & 0.73 $\pm$ 0.06 \\
Graph only w/o charge & 0.78 $\pm$ 0.02 & 0.80 $\pm$ 0.02 & 0.75 $\pm$ 0.02 & 0.79 $\pm$ 0.01 & 0.77 $\pm$ 0.02 \\
w/o graph & 0.76 $\pm$ 0.02 & 0.77 $\pm$ 0.01 & 0.75 $\pm$ 0.01 & 0.74 $\pm$ 0.02 & 0.79 $\pm$ 0.01 \\
Grid only & 0.77 $\pm$ 0.02 & 0.76 $\pm$ 0.01 & 0.74 $\pm$ 0.00 & 0.73 $\pm$ 0.01 & 0.78 $\pm$ 0.01 \\
\midrule
\multicolumn{6}{l}{\textit{Predicted hydrophilic (\%)}} \\
CMoNet (GCCA) & 19--31 & 26--34 & 29--33 & 24--33 & 29--35 \\
CMoNet (Mean) & 27--42 & 12--32 & 31--45 & 37--41 & 27--41 \\
CMoNet (Gate) & 20--32 & 18--39 & 16--27 & 32--35 & 27--30 \\
CGCNN & 3--29 & 13--26 & 12--21 & 26--39 & 5--17 \\
PMTransformer & 27--28 & 27--32 & 26--32 & 25--29 & 23--32 \\
MOFormer & 31--38 & 33--41 & 27--34 & 33--39 & 23--34 \\
w/o volume & 23--34 & 20--34 & 26--35 & 31--33 & 29--31 \\
w/o charge & 22--31 & 28--30 & 26--34 & 29--34 & 25--36 \\
w/o grid & 20--37 & 29--38 & 24--34 & 18--60 & 16--28 \\
Graph only & 13--40 & 33--41 & 27--48 & 23--36 & 13--62 \\
Graph only w/o charge & 20--30 & 23--38 & 12--24 & 29--41 & 23--28 \\
w/o graph & 31--41 & 22--34 & 27--34 & 22--39 & 28--37 \\
Grid only & 24--37 & 25--35 & 26--42 & 25--33 & 29--43 \\
\bottomrule
\end{tabular}
\end{table}

\begin{table}[H]\hypertarget{SItable14}{}
\caption{Threshold-independent metrics and recall at equal specificity.
Precision--recall AUC (PR-AUC) is given with each class as the positive class;
for the hydrophilic class, a random classifier gives approximately 0.35. Balanced
accuracy is at the threshold of $-3$. Mean over the five split averages; the
differences between CMoNet (GCCA) and PMTransformer are given with the number
of splits in which CMoNet is higher and the $p$-value of the corrected resampled
$t$-test.}
\label{tab:S14}
\centering
\small
\begin{tabular}{lccc}
\toprule
Model & \makecell{PR-AUC\\(hydrophilic)} & \makecell{PR-AUC\\(hydrophobic)} & \makecell{Balanced\\accuracy} \\
\midrule
CMoNet (GCCA) & 0.795 & 0.933 & 0.771 \\
CMoNet (Mean) & 0.762 & 0.926 & 0.772 \\
CMoNet (Gate) & 0.765 & 0.928 & 0.749 \\
PMTransformer & 0.763 & 0.900 & 0.742 \\
CGCNN & 0.709 & 0.905 & 0.657 \\
MOFormer & 0.616 & 0.847 & 0.674 \\
\makecell[l]{CMoNet (GCCA) $-$\\PMTransformer} & $+0.032$ (5/5, 0.089) & $+0.033$ (5/5, 0.011) & $+0.029$ (4/5, 0.11) \\
\midrule
\multicolumn{4}{l}{\textit{Hydrophilic recall of CMoNet (GCCA) and PMTransformer}} \\
\multicolumn{4}{l}{\textit{at the same specificity}} \\
Target specificity & CMoNet & PMTransformer & Difference ($p$) \\
\makecell[l]{That of PMTransformer\\at $-3$ (0.881)} & 0.704 & 0.603 & $+0.101$ (0.023) \\
\makecell[l]{That of CMoNet\\at $-3$ (0.897)} & 0.644 & 0.576 & $+0.068$ (0.041) \\
0.80 & 0.817 & 0.717 & $+0.100$ (0.003) \\
0.90 & 0.655 & 0.565 & $+0.091$ (0.001) \\
\bottomrule
\end{tabular}
\end{table}

\begin{figure}[H]\hypertarget{SIfigure5}{}
\centering
\figfile{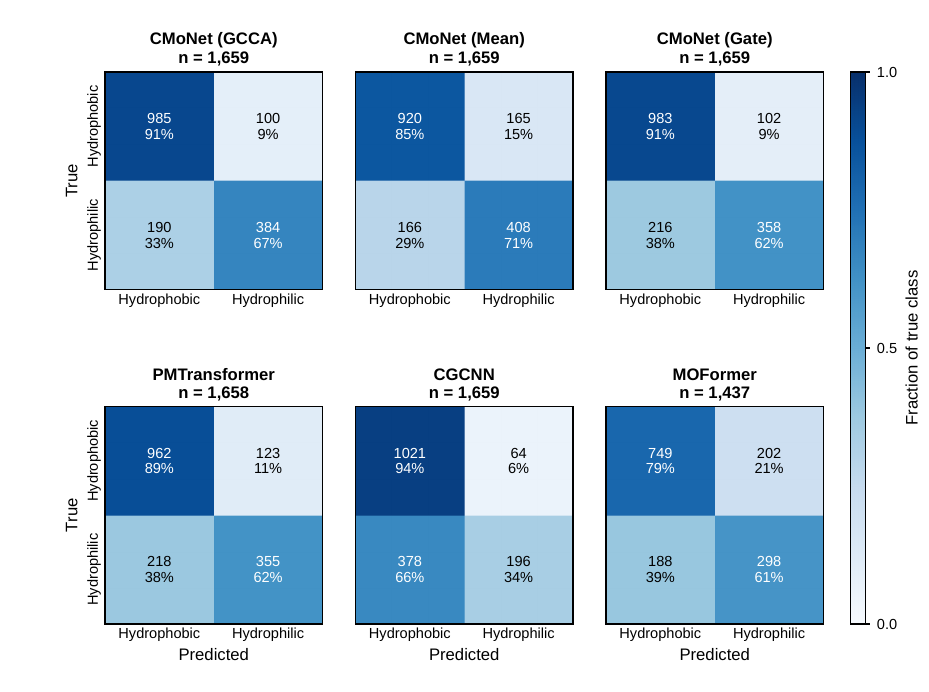}
\caption{Confusion matrices of the three pooling strategies of CMoNet and the benchmark
models, combining the test MOFs of all five splits. Rows are true and columns
predicted classes; each cell gives the count and the fraction of the true class.
The predicted $\log_{10}\KH$ of each MOF was averaged over the three runs before
the threshold was applied, so the matrices describe a three-run ensemble, whose
accuracy is slightly above the per-run values in Table~1 of the main text.}
\label{fig:S5}
\end{figure}

\begin{table}[H]\hypertarget{SItable15}{}
\caption{Optimal hyperparameters of the variants without the grid or graph
branch in each split, and of the variants w/o charge and Graph only w/o charge, which were tuned separately for each split.}
\label{tab:S15}
\centering
\small
\setlength{\tabcolsep}{4.5pt}
\begin{tabular}{lccccc}
\toprule
Parameter & Split 1 & Split 2 & Split 3 & Split 4 & Split 5 \\
\midrule
\multicolumn{6}{l}{\textit{w/o grid and Graph only}} \\
Learning rate & \sci{4.98}{-4} & \sci{4.32}{-4} & \sci{1.25}{-4} & \sci{1.22}{-4} & \sci{7.79}{-4} \\
Weight decay & \sci{6.07}{-3} & \sci{1.76}{-2} & \sci{1.13}{-1} & \sci{1.77}{-3} & \sci{3.25}{-1} \\
Batch size & 128 & 32 & 64 & 32 & 32 \\
Dropout & 0.10 & 0.30 & 0.30 & 0.10 & 0.30 \\
Atom feature length & 64 & 128 & 256 & 64 & 64 \\
Number of convolution layers & 3 & 4 & 4 & 5 & 5 \\
Graph hidden dimension & 512 & 128 & 256 & 256 & 256 \\
Embedding dimension & 128 & 256 & 128 & 128 & 128 \\
Fusion hidden dimension & 128 & 128 & 128 & 256 & 256 \\
\midrule
\multicolumn{6}{l}{\textit{Graph only w/o charge}} \\
Learning rate & \sci{6.36}{-5} & \sci{2.99}{-4} & \sci{1.51}{-4} & \sci{1.11}{-4} & \sci{7.86}{-4} \\
Weight decay & \sci{5.88}{-1} & \sci{2.41}{-1} & \sci{1.39}{-3} & \sci{4.51}{-3} & \sci{4.22}{-3} \\
Batch size & 32 & 32 & 256 & 32 & 32 \\
Dropout & 0.10 & 0.10 & 0.10 & 0.15 & 0.10 \\
Atom feature length & 128 & 64 & 64 & 128 & 128 \\
Number of convolution layers & 5 & 5 & 4 & 4 & 4 \\
Graph hidden dimension & 512 & 128 & 512 & 128 & 128 \\
Embedding dimension & 256 & 256 & 256 & 256 & 128 \\
Fusion hidden dimension & 128 & 128 & 128 & 128 & 128 \\
\midrule
\multicolumn{6}{l}{\textit{w/o graph and Grid only}} \\
Learning rate & \sci{1.83}{-4} & \sci{1.89}{-4} & \sci{7.66}{-4} & \sci{2.43}{-4} & \sci{6.45}{-4} \\
Weight decay & \sci{1.63}{-1} & \sci{5.04}{-4} & \sci{2.18}{-2} & \sci{4.02}{-1} & \sci{3.23}{-3} \\
Batch size & 32 & 32 & 128 & 32 & 128 \\
Dropout & 0.10 & 0.30 & 0.30 & 0.20 & 0.10 \\
Grid hidden dimension & 256 & 512 & 512 & 256 & 512 \\
Embedding dimension & 256 & 128 & 256 & 256 & 128 \\
Fusion hidden dimension & 128 & 256 & 256 & 256 & 128 \\
\bottomrule
\end{tabular}
\end{table}

\begin{table}[H]
\ContinuedFloat
\captionsetup{singlelinecheck=false}
\caption[]{(continued)}
\centering
\small
\setlength{\tabcolsep}{4.5pt}
\begin{tabular}{lccccc}
\toprule
Parameter & Split 1 & Split 2 & Split 3 & Split 4 & Split 5 \\
\midrule
\multicolumn{6}{l}{\textit{w/o charge (GCCA)}} \\
Learning rate & \sci{4.51}{-4} & \sci{2.91}{-4} & \sci{1.37}{-4} & \sci{2.52}{-4} & \sci{8.03}{-5} \\
Weight decay & \sci{6.34}{-1} & \sci{5.58}{-2} & \sci{7.37}{-4} & \sci{5.21}{-2} & \sci{3.08}{-3} \\
Batch size & 128 & 256 & 128 & 256 & 64 \\
Dropout & 0.20 & 0.10 & 0.15 & 0.30 & 0.30 \\
Atom feature length & 64 & 128 & 256 & 64 & 128 \\
Number of convolution layers & 3 & 5 & 3 & 3 & 3 \\
Graph hidden dimension & 128 & 256 & 128 & 128 & 128 \\
Grid hidden dimension & 512 & 512 & 512 & 512 & 512 \\
Embedding dimension & 128 & 128 & 128 & 256 & 128 \\
Fusion hidden dimension & 256 & 128 & 256 & 128 & 128 \\
Number of attention heads & 4 & 8 & 4 & 4 & 4 \\
\midrule
\multicolumn{6}{l}{\textit{w/o charge (Mean)}} \\
Learning rate & \sci{6.35}{-5} & \sci{6.39}{-4} & \sci{2.84}{-4} & \sci{6.70}{-5} & \sci{2.25}{-4} \\
Weight decay & \sci{5.15}{-2} & \sci{6.51}{-3} & \sci{5.04}{-3} & \sci{4.28}{-1} & \sci{3.11}{-1} \\
Batch size & 32 & 32 & 64 & 256 & 256 \\
Dropout & 0.10 & 0.15 & 0.10 & 0.15 & 0.10 \\
Atom feature length & 256 & 256 & 64 & 128 & 128 \\
Number of convolution layers & 3 & 4 & 5 & 5 & 4 \\
Graph hidden dimension & 128 & 256 & 512 & 256 & 512 \\
Grid hidden dimension & 512 & 512 & 128 & 256 & 256 \\
Embedding dimension & 256 & 256 & 128 & 128 & 256 \\
Fusion hidden dimension & 128 & 128 & 128 & 128 & 128 \\
\bottomrule
\end{tabular}
\end{table}

\begin{figure}[H]\hypertarget{SIfigure6}{}
\centering
\figfile{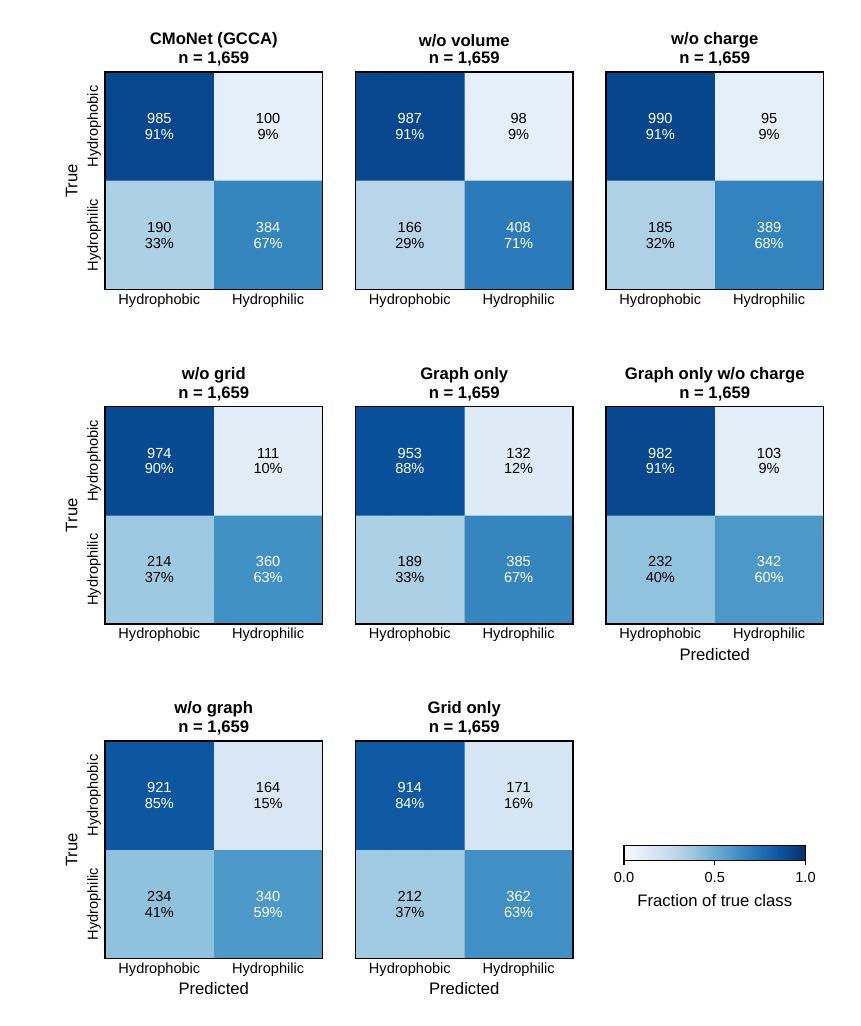}
\caption{Confusion matrices of CMoNet (GCCA) and its ablation variants, computed as in \hyperref[fig:S5]{Figure~S5}.}
\label{fig:S6}
\end{figure}

\begin{table}[H]\hypertarget{SItable16}{}
\caption{Ablations of the inputs with mean pooling (compare Table~2 of the main
text). w/o charge (Mean) was tuned separately for each split; w/o volume (Mean)
uses the hyperparameters of CMoNet (Mean); w/o grid has no pooling and is the
model of Table~2. Mean (standard deviation) over the five split averages; the
difference from CMoNet (Mean) is given with the number of splits in which
CMoNet (Mean) is higher and the $p$-value of the corrected resampled $t$-test.}
\label{tab:S16}
\centering
\small
\begin{tabular}{lcccc}
\toprule
Model & ROC-AUC & Accuracy & MCC & CMoNet (Mean) minus this \\
\midrule
CMoNet (Mean) & 0.870 (0.013) & 0.796 & 0.554 & -- \\
w/o volume (Mean) & 0.867 (0.011) & 0.795 & 0.542 & $+0.002$ (2/5, 0.66) \\
w/o charge (Mean) & 0.858 (0.013) & 0.791 & 0.530 & $+0.012$ (4/5, 0.47) \\
w/o grid & 0.853 (0.013) & 0.781 & 0.516 & $+0.017$ (4/5, 0.39) \\
\bottomrule
\end{tabular}
\end{table}

\begin{table}[H]\hypertarget{SItable17}{}
\caption{ROC-AUC of Graph only with different charge inputs, trained with the same hyperparameters. Element-mean: each atom receives the mean PACMAN charge of its element over the dataset. Shuffled: the PACMAN charges are permuted among the atoms of the same element within each structure. EQeq: charges from the extended charge equilibration method. Mean (standard deviation) over the five split averages; differences with the number of splits in which the first model is higher and the $p$-value of the corrected resampled $t$-test.}
\label{tab:S17}
\centering
\small
\begin{tabular}{lccc}
\toprule
Charges & ROC-AUC & PACMAN minus this & This minus no charges \\
\midrule
PACMAN & 0.859 (0.007) & -- & $+0.010$ (4/5, 0.49) \\
Element-mean & 0.849 (0.013) & $+0.010$ (5/5, 0.21) & $-0.000$ (2/5, 1.00) \\
Shuffled & 0.847 (0.014) & $+0.012$ (4/5, 0.094) & $-0.002$ (2/5, 0.91) \\
EQeq & 0.852 (0.012) & $+0.007$ (4/5, 0.46) & $+0.003$ (3/5, 0.82) \\
None (Graph only w/o charge) & 0.849 (0.015) & $+0.010$ (4/5, 0.49) & -- \\
\bottomrule
\end{tabular}
\par\smallskip
{\footnotesize\raggedright Over all atoms of the dataset, the EQeq and PACMAN charges have a correlation coefficient of 0.90 and a mean absolute difference of 0.11~e; the differences are largest for the metal atoms.\par}
\end{table}

\begin{figure}[H]\hypertarget{SIfigure7}{}
\centering
\figfile{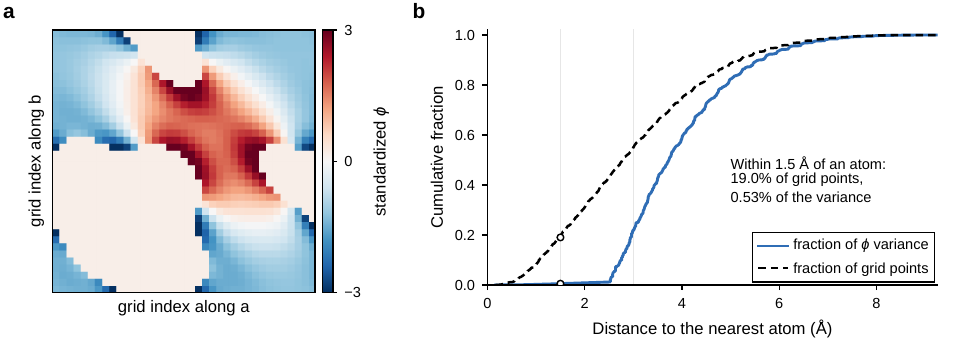}
\caption{Electrostatic grid of IRMOF-1 as used by CMoNet (0.5~\AA{} spacing,
$37\times37\times37$ points; points inside the framework are inaccessible and set
to zero). (a) Standardized potential $\phi$ on one plane of the grid. (b)
Cumulative fraction of the grid points (dashed) and of the variance of $\phi$
(solid) against the distance to the nearest atomic center.}
\label{fig:S7}
\end{figure}

\begin{figure}[H]\hypertarget{SIfigure8}{}
\centering
\figfile{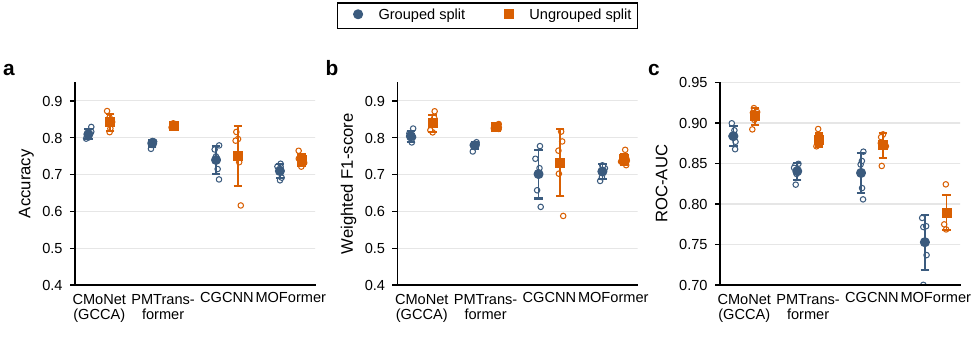}
\caption{Grouped versus ungrouped splits. (a) Accuracy, (b) weighted F1-score, and
(c) ROC-AUC of CMoNet (GCCA), PMTransformer, CGCNN, and MOFormer under
grouped and ungrouped five-fold splits. Open symbols are the five split
averages, each the mean of three runs; filled symbols and error bars are the
mean and standard deviation over the five splits. The two kinds of split have
different test sets, so their values are not paired.}
\label{fig:S8}
\end{figure}

\begin{table}[H]\hypertarget{SItable18}{}
\caption{Change in ROC-AUC under the ungrouped split for the MOFs of Figure~4 of the main text, with 95\% confidence intervals from a bootstrap that resamples the duplicate groups (2,000 resamples; the same groups for all models). (a) MOFs without and (b) with another structure of the same MOF in the training or validation set. The last two columns repeat the difference with the split averages instead of the pooled predictions.}
\label{tab:S18}
\centering
\footnotesize
\setlength{\tabcolsep}{4pt}
\begin{tabular}{lccccc}
\toprule
 & \multicolumn{3}{c}{Pooled} & \multicolumn{2}{c}{Split averages} \\
\cmidrule(lr){2-4}\cmidrule(lr){5-6}
Model & $\Delta$(a) & $\Delta$(b) & $\Delta$(b) $-$ $\Delta$(a) & $\Delta$(b) $-$ $\Delta$(a) & $p$ (splits higher) \\
\midrule
CMoNet (GCCA) & \makecell{$-0.001$\\{[}$-0.011$, $+0.010${]}} & \makecell{$+0.053$\\{[}$+0.030$, $+0.082${]}} & \makecell{$+0.054$\\{[}$+0.028$, $+0.084${]}} & $+0.055$ & 0.044 (5/5) \\
PMTransformer & \makecell{$-0.004$\\{[}$-0.016$, $+0.007${]}} & \makecell{$+0.106$\\{[}$+0.066$, $+0.150${]}} & \makecell{$+0.110$\\{[}$+0.069$, $+0.157${]}} & $+0.110$ & 0.006 (5/5) \\
CGCNN & \makecell{$-0.006$\\{[}$-0.024$, $+0.012${]}} & \makecell{$+0.052$\\{[}$+0.012$, $+0.093${]}} & \makecell{$+0.058$\\{[}$+0.014$, $+0.104${]}} & $+0.078$ & 0.077 (5/5) \\
MOFormer & \makecell{$-0.009$\\{[}$-0.026$, $+0.008${]}} & \makecell{$+0.119$\\{[}$+0.080$, $+0.161${]}} & \makecell{$+0.128$\\{[}$+0.086$, $+0.175${]}} & $+0.126$ & 0.002 (5/5) \\
\midrule
\multicolumn{6}{l}{\textit{Scoring by the duplicate labels alone for the MOFs in (b)}} \\
\multicolumn{6}{l}{Fraction of hydrophilic structures of the same MOF in the training and validation sets:} \\
\multicolumn{6}{l}{ROC-AUC 0.932 [0.900, 0.959]} \\
\bottomrule
\end{tabular}
\end{table}

\begin{table}[H]\hypertarget{SItable19}{}
\caption{Predictions of MOFs with duplicates or with shared metal and linker. (Top) Accuracy of the MOFs in Figure~4b under the grouped and the ungrouped split, by the labels of their duplicates in the training and validation sets, with the number of MOFs whose prediction changed from wrong to correct and from correct to wrong. (Bottom) ROC-AUC under the grouped splits for test MOFs whose metal and linker occur in the training set with another net, and for the other test MOFs, with the bootstrap 95\% interval of the difference.}
\label{tab:S19}
\centering
\footnotesize
\begin{tabular}{lcccc}
\toprule
\multicolumn{5}{l}{\textit{CMoNet (GCCA)}} \\
Labels of the duplicates & MOFs & Accuracy (grouped $\to$ ungrouped) & Wrong $\to$ correct & Correct $\to$ wrong \\
\midrule
All opposite & 27 & 0.41 $\to$ 0.52 & 4 & 1 \\
Mixed & 90 & 0.84 $\to$ 0.82 & 5 & 7 \\
All the same & 598 & 0.88 $\to$ 0.94 & 39 & 6 \\
\midrule
\multicolumn{5}{l}{\textit{Other models, duplicates all opposite (27 MOFs; MOFormer 25)}} \\
PMTransformer & 27 & 0.48 $\to$ 0.37 & 2 & 5 \\
CGCNN & 27 & 0.48 $\to$ 0.41 & 3 & 5 \\
MOFormer & 25 & 0.56 $\to$ 0.32 & 1 & 7 \\
\bottomrule
\end{tabular}

\medskip
\begin{tabular}{lccc}
\toprule
Model & Same metal and linker in training & Not in training & Difference \\
\midrule
CMoNet (GCCA) & 0.879 (391) & 0.882 (1,268) & $-0.003$ [$-0.040$, $+0.032$] \\
PMTransformer & 0.853 & 0.834 & $+0.019$ [$-0.023$, $+0.063$] \\
CGCNN & 0.806 & 0.803 & $+0.003$ [$-0.040$, $+0.046$] \\
MOFormer & 0.819 (169) & 0.739 & $+0.080$ [$+0.007$, $+0.145$] \\
\bottomrule
\end{tabular}
\end{table}

\begin{table}[H]\hypertarget{SItable20}{}
\caption{Simulations that CMoNet (GCCA) could save in a screening for hydrophobic MOFs. MOFs with a predicted $\log_{10}\KH$ above a threshold are discarded without simulation. The threshold was chosen on the validation set of each run for the target hydrophobic recall and applied to its test set. The rule with a reject option assigns MOFs below a lower and above an upper threshold automatically, with both thresholds chosen on the validation set for a precision of 0.95, and leaves the rest for simulation. Mean (standard deviation) over the five split averages.}
\label{tab:S20}
\centering
\small
\begin{tabular}{lcc}
\toprule
 & Target recall 90\% & Target recall 95\% \\
\midrule
Hydrophobic recall on the test set & 0.897 (0.017) & 0.944 (0.012) \\
Test MOFs discarded & 29.2\% (2.4) & 20.7\% (1.6) \\
Normal approximation\textsuperscript{\emph{a}} & 29.3\% & 21.2\% \\
Hydrophilic among the discarded MOFs & 77.1\% & 82.6\% \\
Widom insertion time of the discarded MOFs (estimate)\textsuperscript{\emph{b}} & 58.5\% (4.1) & 43.8\% (2.2) \\
\midrule
\multicolumn{3}{l}{\textit{Reject option}} \\
Assigned automatically & \multicolumn{2}{c}{58.6\% (14.9)} \\
Assigned as hydrophobic (precision) & \multicolumn{2}{c}{51.0\% (0.910)} \\
Assigned as hydrophilic (precision) & \multicolumn{2}{c}{7.5\% (0.924)} \\
\bottomrule
\end{tabular}
\par\smallskip
{\footnotesize\raggedright \textsuperscript{\emph{a}}Equal-variance binormal ROC curve with the mean test ROC-AUC (0.884) and a hydrophilic fraction of 0.346. In one of the 15 runs (split 1), no upper threshold reached a precision of 0.95 on the validation set, and that run therefore assigns no MOF to the hydrophilic class automatically. \textsuperscript{\emph{b}}Fraction of the total Widom insertion time (to a relative error of 10\%) of the test MOFs, with each MOF weighted by the median time of the 30 structures of Table~S21 in its $\log_{10}\KH$ bin (Spearman correlation between time and $\log_{10}\KH$ 0.77, $p = 7\times10^{-7}$). Only six of the 30 structures lie in the bins of high $\KH$, so the values are rough estimates.\par}
\end{table}

\begin{table}[H]\hypertarget{SItable21}{}
\caption{Computing time per structure on one CPU core for 30 randomly
selected structures. The Widom insertion calculations used RASPA3\cite{Ran2024Raspa3} with
the TIP4P/2005 water model,\cite{Abascal2005General} UFF Lennard-Jones parameters\cite{Rappe1992Uff} with the PACMAN
charges, a shifted Lennard-Jones potential without tail correction, and Ewald
summation with a precision of $10^{-6}$, at 298~K; these settings do not
reproduce the GEMC settings of the database. The relative error is the
half-width of the 95\% confidence interval reported by RASPA divided by $\KH$;
for 7 structures that did not reach 10\% within 100,000 cycles, the time was
extrapolated. The medians of the steps are not additive, so their sum is an
estimate.}
\label{tab:S21}
\centering
\small
\begin{tabular}{lcc}
\toprule
Step & Median & Range \\
\midrule
Widom insertion, per 1,000 cycles & 36.7~s & 10.5--118.6~s \\
Widom insertion, to 10\% relative error & 121~s & 18~s -- $1.3\times10^{5}$~s \\
PACMAN charges & 0.46~s & 0.13--3.84~s \\
Electrostatic grid (0.5~\AA{} spacing) & 0.51~s & 0.058--86.6~s \\
Crystal graph & 0.073~s & 0.012--0.49~s \\
CMoNet (GCCA) inference & 0.015~s & 0.0075--0.091~s \\
CMoNet, sum of the step medians & 1.06~s & -- \\
\bottomrule
\end{tabular}
\end{table}

\begin{table}[H]\hypertarget{SItable22}{}
\caption{Time split by deposition year. A MOF is assigned the earliest year among its structures; MOFs first deposited before 2019 were used for training and validation, and those first deposited from 2019 to 2024 for testing (454 test MOFs). The 60 structures without a deposition year were excluded. Each model was trained with three random seeds using the hyperparameters of the first grouped split; mean $\pm$ standard deviation over the seeds. $\Delta$ is the change from the grouped cross-validation.}
\label{tab:S22}
\centering
\footnotesize
\begin{tabular}{lcccc}
\toprule
Set & Structures & MOFs & Hydrophilic MOFs & Years \\
\midrule
Training & 1,771 & 1,007 & 35.7\% & 1996--2024\textsuperscript{\emph{a}} \\
Validation & 251 & 142 & 35.2\% & 1999--2022 \\
Test & 591 & 454 & 32.2\% & 2019--2024 \\
\bottomrule
\end{tabular}

\medskip
\begin{tabular}{lccccc}
\toprule
Model & ROC-AUC & Accuracy & MCC & Hydrophilic recall & $\Delta$ROC-AUC \\
\midrule
CMoNet (GCCA) & 0.824 $\pm$ 0.015 & 0.776 & 0.456 & 0.505 & $-0.060$ \\
CMoNet (Mean) & 0.822 $\pm$ 0.002 & 0.783 & 0.480 & 0.546 & $-0.047$ \\
Graph only & 0.816 $\pm$ 0.007 & 0.772 & 0.483 & 0.664 & $-0.043$ \\
Graph only w/o charge & 0.806 $\pm$ 0.017 & 0.767 & 0.457 & 0.607 & $-0.043$ \\
CGCNN & 0.763 $\pm$ 0.014 & 0.709 & 0.225 & 0.183 & $-0.075$ \\
PMTransformer & 0.735 $\pm$ 0.005 & 0.707 & 0.346 & 0.594 & $-0.105$ \\
Descriptor RF & 0.716 $\pm$ 0.001 & 0.695 & 0.275 & 0.454 & $-0.071$ \\
\bottomrule
\end{tabular}
\par\smallskip
{\footnotesize\raggedright \textsuperscript{\emph{a}}Structures deposited from 2019 belong to the training set when another structure of the same MOF was deposited earlier. Bootstrap 95\% intervals of the differences in ROC-AUC (2,000 resamples of the test MOFs): CMoNet (GCCA), Graph only, and Graph only w/o charge do not differ from each other, and each exceeds CGCNN, PMTransformer, and the RF (differences 0.05 to 0.13, intervals excluding zero).\par}

\medskip
\begin{tabular}{lcccc}
\toprule
\multicolumn{5}{l}{\textit{Control with a held-out set of older MOFs}} \\
Model & Old $\to$ old & Old $\to$ new & Difference & 95\% interval \\
\midrule
CMoNet (GCCA) & 0.880 & 0.784 & $+0.096$ & $+0.040$, $+0.153$ \\
Graph only & 0.862 & 0.774 & $+0.088$ & $+0.020$, $+0.150$ \\
Graph only w/o charge & 0.851 & 0.746 & $+0.106$ & $+0.041$, $+0.171$ \\
CGCNN & 0.861 & 0.779 & $+0.082$ & $+0.016$, $+0.146$ \\
PMTransformer & 0.840 & 0.692 & $+0.149$ & $+0.087$, $+0.208$ \\
\midrule
Graph only, new $\to$ new (five-fold) & \multicolumn{4}{l}{0.743 (standard deviation over folds 0.043)} \\
Descriptor RF classifier\textsuperscript{\emph{b}} & \multicolumn{4}{l}{old $\to$ old 0.736, old $\to$ new 0.670, new $\to$ new 0.687} \\
\bottomrule
\end{tabular}
\par\smallskip
{\footnotesize\raggedright Control: the groups first deposited before 2019 were split into five parts stratified by label; one part (401 structures, 232 MOFs) was held out, and the models were trained on the rest (1,403 training and 200 validation structures) with the hyperparameters above and three random seeds, and tested on the held-out older MOFs and on the 454 newer MOFs. Intervals: bootstrap over the test MOFs (2,000 resamples). 18 structures without a deposition year were excluded. \textsuperscript{\emph{b}}RF classifier of the size-matched design of 30 folds (six repeats of five folds over the newer groups), with as many older training groups as newer ones.\par}
\end{table}

\begin{table}[H]\hypertarget{SItable23}{}
\caption{Training with OMS and removing rare-earth structures. (Top) CMoNet (GCCA) and Graph only trained on the 5,126 labeled CR MOFs with a Henry's constant, including those with OMS (five grouped splits built with the same procedure, the hyperparameters of the corresponding non-OMS split). (Bottom) Removing the structures that contain lanthanides (Ln), yttrium (Y), or scandium (Sc) (281 structures) from the test sets only (a) or from all sets with retraining (b). ROC-AUC (MCC); mean over the five split averages.}
\label{tab:S23}
\centering
\small
\begin{tabular}{lcc}
\toprule
Test MOFs & CMoNet (GCCA) & Graph only \\
\midrule
All & 0.909 (0.648) & 0.895 (0.620) \\
Without OMS & 0.897 (0.615) & 0.867 (0.549) \\
With OMS & 0.920 (0.666) & 0.916 (0.666) \\
Reference: trained without OMS & 0.884 (0.570) & 0.859 (0.515) \\
\midrule
(a) Ln, Y, and Sc removed from the test sets & 0.881 (0.554) & 0.859 (0.496) \\
(b) Ln, Y, and Sc removed from all sets & 0.879 (0.559) & 0.866 (0.544) \\
\bottomrule
\end{tabular}
\par\smallskip
{\footnotesize\raggedright The splits with and without OMS differ, so the first and fourth rows are not paired. Structures with Ln, Y, or Sc make up 61 of the 119 structures (51.3\%) with $\log_{10}\KH > 0$ and 23 of the 27 (85.2\%) with $\log_{10}\KH > 2$.\par}
\end{table}

\clearpage
\bibliography{references}